\documentclass[pdflatex,sn-mathphys-num,iicol]{sn-jnl}

\usepackage{graphicx}%
\usepackage{multirow}%
\usepackage{amsmath,amssymb,amsfonts}%
\usepackage{amsthm}%
\usepackage{mathrsfs}%
\usepackage[title]{appendix}%
\usepackage{xcolor}%
\usepackage{textcomp}%
\usepackage{manyfoot}%
\usepackage{booktabs}%
\usepackage{algorithm}%
\usepackage{algorithmicx}%
\usepackage{algpseudocode}%
\usepackage{listings}%

\theoremstyle{thmstyleone}%

\theoremstyle{thmstyletwo}%

\theoremstyle{thmstylethree}%

\newcommand{\ESS}{\mathrm{ESS}}
\newcommand{\RSS}{\mathrm{RSS}}

\DeclareMathOperator{\PG}{PG}

\newcommand{\inputtab}[1]{\IfFileExists{tables/#1.tex}{\input{tables/#1}}{\todo\
{tables/\detokenize{#1}.tex not generated yet}}}

\begin{document}

\title[Collapsed Bayesian free-knot spline regression via data augmentation]{Collapsed Bayesian free-knot spline regression via data augmentation}

\author*[1]{\fnm{Matthew C.} \sur{Edwards}}\email{matt.edwards@auckland.ac.nz}

\affil*[1]{\orgdiv{Department of Statistics}, \orgname{University of Auckland}, \orgaddress{\street{Building 303, 38 Princes Street}, \city{Auckland}, \postcode{1010}, \country{New Zealand}}}

\abstract{Bayesian samplers for free-knot splines need tuned proposals and, beyond Gaussian data, either sample the coefficients alongside the knots or approximate their marginal likelihood.  We place a $g$-prior with a hyper-$g$ prior on the coefficients, which then integrate out in closed form, so the sampler moves only the knots and $g$.  Each knot is slice sampled between its neighbours, the exact support of its full conditional, so no step size is needed, and the number of knots changes by reversible jump with residual-weighted births and block moves for narrow features.  P\'{o}lya--Gamma variables, auxiliary mixtures, and normal mixtures for log-scale noise extend the closed form to binary, count, survival, volatility, and spectral data.  The augmentation is exact for binary and negative binomial data, and the mixture approximations elsewhere can be checked by importance reweighting.  We relate under-coverage to the logarithmic cost of a knot, and lower that cost by a fractional penalty for spectra.  In simulations the credible bands have close to nominal coverage in most settings, and where the curve has a jump or a narrow feature they contain the whole curve far more often than those of penalised splines.  For gravitational-wave detector noise, one free-knot spline represents the broadband noise and the narrow spectral lines, and whitens held-out LIGO data to within sampling error away from the lines.  On single segments its bands are better calibrated than those of BayesLine, at about a twentieth of the run time, with somewhat larger errors.  The methods are in the R package \texttt{freebie}.}

\keywords{free-knot splines, data augmentation, non-Gaussian likelihoods, slice sampling, reversible jump MCMC, hyper-$g$ prior, credible bands, spectral density estimation, gravitational waves}

\maketitle

\section{Introduction}\label{sec:intro}

Regression splines with free knots adapt their smoothness locally.  Their knots cluster where the function changes quickly and spread out where it varies slowly.  The residual sum of squares, as a function of the knot positions, has many local minima \citep{jupp1978}, so the knots are difficult to optimise.  Bayesian versions avoid this optimisation.  They either select knots from a set of candidates \citep{smith1996} or treat the number and positions of the knots as unknown and sample them by reversible jump MCMC \citep{green1995,denison1998,dimatteo2001,denison2002}.  A prior on the number and positions of the knots is a sieve prior, in which the dimension of the model is itself random.  Knot selection under $g$-priors on the coefficients has also been used for additive models \citep{jeong2022,kang2023}.  Other Bayesian smoothers instead fix many knots in advance and adapt the amount of smoothing locally, such as Bayesian P-splines with spatially varying penalties \citep{lang2004,baladandayuthapani2005,crainiceanu2007}, and shrinkage priors on differences over a fine grid \citep{faulkner2018}.

For Gaussian data, a conjugate prior lets the spline coefficients be integrated out, so that reversible jump needs to move only the knots \citep{denison1998,dimatteo2001,wallstrom2008}. Beyond the Gaussian case this closed form is lost. Existing methods either propose coefficients together with each new knot \citep{biller2000,holmes2003}, or approximate the marginal likelihood, by BIC in BARS \citep{dimatteo2001} or by a Laplace approximation \citep{kang2023}, so that the posterior of the knots, and the uncertainty of the fitted curve, rest on the approximation.  \citet{he2024} argue that BIC-type posteriors overestimate the number of knots when many knot positions are possible.  In the reversible-jump methods, proposals for knot positions need tuning.

A second concern is uncertainty.  Bayesian intervals for smoothing splines cover well on average across the function \citep{wahba1983,nychka1988,marra2012}, but credible sets can have poor frequentist coverage \citep{cox1993}, and intervals with coverage guaranteed uniformly over a large class of functions cannot also have lengths that adapt to the unknown smoothness unless that class is restricted \citep{low1997,cai2004}, and the same holds for confidence bands \citep{hoffmann2011}.  Coverage can be recovered by undersmoothing \citep{knapik2011} or by inflating the credible set for suitably regular truths \citep{szabo2015,rousseau2020}, including credible bands in the supremum norm for spline regression \citep{yoo2016}. Posterior contraction rates are known for spline priors with random knots or a random number of basis functions \citep{dejonge2012,belitser2014,shen2015}, but a good rate does not guarantee that credible sets cover. Free-knot methods are usually judged by their error.  We also ask whether their bands cover.

This paper keeps a closed-form marginal likelihood, given latent variables, for counts, binary outcomes, hazards, periodograms, and volatility.  Under a $g$-prior with a hyper-$g$ prior on $g$ \citep{zellner1986,liang2008}, the coefficients and the noise variance integrate out in closed form, so the target becomes a distribution over the knots and the single parameter $g$, which controls the shrinkage of the coefficients.  The full conditional of each knot is supported on the interval between its neighbours, which gives a slice sampler \citep{neal2003} a natural bracket, so it needs no step size.  Non-Gaussian likelihoods are made conditionally Gaussian by standard data augmentations; namely normal-mixture representations of log-scale noise \citep{carter1997,kim1998,omori2007}, auxiliary mixture sampling for counts \citep{fs2006,fs2009}, and P\'{o}lya--Gamma variables \citep{polson2013}, so that the same closed form applies at every iteration.

The closest existing methods are BARS \citep{dimatteo2001} and \texttt{gambms} \citep{kang2023}.  Both move free knots by reversible jump, proposing a new knot from a beta distribution centred at a randomly chosen existing knot, whose spread is a tuning parameter.  BARS uses a unit-information prior ($g = n$) on the coefficients, under which the marginal likelihood of the knots is available in closed form for Gaussian data, and the BIC approximation to it for other exponential families.  \texttt{gambms} places knots, free or selected from candidates, under mixtures of $g$-priors, for generalised additive models with Gaussian, Poisson, and Bernoulli responses.  It integrates out the coefficients and the noise variance exactly in the Gaussian case, and the coefficients by a Laplace approximation otherwise.  

We instead augment the data so the marginal likelihood is closed form given the latent variables, exact under Pólya--Gamma and corrected by importance reweighting (or checked against an exact sampler) for the normal mixtures, and place a hyper-$g$ prior on $g$.  For binary and negative binomial data this involves no approximation.  In the spectral, volatility, Poisson, and survival models, the only further approximation replaces a known one-dimensional density by a normal mixture, and its effect on the posterior can be checked by importance reweighting to the exact likelihood or against an exact sampler (Appendices~\ref{app:is} and \ref{app:aux}).  The spectral models rest on the Whittle likelihood \citep{whittle1953, whittle1957}, and the survival models treat the hazard as constant within each interval of a fine grid.  We update each knot by slice sampling over its exact conditional support (between its neighbours), which needs no tuning parameter, and we propose births more often where the current fit is poor.  However, \texttt{gambms} handles several covariates and selects whether each enters linearly, nonlinearly, or not at all, whereas we consider a single covariate in this paper.

The motivating application is the power spectral density (PSD) of gravitational-wave detector noise.  Since the first observation \citep{abbott2016}, the LIGO, Virgo, and KAGRA detectors have observed hundreds of compact-binary mergers \citep{gwtc4}, and the PSD enters every search and all parameter estimation, where it weights the data by the noise level at each frequency \citep{abbott2020guide}.  The PSD combines a steep low-frequency wall from seismic noise, a smooth broadband floor set by thermal and quantum noise, and many narrow spectral lines from the power mains, resonances of the mirror suspensions, and injected calibration signals \citep{abbott2020guide}.  The standard Bayesian on-source estimator, BayesLine \citep{littenberg2015}, part of BayesWave \citep{cornish2015,cornish2021}, models the broadband part with a smooth spline and each line with a separate Lorentzian.  Such on-source estimates are more reliable for parameter estimation than off-source averages \citep{chatziioannou2019}, and uncertainty in the PSD affects the resulting inference \citep{rover2011,talbot2020,biscoveanu2020,edwards2015}.  We ask whether one free-knot spline on the log PSD can represent both the broadband noise and the lines, with calibrated uncertainty.  For averaged spectra the free-knot spline recovers a PSD of broadband noise and narrow lines, and its bands cover the broadband noise at close to the nominal rate, although coverage next to narrow lines is below nominal.  For single segments, BayesLine is more accurate, while the free-knot spline's wider bands cover the broadband noise at the nominal rate, and it runs 17--20 times faster.

For survival data, the hazard often has local or abrupt features, such as a high early risk that falls quickly, a peak in recurrence some time after treatment, or a change when treatment or policy changes.  Penalised piecewise-exponential additive models \citep{bender2018} smooth the log hazard with a single smoothing parameter, and so share the difficulty of other penalised splines with such features.  Change-point models with a piecewise-constant hazard and random cut points \citep{arjas1994,green1995} follow abrupt changes but represent a smooth hazard only as a staircase.  HARE \citep{kooperberg1995} selects knots for the log hazard adaptively but gives no uncertainty bands.  Free-knot B-splines for the hazard have been sampled by reversible jump \citep{sharef2010}, as have piecewise-linear splines with random knots for the log hazard \citep{chapple2020}, including the log baseline hazard of a Cox model \citep{zhang2026}.  In both, the spline coefficients are sampled alongside the knots.  Here the piecewise-exponential likelihood is a Poisson likelihood with an offset \citep{holford1980,laird1981}, so the augmentation of Section~\ref{sec:augment} gives the marginal likelihood of the knots in closed form, and the knots are sampled exactly as for the other likelihoods, with no proposal to tune.

Our contributions are as follows.  First, we update each knot by slice sampling on the interval between its neighbours, the exact support of its full conditional.  We found no earlier use of slice sampling for knot positions, which existing samplers move by random-walk or locality-based proposals \citep{denison1998,dimatteo2001}, or by gradient-based joint proposals \citep{li2013}.  

Second, we use data augmentation to reuse the closed-form marginal likelihood for six likelihoods, placing the $g$-prior on the weighted design, a variant of information-based $g$-priors for generalised linear models \citep{sabanes2011,li2018}.  We are not aware of earlier free-knot samplers built on P\'{o}lya--Gamma or auxiliary-mixture augmentation.  We also extend the normal-mixture representation of the log periodogram \citep{carter1997} to averages of periodograms, and for Student-$t$ returns fit a normal mixture directly to the log-$F$ noise, rather than introducing a latent scale variable as is usual in stochastic volatility models \citep{chib2002}.  

Third, births are residual-weighted.  A knot is proposed in a segment chosen with probability proportional to its residual sum of squares, and block moves insert or delete the $d+2$ knots that a narrow peak needs, targeted in the same way.    These are data-informed proposals in the sense of \citet{brooks2003}, unlike the locality heuristic of BARS, which proposes a new knot near a randomly chosen existing one \citep{dimatteo2001}.  A related move in Lévy adaptive B-spline regression adds a whole basis function with its own knots \citep{park2021}, whereas ours inserts the knots into the single knot sequence of the spline.

Fourth, we relate under-coverage to the logarithmic cost of a knot and to the conditional Lindley paradox \citep{som2016}, and for spectra lower that cost by a fractional penalty that we interpret as a fractional Bayes factor \citep{ohagan1995}.  

Fifth, we assess calibration more fully than is usual for adaptive smoothers.  We assess pointwise coverage at several nominal levels, interval scores \citep{gneiting2007}, coverage of simultaneous bands, and simulation-based calibration \citep{talts2018}.   We then apply the method to gravitational-wave detector noise.  

The methods are implemented in the R package \texttt{freebie} (FREE-knot B-splines Integrated Exactly)\footnote{\url{https://github.com/mcthedwards/freebie}}.  

We structure the paper as follows.  Section~\ref{sec:model} gives the model and the closed-form marginal likelihood, and Section~\ref{sec:sampler} describes the MCMC sampler.  Section~\ref{sec:augment} extends both to non-Gaussian likelihoods by data augmentation.  Section~\ref{sec:sims} then reports findings from simulation studies, while Section~\ref{sec:gw} shows an application to gravitational-wave detector noise.  Further, Section~\ref{sec:real} shows other real-data examples, and Section~\ref{sec:discussion} discusses limitations and extensions.

\section{Model and exact marginalisation}\label{sec:model}

We first describe the method for Gaussian regression,
\begin{equation}\label{eq:gauss}
y_i = f(x_i) + \varepsilon_i, \quad \varepsilon_i \overset{\text{iid}}{\sim} \mathrm{N}(0, \sigma^2), \quad i = 1, \dots, n,
\end{equation}
where everything can be integrated in closed form.  Section~\ref{sec:augment} extends this to other likelihoods by data augmentation \citep{vandyk2001}.  For each likelihood, latent variables are introduced so that, given them, a working response follows a model of the form \eqref{eq:gauss} with known, unequal variances; exactly for Pólya--Gamma augmentation and to a close approximation for the normal-mixture representations \citep{albert1993,fs2009,polson2013}.

\subsection{B-splines}\label{sec:bsplines}

Consider the observations $(x_i, y_i)$ for $i = 1, 2, \ldots, n$ with $x$ rescaled to $[0, 1]$.  The regression function $f$ is a spline of degree $d$ with $\kappa$ interior knots $\xi = (\xi_1 < \dots < \xi_\kappa)$,
\begin{equation}\label{eq:spline}
f(x) = \sum_{j=1}^{p} \beta_j B_j(x;\xi), \qquad p = \kappa + d + 1,
\end{equation}
where $B_j$ are B-splines on the extended knot sequence with boundary knots at 0 and 1.  Writing $X$ for the $n \times p$ design matrix with entries $X_{ij} = B_j(x_i;\xi)$, the model is $y = X\beta + \varepsilon$.  Natural cubic splines ($d = 3$, $f'' = 0$ at both boundary knots, as in BARS \citep{dimatteo2001}) are obtained by local column operations on the first two and last two columns, which gives $p = \kappa + 2$ columns and keeps $X^\top X$ banded.  

Natural cubic splines are the default for Gaussian, count, binary, and survival data, whereas linear splines ($d = 1$) are the default for log spectra and log volatility.  A narrow spectral line can be represented by three close knots forming a triangle, and a sudden rise in volatility followed by a slower decay can be modelled by a few close knots, i.e., a linear spline can change slope abruptly at a knot, so a steep segment between two close knots captures the rise and segments of decreasing slope the decay, whereas with distinct knots a cubic spline has continuous $f'$ and $f''$ and rounds off or overshoots such changes.

Note that an intercept with a flat prior is separated from the spline part.  Since the constant function lies in the span of the basis, this changes the formulae below only by replacing $y^\top y$ and the explained sum of squares by their centred versions, and $p$ and $n$ by $p-1$ and $n-1$.

\subsection{Priors}\label{sec:priors}

Consider the following priors:
\begin{eqnarray*}
\kappa &\sim& \mathrm{Uniform}\{1,\dots,\kappa_{\max}\}, \\
p(\xi\mid\kappa) &=& \kappa!\ \text{ on } 0<\xi_1<\dots<\xi_\kappa<1, \\
\beta \mid \sigma^2, g, \xi &\sim& \mathrm{N}\big(0,\ g\sigma^2 (X^\top X)^{-1}\big), \\
\sigma^2 &\sim& \mathrm{IG}(a_0, b_0), \\
p(g) &=& \tfrac{a-2}{2}(1+g)^{-a/2}.
\end{eqnarray*}

The hyper-$g$ prior is most conveniently handled through the shrinkage factor 
\begin{equation}
    u = \frac{g}{1+g} \sim \mathrm{Beta}\left(1, \frac{a}{2}-1\right). 
\end{equation} 
We choose $a = 3$ (within the range $(2, 4]$ recommended by \citet{liang2008}), so that $u \sim \text{Beta}(1, 1/2)$.  

We use uniform order statistics for the prior of the internal knots.  This is equivalent to a flat Dirichlet on the knot spacings.  That is, 
\begin{multline}
    (\xi_1 - 0, \xi_2 - \xi_1, \ldots, \xi_{\kappa} - \xi_{\kappa - 1}, 1 - \xi_{\kappa}) \sim \\ \mathrm{Dirichlet}_{\kappa+1}(\delta, \delta, \ldots, \delta),
\end{multline}
with $\delta = 1$ (as in BARS \citep{dimatteo2001}).  Note that $\delta = 1$ is agnostic about spacing, whereas $\delta > 1$ penalises small gaps and $\delta < 1$ favours clustering.
For binary data, $x$ is replaced by its rank scaled to $[0,1]$ and the prior is truncated to configurations in which all $\kappa+1$ gaps are at least $n_0/n$, so that every segment contains at least about $n_0 = \max(10, \lceil\sqrt n\,\rceil)$ observations; the truncated prior has density $\kappa!/\{1-(\kappa+1)n_0/n\}^{\kappa}$.

We use a data dependent choice of $\kappa_{\max}$ and let $a_0 = b_0 = 10^{-3}$.

\subsection{Closed-form marginal likelihood}\label{sec:marginal}

Let $P = X(X^\top X)^{-1}X^\top$ be the orthogonal projection (hat) matrix.  Then the explained sum of squares and residual sum of squares are given by $\ESS = y^\top P y$ and $\RSS = y^\top y - \ESS$ respectively. 

Integrating $\beta$ out of the likelihood with respect to its prior gives 
\begin{equation}\label{eq:margbeta}
    y \mid \sigma^2, \xi, \kappa, g \sim \mathrm{N}(0, \sigma^2(I + gP)). 
\end{equation}

Since $P$ is a rank-$p$ projection, $\det(I+gP) = (1+g)^p$ and $(I+gP)^{-1} = I - uP$, and integrating $\sigma^2$ out of \eqref{eq:margbeta} with respect to its prior gives the following marginal likelihood
\begin{align}
p(y \mid \xi, \kappa, g) &\propto (1-u)^{p/2}\, b_n^{-a_n}, \label{eq:ml}\\
a_n &= a_0 + \tfrac{n}{2}, \nonumber \\
b_n &= b_0 + \tfrac12\left(\RSS + (1-u)\,\ESS\right). \nonumber
\end{align}

When the noise variance is known, as for the working response $\tilde y$ after the augmentations of Section~\ref{sec:augment} (with $\RSS$ and $\ESS$ computed from $W^{1/2}\tilde y$ and $W^{1/2}X$),
\begin{multline}\label{eq:mlknown}
\log p(\tilde{y}\mid\xi,\kappa,g) = \tfrac p2 \log(1-u) \\
- \tfrac12\left(\RSS + (1-u)\ESS\right) + \text{const},
\end{multline}
with a constant that depends on the latent variables but not on $(\xi, \kappa, g)$.  The fit term is linear in $\RSS + (1-u)\ESS$ when the variance is known and logarithmic when it is integrated out; \eqref{eq:mlknown} is the limit of \eqref{eq:ml} as the prior on $\sigma^2$ concentrates at 1.

At a given set of knots the sampler needs only $(\ESS, \RSS)$, which come from a banded Cholesky factor of $X^\top X$, updated locally when a knot moves.  Draws of the curve $f$ use 

\begin{eqnarray}
\sigma^2 \mid y,\xi,\kappa,g &\sim& \mathrm{IG}(a_n, b_n), \\
\beta \mid \sigma^2, y, \xi, \kappa, g &\sim& \mathrm{N}(u\hat\beta,\ u\sigma^2(X^\top X)^{-1}),
\end{eqnarray}
where $\hat{\beta}$ is the least squares estimate and the intercept $\beta_0 \mid \sigma^2, y \sim \mathrm{N}(\bar{y}, \sigma^2/n)$.  For the augmented models in Section \ref{sec:augment}, $\sigma^2 = 1$ and $\hat\beta$ and $X^\top X$ are replaced by their weighted versions.

\subsection{The price of a knot}\label{sec:price}

Inserting a knot (with $g$ held fixed) enlarges the spline space by one dimension, since the old space is nested in the new one.  For B-splines of any degree it adds one basis function.  If $\Delta \ge 0$ is the resulting increase in $\ESS$, the part of $y$ explained by the new column and not by the existing ones, then \eqref{eq:mlknown} changes by
\begin{equation}\label{eq:price}
-\tfrac12\log(1+g) + \tfrac u2\,\Delta .
\end{equation}

This is the log Bayes factor for the extra column at the current $g$.  The first term is a fixed Occam cost for the extra coefficient, whatever it contributes.  Since a knot adds one coefficient, this is the price of a knot.  The second term credits the improvement in fit, shrunk by the factor $u$.

If the column adds no signal beyond the existing columns and its position is fixed before seeing $y$, then $\Delta \sim \chi^2_1$ and the expected change is $-\tfrac12\log(1+g) + \tfrac u2 < 0$, since $\log(1+g) = -\log(1-u) > u$ for all $g > 0$.  A free knot, however, can be placed anywhere, and the marginal likelihood gives most weight to the positions where the new column happens to fit the noise, so a knot that fits only noise gains more than this calculation suggests.

The price of a knot rises with $g$, and posterior values of $g$ rise with the signal-to-noise ratio.  For fixed knots, \eqref{eq:mlknown} is maximised at $1 + \hat g = \ESS/p$ \citep[cf.][]{liang2008}.  At $g \approx n$, the unit-information prior under which BIC approximates the Bayes factor \citep{kass1995}, the price is $\tfrac12\log(1+n) \approx \tfrac12\log n$, the BIC penalty, and for larger $g$ it exceeds it.  Section~\ref{sec:penalty} explains why this cost can make the bands too narrow, and how we lower it.

For Gaussian data with $\sigma^2$ integrated out, \eqref{eq:price} holds approximately with $\Delta$ replaced by $\Delta/\hat\sigma^2$, where $\hat\sigma^2 = 2b_n/n$ estimates the noise variance; for a column that adds only noise, $\Delta/\hat\sigma^2$ is again approximately $\chi^2_1$.

\subsection{The knot penalty}\label{sec:penalty}

The Occam cost $\tfrac12\log(1+g)$ per coefficient in \eqref{eq:price} is a logarithmic penalty on model dimension.  For sieve priors, which place a prior on the number of basis functions and independent priors on the coefficients, \citet{rousseau2020} show in nonparametric regression that the posterior of the number of basis functions $p$ concentrates where the squared bias balances a term of order $(p\log n)/n$, rather than the variance $p/n$, so it favours models that are too small.  The bias can then exceed the posterior spread, and credible sets cover only after inflation by a factor of order $\sqrt{\log n}$.  A single $g$ adds to this.  Large-scale structure drives $g$ up, and with it the cost of every knot, including the knots needed for small features (an instance of the conditional Lindley paradox \citep{som2016}).  

With $g = n$ fixed, as in BARS, the cost per knot is $\tfrac12\log(1+n)$, essentially the BIC penalty, whatever the signal.  Under the hyper-$g$ prior the cost adapts to the signal, falling below the BIC penalty for weak signals and rising above it for strong ones.  The effect is largest where posterior values of $g$ are large, as for large samples with low noise and for averaged spectra.  Sections~\ref{sec:sim-gauss} and~\ref{sec:gw-sim} show the resulting loss of coverage when $g$ is large, and that lowering the cost of a knot, as we now describe, improves it.

To lower the cost, we replace $(1-u)^{p/2}$ in \eqref{eq:ml}--\eqref{eq:mlknown} by $(1-u)^{(1-\zeta)p/2}$, with $0 \le \zeta < 1$, which reduces the Occam cost per coefficient to $\tfrac12(1-\zeta)\log(1+g)$.  Equivalently, it multiplies the hyper-$g$ prior by $(1+g)^{\zeta p/2}$, which gives a proper prior on $g$ if and only if $\zeta p < a - 2$.  When this fails the prior is improper, but the posterior remains proper.  The penalty defines a single kernel in $(\kappa, g)$, and the posterior over the number of knots is defined with respect to it.  Normalising the prior on $g$ separately for each $\kappa$ would give different model probabilities.  In terms of $u$, the marginal likelihood and prior together are proportional to $(1-u)^{(1-\zeta)p/2 + a/2 - 2}$ times a bounded function of $u$, which is integrable on $(0,1)$ because $(1-\zeta)p + a > 2$, and $\kappa$ takes finitely many values.  The modified penalty can be read as a fractional Bayes factor \citep{ohagan1995}.  It has exactly the cost per coefficient of a fractional Bayes factor with training fraction $\phi = \{(1+g)^{\zeta} - 1\}/g \approx (1+g)^{-(1-\zeta)}$ (Appendix~\ref{app:fbf}).  At the unit-information scale $g \approx n$, $\zeta = \tfrac12$ thus corresponds to a training fraction of about $n^{-1/2}$, and smaller $\zeta$ to smaller fractions, with $\zeta \to 0$ recovering the full Bayes factor.

Lowering the cost too far lets knots accumulate on noise. From \eqref{eq:price}, a column that fits only noise and is chosen without reference to $y$ changes the log marginal likelihood by $-\tfrac12(1-\zeta)\log(1+g) + \tfrac u2\chi^2_1$, whose expectation is positive when $(1-\zeta)\log(1+g) < u$.  For $\zeta = 0.3$ this happens when $g < 1.14$ ($u < 0.53$), and since extra knots lower $g$, knots could then accumulate without limit.  To prevent this for such columns, we add a floor, setting the cost per coefficient to
\begin{equation}\label{eq:floor}
\tfrac12\big[(1-\zeta)\log(1+g) + \zeta\,u\big] \;>\; \tfrac u2 \qquad (g > 0).
\end{equation}
This keeps the expected change negative for a fixed noise-only column, because $\log(1+g) > u$, and changes the cost at large $g$ only by the constant $\zeta/2$, since $u \to 1$.  A free knot gains more than a fixed column, because it can be placed where it fits the noise best (Section~\ref{sec:price}), so the floor does not exclude runaway in general.  Sections~\ref{sec:sim-gauss} and~\ref{sec:gw-sim} report how often the number of knots reached its cap.

The logarithmic cost cannot be removed altogether.  Capping it at an AIC-like constant makes the number of knots run to its maximum.  A free knot is not equivalent to one prespecified additional coefficient.  The sampler also moves it to where it fits the noise best, and the best of many candidate positions can earn a gain of order $\log n$.  The logarithmic cost therefore does two jobs; it charges for the extra coefficient, and it offsets the extra gain a knot obtains by choosing its own position.  Only the first can be reduced safely.

For spectra we use $\zeta = 0.3$ with the floor \eqref{eq:floor} at every $K$.  Section~\ref{sec:gw-sim} reports its effect for $K = 16$.  All other likelihoods keep $\zeta = 0$.  On Gaussian data, $\zeta = 0.3$ widened the bands by 1--8\% and improved coverage only where $g$ was large (Section~\ref{sec:sim-gauss}).

\section{Sampling}\label{sec:sampler}

Algorithm~\ref{alg:sweep} gives one sweep of the MCMC sampler.  The state is $(\xi, \kappa, g)$, plus latent variables in the augmented models. The coefficients $\beta$ and the variance $\sigma^2$ are integrated out of every update of the state and are drawn afresh in each sweep from their conditionals, only to update the latent variables and to record the curve $f$. 

\begin{algorithm}[ht]
\caption{One sweep of the sampler.}\label{alg:sweep}
\begin{algorithmic}[1]
\State With probability $p_{\text{block}}$ (spectra and volatility only) attempt a block birth or death of $q$ knots (Section~\ref{sec:block}); otherwise choose birth, death or a within-model sweep with probability $1/3$ each.
\State \textbf{Within-model} ($\kappa$ fixed): update each $\xi_j$ by the neighbour-bracketed slice sampler (Section~\ref{sec:slice}).
\State \textbf{Birth or death} ($\kappa \to \kappa \pm 1$): residual-weighted proposal, accepted with the closed-form marginal likelihood ratio (Section~\ref{sec:rj}).
\State Update $g$ by slice sampling $u = g/(1+g)$ with initial bracket $(0,1)$ (Section~\ref{sec:slice}).
\State Draw $\sigma^2 \sim \mathrm{IG}(a_n, b_n)$ (Gaussian data; $\sigma^2 = 1$ in augmented models), then $\beta \mid \sigma^2 \sim N\big(u\hat\beta,\ u\sigma^2(X^\top W X)^{-1}\big)$ with $W = I$ for Gaussian data (Section~\ref{sec:model}); store $f = \beta_0 + X\beta$.
\State In augmented models, update the latent variables given $f$ (Section~\ref{sec:augment}).
\end{algorithmic}
\end{algorithm}

Steps 1–4 in Algorithm~\ref{alg:sweep} use the marginal likelihood with $\beta$ (and $\sigma^2$) integrated out.  $\beta$ is then drawn from its full conditional immediately before the latent variables, which is a valid ordering of the partially collapsed Gibbs sampler \citep{vandyk2008}.

\subsection{Neighbour-bracketed slice sampler}\label{sec:slice}

\begin{figure}[ht]
\centering
\includegraphics[width=0.48\textwidth]{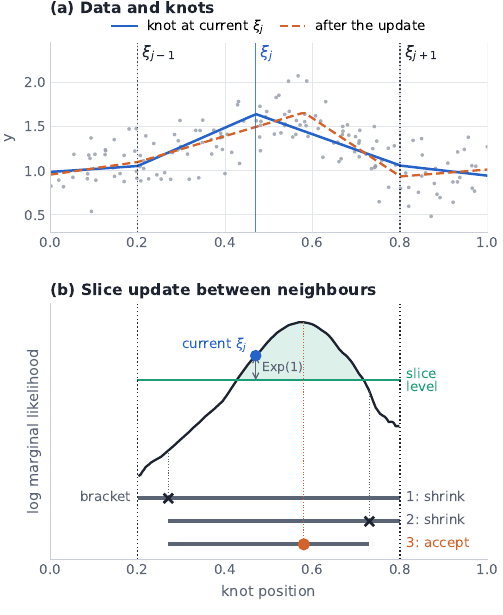}
\caption{The neighbour-bracketed slice update of one knot.  (a): Data, the two neighbouring knots and the knot being updated.  (b): The log marginal likelihood as a function of the knot position.  A level is drawn below the current value.  The bracket starts as the whole distance between the neighbours, and each draw that falls outside the slice narrows the bracket towards the current position until a draw is accepted.}
\label{fig:slice}
\end{figure}

Under the ordered-uniform prior, the full conditional of $\xi_j$ is 
\begin{multline}
p(\xi_j \mid \xi_{-j}, \kappa, g, y) \propto p(y \mid \xi, \kappa, g) \\ \times  \mathbf 1\{\xi_{j-1} < \xi_j < \xi_{j+1}\},
\end{multline}
with $\xi_0 = 0$ and $\xi_{\kappa+1} = 1$.  Because this support is known exactly, the slice sampler needs no step size or stepping-out phase.  It takes the whole gap $(\xi_{j-1}, \xi_{j+1})$ as its initial bracket (for binary data $(\xi_{j-1} + n_0/n,\ \xi_{j+1} - n_0/n)$, the support under the truncated prior) and narrows after each rejected proposal (Algorithm~\ref{alg:slice}; \citep{neal2003}).  The bracket always contains $\xi_j$, so every knot moves whenever the within-model update is chosen, and no proposal is rejected (Figure~\ref{fig:slice}).

\begin{algorithm}[htbp]
\caption{Neighbour-bracketed slice update of knot $\xi_j$}\label{alg:slice}
\begin{algorithmic}[1]
\State $\eta \gets \log p(y \mid \xi, \kappa, g) - E$, \ $E \sim \mathrm{Exp}(1)$ \\
\Comment{level of the slice}
\State $(a, b) \gets (\xi_{j-1}, \xi_{j+1})$ \\
\Comment{initial bracket}
\Loop
  \State draw $\xi_j^\ast \sim \mathrm{Uniform}(a, b)$
  \State \textbf{if} $\log p(y \mid \xi_j^\ast, \xi_{-j}, \kappa, g) > \eta$ \textbf{then return} $\xi_j^\ast$
  \State \textbf{if} $\xi_j^\ast < \xi_j$ \textbf{then} $a \gets \xi_j^\ast$ \textbf{else} $b \gets \xi_j^\ast$ \\
  \Comment{narrow bracket towards $\xi_j$}
\EndLoop
\end{algorithmic}
\end{algorithm}

The shrinkage factor $u$ is updated in the same way.  Its support $(0,1)$ is the initial bracket, the target is $p(y \mid \xi, \kappa, g)$ times the $\mathrm{Beta}(1, a/2-1)$ prior on $u = g/(1+g)$, and no stepping out is needed.  Since $\RSS$ and $\ESS$ do not depend on $u$, this update costs almost nothing, even when the posterior of $u$ is close to 1.

\subsection{Residual-weighted reversible jump}\label{sec:rj}

Because $\beta$ and $\sigma^2$ are integrated out, a birth adds only a knot position and a death removes one.  No coefficients are proposed, the new knot is mapped by the identity, and the Jacobian in the dimension-matching condition of \citet{green1995} is 1.

A birth chooses one of the $\kappa+1$ segments $I_J = (\xi_{J-1}, \xi_J)$, $J = 1,\dots,\kappa+1$, with probability
\begin{equation}\label{eq:pi-birth}
\pi_J \propto \left(\sum_{i:\, x_i \in I_J} r_i^2 + \epsilon\right)^{\gamma},
\end{equation}
and draws the new knot $\xi^\ast$ uniformly within it.  Here $r_i$ are the residuals of the least-squares fit at the current knots (in augmented models, of the weighted fit, $r_i = w_i^{1/2}(\tilde y_i - \hat f_i)$, so that segments are compared on the noise scale), and the sum runs over the observations whose covariate lies in $I_J$.  Segments that are fitted badly are therefore proposed more often.  The exponent term $\gamma$ sets how strongly births favour badly fitted segments (the default $\gamma = 1$ means proportional to the segment’s residual sum of squares).  The constant $\epsilon = 10^{-6}$ only keeps every proposal probability positive, i.e., knots can lie closer together than the observations, leaving segments with no data and zero residual sum of squares, and without $\epsilon$ a knot there could be removed by a death but never proposed by a birth.  Its value affects efficiency, not the target.  A death removes one of the $\kappa$ knots chosen uniformly and residual weighting enters deaths only through the reverse birth probability in their acceptance ratio.

\begin{figure}[ht]
\centering
\includegraphics[width=0.48\textwidth]{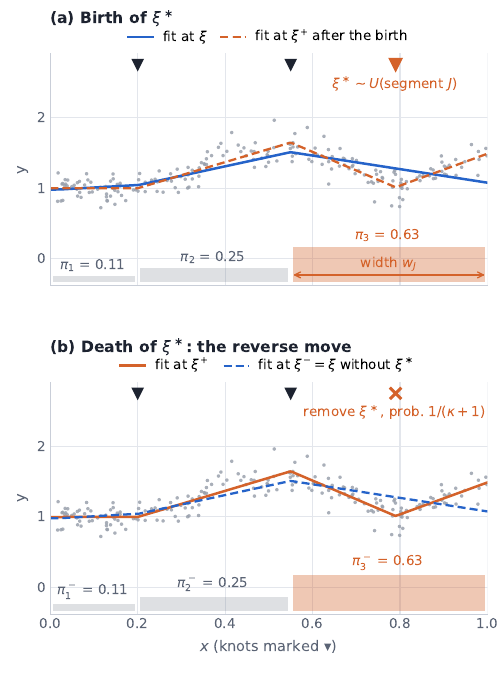}
\caption{Residual-weighted birth and its reverse.  (a): A birth chooses segment $J$ with probability $\pi_J$ proportional to its residual sum of squares and places $\xi^\ast$ uniformly within it.  (b): The reverse death removes $\xi^\ast$ with probability $1/(\kappa+1)$.  The probability of re-proposing it is computed from the fit without $\xi^\ast$, which is the configuration the birth started from.}
\label{fig:rj}
\end{figure}

Residual weighting is a data-informed proposal in the sense of \citet{brooks2003} and \citet{gagnon2021}.  It differs from the locality heuristic of BARS, which proposes a new knot near a randomly chosen existing one \citep{zhou2001,dimatteo2001}, and from \citet{denison1998}, who propose new knots away from existing ones.

The ordered-uniform prior contributes a factor $\kappa+1$, which cancels the probability $1/(\kappa+1)$ of choosing $\xi^\ast$ in the reverse death.  When the prior is truncated (Section~\ref{sec:model}), the ratio of its normalising constants, $\{1-(\kappa+1)n_0/n\}^{\kappa}/\{1-(\kappa+2)n_0/n\}^{\kappa+1}$, remains in the acceptance ratio, and a birth that would leave a gap shorter than $n_0/n$ is rejected.

A birth giving knots $\xi^{+}$ is accepted with probability
\begin{multline}\label{eq:rj-birth}
\alpha_{\mathrm{birth}} \\ = 
\min\left\{1,\ \frac{p(y \mid \xi^{+}, \kappa+1, g)}{p(y \mid \xi, \kappa, g)}\ \frac{d_{\kappa+1}}{b_\kappa}\ \frac{|I_J(\xi)|}{\pi_J(\xi)}\right\},
\end{multline}
where $|I_J(\xi)|$ is the length of the chosen segment and $b_\kappa$, $d_\kappa$ are the probabilities of proposing a birth and a death with $\kappa$ knots ($1/3$ each, adjusted at $\kappa = 1$ and $\kappa_{\max}$). 

The death of $\xi_j$, giving knots $\xi^{-}$, is accepted with probability
\begin{multline}\label{eq:rj-death}
\alpha_{\mathrm{death}} \\ = \min\Big\{1,\ \frac{p(y \mid \xi^{-}, \kappa-1, g)}{p(y \mid \xi, \kappa, g)} 
 \frac{b_{\kappa-1}}{d_\kappa}\,\frac{\pi_J(\xi^{-})}{|I_J(\xi^{-})|}\Big\},
\end{multline}
where $I_J(\xi^-)$ is the segment of $\xi^{-}$ that contains $\xi_j$, and $\pi_J(\xi^{-})$ is computed from the residuals of the fit at $\xi^{-}$, the configuration from which the reverse birth would start (Figure~\ref{fig:rj}).  

The weights \eqref{eq:pi-birth} depend only on the current state and the data, not on earlier iterations, so they define a valid proposal, and \eqref{eq:rj-birth}--\eqref{eq:rj-death} use the exact forward and reverse proposal probabilities, so the pair of moves satisfies detailed balance. Since $\epsilon > 0$, every knot that a death can remove can also be proposed by a birth.

\subsection{Block moves for narrow features}\label{sec:block}

\begin{figure}[ht]
\centering
\includegraphics[width=0.5\textwidth]{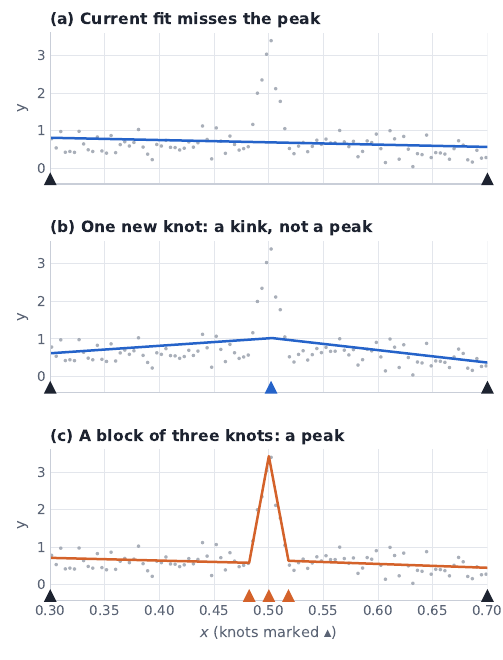}
\caption{Why narrow features need block moves.  One extra knot in a linear spline produces a kink and gains little.  Three close knots produce a peak.  The block birth proposes all three at once, centred on a large residual.}
\label{fig:block}
\end{figure}

A narrow peak in a degree-$d$ spline needs $q = d + 2$ knots close together, the smallest set that defines a single B-spline bump with the floor unchanged on both sides.  A single new knot there gives only a kink, which captures a small part of the peak, so building the peak one knot at a time relies on a sequence of intermediate states that the chain may take long to reach.  Figure~\ref{fig:block} illustrates this.

A block birth therefore chooses an observation $x_i$ with probability proportional to $(r_i^2 + \epsilon)^{\gamma_b}$, with $\gamma_b = 2$ so that the largest residual dominates, draws a centre
\begin{equation}
    c \sim \mathrm{Uniform}(x_i - h/2,\ x_i + h/2),
\end{equation} 
and draws the $q$ knots independently from $\mathrm{Uniform}(c - h,\ c + h)$.  Here $h$ is 1.5 times the spacing between neighbouring observations (e.g., 1.5 frequency bins for a spectrum and 1.5 days for volatility), so the new knots surround the chosen observation and can form a peak a few observations wide.  

A block death removes a seed knot and its $q - 1$ nearest neighbours if they span less than $2h$, the largest span a block birth can produce, so each block death reverses a possible block birth. The proposal densities of both moves are computed exactly, the birth density summing over all centres that could have produced the block. 

The constants $p_{\text{block}}$, $h$ and $\gamma_b$ affect only the efficiency of the sampler, not its target.

\subsection{Banded local updates}\label{sec:banded}

A B-spline of degree $d$ depends on $d+2$ consecutive knots, so moving one knot changes only the $d+2$ basis columns that involve it, and with the observations sorted by $x$, these columns are non-zero only on a contiguous range of rows.  Because each basis function overlaps only its neighbours, $X^\top X$ (or $X^\top W X$ in the augmented models) is banded with bandwidth $d$, and so too is its Cholesky factor.

The sampler therefore stores only the band, and after a knot move recomputes just the affected part of $X^\top X$, of $X^\top y$, and of the Cholesky factor.  For natural splines this holds except for the knots nearest each boundary, whose moves change the combined boundary columns, so that the band is recomputed in full.  Births, deaths and block moves insert or remove columns and shift every column after them, so for each proposal the sampler recomputes the basis and the band, computing each entry of $X^\top X$ only over the rows where both columns are non-zero.  In the augmented models the latent weights change every row once per sweep, and the band is then recomputed in full as well.  A local update gives the same $X^\top X$, $X^\top y$, and Cholesky factor as recomputing them from scratch, up to rounding error, so $\RSS$, $\ESS$ and the marginal likelihood are unchanged.  The local update is faster, not approximate.

\subsection{Validity of the sweep}\label{sec:validity}

Each move in the MCMC sampler leaves the posterior invariant; the slice updates of the knots and of $u$ by \citet{neal2003}, births and deaths and the block moves because their acceptance ratios use the exact forward and reverse proposal probabilities, so that each pair satisfies detailed balance (Sections~\ref{sec:rj} and~\ref{sec:block}), and the draws of $(\beta, \sigma^2)$ and of the latent variables because they are draws from full conditionals.  The sweep applies these moves in turn, so it also leaves the posterior invariant.  Simulation-based calibration of the whole sampler, including births, deaths and block moves, confirms this empirically (Section~\ref{sec:sim-sbc}).

\section{Non-Gaussian data by augmentation}\label{sec:augment}

Each non-Gaussian model is written so that, given latent variables $s$, a working response is Gaussian with known observation-specific variances \citep{albert1993,fs2006,polson2013}, 
\begin{equation}\label{eq:working}
\tilde y_i = f(x_i) + \mu_i + \sqrt{v_i}\,z_i, \quad z_i \sim \text{N}(0,1).
\end{equation}
With $W = \mathrm{diag}(1/v_i)$ this is a unit-variance regression on the weighted design $W^{1/2}X$, so \eqref{eq:mlknown} applies to the weighted statistics and the sampler of Section~\ref{sec:sampler} runs unchanged.  After each sweep, the latent variables are redrawn given the current $f$, as in any data-augmentation sampler \citep{vandyk2001}.  Two kinds of latent variable give this form:

\begin{enumerate}
    \item \textbf{Normal mixtures. } When the model can be written as $\tilde y_i = f_i + \varepsilon_i$, where $\varepsilon_i$ has a known non-Gaussian density, that density is approximated by a normal mixture $\sum_c \pi_c \text{N}(m_c, v_c)$ fitted once to the known noise density and then held fixed \citep{kim1998,omori2007}.  Given the current curve $f$, each observation gets a label $s_i \in \{1,\dots,C\}$, indicating its component, drawn from 
    \begin{multline}\label{eq:labels}
      \Pr(s_i = c \mid \tilde y_i, f_i) \\
      \propto \pi_c\, v_c^{-1/2} \exp\left\{-\frac{(\tilde y_i - f_i - m_c)^2}{2v_c}\right\}.
    \end{multline}
    Given $s_i$, the noise is $\text{N}(m_{s_i}, v_{s_i})$, so $\tilde y_i$ has the form \eqref{eq:working} with $\mu_i = m_{s_i}$ and $v_i = v_{s_i}$.

     \item \textbf{P\'olya--Gamma variables. } Suppose observation $i$ contributes a likelihood factor $(e^{\psi_i})^{a_i}/(1 + e^{\psi_i})^{b_i}$, where $\psi_i = f(x_i) + \mu_i$ is a log-odds and $\mu_i$ a known offset.  Given a P\'olya--Gamma variable $\omega_i$, this factor is proportional, as a function of $\psi_i$, to the likelihood of an observation $\tilde y_i = (a_i - b_i/2)/\omega_i$ from $\text{N}(\psi_i, 1/\omega_i)$ \citep{polson2013}.  This is \eqref{eq:working} with $v_i = 1/\omega_i$, and no approximation is involved.  Each $\omega_i$ is drawn exactly from its conditional distribution $\PG(b_i, \psi_i)$, which for integer $b_i$ is a sum of $b_i$ independent $\PG(1, \psi_i)$ variables.
\end{enumerate}

We consider six likelihoods, chosen so that together they use both kinds of latent variable; normal mixtures, applied either directly to a log-noise density (spectral density and volatility estimation) or after the auxiliary step for counts (Poisson regression and piecewise-exponential hazard estimation), and Pólya--Gamma variables (logistic and negative binomial regression).  They also present different difficulties for free knots; little information per observation (binary data), information that fades over time as the risk set shrinks (survival), narrow features on a smooth background (spectral lines), and abrupt changes (volatility bursts).  The six scenarios are:

\begin{itemize}

\item \textbf{Spectra.}  Here $x_i$ is the $i$th Fourier frequency and $f = \log\tilde S$, the log of the window-smoothed spectrum.  With $\bar P_i$ the average of $K$ tapered periodograms at frequency $x_i$, the working response is $\tilde y_i = \log\bar P_i = f(x_i) + \log G_i$, where $G_i \sim \mathrm{Gamma}(K,K)$ under the conditions of Section~\ref{sec:welch}.  A normal mixture is fitted to the density of $\log G_i$ for each value of $K$ (the number of segments averaged), extending the mixture for $K = 1$ of \citet{carter1997}.

\item \textbf{Time-varying volatility.} Here $x_i$ is the time of the $i$th return.  Returns $r_i = e^{f(x_i)/2}T_i$ with $T_i \sim t_\nu$ give the working response $\tilde y_i = \log r_i^2 = f(x_i) + \log T_i^2$, with $T_i^2 \sim F(1,\nu)$.  To allow zero returns, a small constant ($10^{-8}$ times the mean squared return) is added to $r_i^2$.  Thus $e^{f/2}$ is the scale of the returns, and their standard deviation, the volatility, is $e^{f/2}\{\nu/(\nu-2)\}^{1/2}$, or $e^{f/2}$ for Gaussian returns ($\nu = \infty$).  A normal mixture is fitted to the density of $\log T_i^2$.  For Gaussian returns this is the $\log\chi^2_1$ representation used in stochastic volatility models \citep{kim1998,omori2007}, but here $f$ is a smooth deterministic function of time rather than a latent autoregressive process \citep{starica2005}.  The mixture is fitted in advance for each $\nu$, so $\nu$ is not sampled.  Instead we fit $\nu = 5$, for heavy-tailed returns, and $\nu = \infty$, and keep the fit with the larger approximate leave-one-out predictive density of the returns \citep[PSIS-LOO;][]{vehtari2017}, which needs only the posterior draws of $f$.

\item \textbf{Poisson counts.} Auxiliary mixture sampling \citep{fs2006,fs2009} views $y_i$ as the number of events in $[0,1]$ of a Poisson process with rate $\lambda_i = e^{f(x_i)}$. Two latent times are introduced: the time of the $y_i$th event, $\Gamma_i/\lambda_i$ with $\Gamma_i \sim \mathrm{Gamma}(y_i, 1)$, and the waiting time from that event to the next, $E_i/\lambda_i$ with $E_i \sim \mathrm{Exp}(1)$. The count is $y_i$ exactly when the $y_i$th event occurs by time 1 and the next one after it, and integrating the two times over these values gives back the Poisson likelihood, so the augmentation is exact. A zero count has no $y_i$th event and uses only the waiting time, from time 0 to the first event. Since $-\log(\Gamma_i/\lambda_i) = f(x_i) - \log\Gamma_i$ and $-\log(E_i/\lambda_i) = f(x_i) - \log E_i$, minus the log of each time is a working response with noise $-\log\Gamma_i$ or $-\log E_i$. Each noise density is approximated by a normal mixture.  $-\log\Gamma_i$ depends on $y_i$, so each count has its own mixture (for $y_i = 1$ it coincides with that of $-\log E_i$).

\item \textbf{Survival.} Follow-up is partitioned into $M = 100$ intervals of equal width, where interval $j$ (with midpoint $x_j$) records $d_j$ events and total time at risk $R_j$.  Assuming a hazard $\lambda_j$ that is constant within each interval, the likelihood for right-censored data is proportional to $\prod_{j=1}^M \mathrm{Poisson}(d_j \mid \lambda_j R_j)$ \citep{holford1980,laird1981,bender2018}. We therefore model the log hazard $f(x_j)$ with the free-knot Poisson model above, with offset $\log R_j$, on the intervals with $R_j > 0$.  Because sparse events in late follow-up can lead an overly flexible spline to fit noise, we cap the number of B-splines at $\min(30, \lfloor D/D_0\rfloor)$, where $D = \sum_j d_j$ is the total number of events and $D_0 = \max(10, \lceil\sqrt{D}\,\rceil)$.  This is the binary-data cap with events in place of observations.  With natural cubic splines, at least 50 events are needed for one interior knot.  With fewer, the log hazard is linear in time.

\item \textbf{Logistic regression.} Here $a_i = y_i$, $b_i = 1$ and $\mu_i = 0$.  A segment between knots can contain only zeros or only ones, and the log-odds then diverge; knots are therefore placed on the rank scale of $x$ with at least $n_0$ observations in every segment, using the truncated prior of Section~\ref{sec:model}, and the number of B-splines is capped at $p_{\max} = \min(30, \lfloor n/n_0\rfloor)$.

\item \textbf{Negative binomial regression.}  With mean $e^{f(x_i)}$ and size $r$, the likelihood has the form above with $a_i = y_i$, $b_i = y_i + r$ and $\mu_i = -\log r$.  The size $r$ is updated by a Metropolis--Hastings step that proposes $r'$ by a random walk on $\{1,\dots,50\}$ and redraws $\omega$ given $r'$; since $\omega$ is drawn from its conditional, the acceptance ratio involves the negative binomial likelihood, the prior $p(r) \propto 1/r$, the proposal probabilities, and the change in the $g$-prior density of $\beta$, which is defined on the $\omega$-weighted design.

\end{itemize}

Pólya--Gamma augmentation is exact.  The normal mixtures for log-Gamma and log-$F$ noise are approximations, whose effect can be checked and removed by importance reweighting to the exact likelihood; it changes the results very little when the noise model is correct (Appendix~\ref{app:is}).  The auxiliary mixtures for Poisson counts and hazards need more care.  \citet{gardini2026} show that normal-mixture approximations to the negative log-Gamma density misfit its tails, so that extreme residuals can miscalibrate the posterior, and that this is not visible in the chains.  We therefore fit each mixture to the exact log density, with additional components in the tails, so that it is accurate down to tail probabilities of $10^{-6}$, and verify the resulting sampler against an exact one (Appendix~\ref{app:aux}).

\subsection{The $g$-prior under augmentation}\label{sec:gprior}

Let $s$ denote the latent variables (mixture labels, latent times, or P\'olya--Gamma variables), and $W_s$ the weights they imply.  Given $s$, the $g$-prior is placed on the weighted design, 
\begin{equation}
    \beta \mid g, s \sim N\big\{0,\ g(X^\top W_s X)^{-1}\big\},
\end{equation} 
because this keeps the marginal likelihood \eqref{eq:mlknown} in closed form.  Because the prior depends on $s$, the full conditional of $s$ is proportional to $p(y, s \mid f)\,p(\beta \mid g, s)$.  The update of $s$ in Section~\ref{sec:latent} samples from $p(s \mid y, f) \propto p(y, s \mid f)$ and so ignores the prior factor $p(\beta \mid g, s)$.  We use this draw as a Metropolis--Hastings proposal $s'$, keeping $\beta$, $g$ and the knots fixed.  Because the proposal density is proportional to $p(y, s \mid f)$, that term cancels from the Metropolis--Hastings ratio, and the acceptance probability depends only on the prior factor,
\begin{equation}\label{eq:accept}
\min\left\{1,\ \frac{p(\beta \mid g, s')}{p(\beta \mid g, s)}\right\},
\end{equation}
where
\begin{multline}\label{eq:betaprior}
    \log p(\beta \mid g, s) = 
    \tfrac12 \log\lvert X^\top W_s X\rvert \\ - \frac{1}{2g}\sum_{i=1}^n w_i\{f(x_i) - \bar f\}^2 + \text{const},
\end{multline}
$w_i$ are the diagonal elements of $W_s$, $\bar f$ is the $w$-weighted mean of the current curve, and the determinant is taken over the $p - 1$ dimensions left after centring (Section~\ref{sec:model}).

The prior depends on $s$ only through $W_s$, so only the weights enter the ratio.  All of $s$ is accepted or rejected together; across the six likelihoods, 86--98\% of proposals are accepted on average.  Because $s$ depends on the data, so does the prior, as for the observed-information $g$-priors of \citet{li2018}.  The sampler therefore targets the density proportional to $p(y, s \mid f)\,p(\beta \mid g, s)\,p(g)\,p(\xi, \kappa)$, a posterior under a prior that depends on the data through $s$.  Reweighting the draws to a $g$-prior with fixed weights, the latent weights averaged over the burn-in, removes this dependence and changes the RMSE and coverage by at most 0.001 and 0.002 (Appendix~\ref{app:is}).

\subsection{Updating the latent variables}\label{sec:latent}
Given the latent variables $s$, the model is a weighted Gaussian regression, so the moves of Section~\ref{sec:sampler} target $p(\xi, \kappa, g \mid s, y)$ with $\beta$ and $\sigma^2$ integrated out, after which $\beta$ is drawn from its conditional; together these are an exact draw of $(\xi, \kappa, g, \beta)$ given $s$, a partially collapsed Gibbs step \citep{vandyk2008}. The sweep then redraws $s$ given $f = \beta_0 + X\beta$:
\begin{itemize}
\item \textbf{Mixture labels.}  Each $s_i$ is drawn from its discrete conditional \eqref{eq:labels}.  For Poisson counts the labels of each count are restricted to the components of the mixture for that count.
\item \textbf{Latent times (Poisson).} The time of the $y_i$th event is $\tau_{i2} \sim \mathrm{Beta}(y_i, 1)$, which does not depend on $f$, and the waiting time to the next event is $1 - \tau_{i2} + E_i/\lambda_i$ with $E_i \sim \mathrm{Exp}(1)$ \citep{fs2006}.
\item \textbf{P\'olya--Gamma variables.} $\omega_i \sim \PG(b_i, \psi_i)$ is drawn exactly as the sum of $b_i$ draws from $\PG(1, \psi_i)$, each by the accept--reject sampler of \citet{polson2013}.  The cost is therefore proportional to $b_i = y_i + r$ for the negative binomial.
\end{itemize}
Because the $g$-prior is placed on the weighted design, the new $s$ is accepted with the probability given in Section~\ref{sec:gprior}. As in any data-augmentation sampler, dependence between $s$ and the knots can slow mixing, in particular for very unbalanced binary data \citep{johndrow2019}.

\section{Simulation studies}\label{sec:sims}

\subsection{Design}\label{sec:sim-protocol}

\subsubsection{Default settings} 

Every \texttt{freebie} fit in this section uses the package defaults for its likelihood (Table~\ref{tab:defaults}), with two exceptions: the Gaussian benchmark caps the number of B-splines at $\min(100, \lfloor n/4 \rfloor)$, so that the cap grows with $n$ (Section~\ref{sec:sim-gauss}), and the negative binomial fits keep knots at least 2.5\% of the range of $x$ apart (Section~\ref{sec:sim-glm}).  The correctness checks of Section~\ref{sec:sim-sbc} use the configurations given there.  No setting is tuned to a dataset or a truth.

\begin{table*}[htbp]
\centering
\footnotesize
\caption{Default settings of \texttt{freebie} for each likelihood (NB: negative binomial).  The cap $p_{\max}$ is on the number of B-splines, so $\kappa_{\max} = p_{\max} - (d + 1)$ (Section~\ref{sec:model}).  $n_0$ and $D_0$ are defined in Sections~\ref{sec:priors} and~\ref{sec:augment}.  For binary data the knots are placed on the rank scale of $x$, at least $n_0/n$ apart.  For volatility the returns are $t_5$. Iterations include the burn-in.  $^*$With the floor \eqref{eq:floor}.}
\label{tab:defaults}
\begin{tabular}{llrrrcc}
\toprule
Likelihood & Spline & Cap & Iterations & Burn-in & $\zeta$ & Block moves \\
\midrule
Gaussian & natural cubic & 50 & 10{,}000 & 2{,}000 & 0 & no \\
Poisson, NB & natural cubic & 30 & 10{,}000 & 2{,}000 & 0 & no \\
Binary & natural cubic & $\min(30, \lfloor n/n_0 \rfloor)$ & 10{,}000 & 2{,}000 & 0 & no \\
Survival & natural cubic & $\min(30, \lfloor D/D_0 \rfloor)$ & 10{,}000 & 2{,}000 & 0 & no \\
Volatility & linear & 60 & 10{,}000 & 2{,}000 & 0 & yes \\
Spectra & linear & 250 & 30{,}000 & 10{,}000 & 0.3$^*$ & yes \\
\bottomrule
\end{tabular}
\end{table*}

\subsubsection{Methods compared}

Each comparator answers a different question.  BARS \citep{dimatteo2001} is the closest relative, a free-knot spline sampled by reversible jump with a BIC-type approximation to the marginal likelihood for non-Gaussian data.  We fit it to Gaussian data, and to Poisson counts on an equally spaced grid (the only design its Poisson version accepts \citep{wallstrom2008}).  \texttt{gambms} \citep{kang2023} also samples free knots under a mixture of $g$-priors, here with the intrinsic prior on $g$ (one of ten that the package offers), and for non-Gaussian data approximates the marginal likelihood of each knot configuration by Laplace's method.  We fit it to Gaussian, count, and binary data, and to survival data as a Poisson model with an offset.  Like \texttt{freebie}, BARS and \texttt{gambms} average over free-knot configurations, but they approximate the marginal likelihood of each configuration (by BIC and by Laplace's method) and move the knots by reversible jump with tuned proposals.  Comparing \texttt{freebie} with them therefore shows what the closed-form marginal likelihood and data augmentation (Sections~\ref{sec:model} and~\ref{sec:augment}), together with the sampler of Section~\ref{sec:sampler}, add over the existing free-knot methods.  

\texttt{mgcv} with REML \citep{wood2017} is the standard penalised-spline fit, an empirical Bayes method in which the smoothing parameter is estimated and then held fixed.  We fit it with a cubic regression basis and with an adaptive basis, whose smoothing parameter varies along $x$ (only the adaptive basis for negative binomial counts and volatility).  The basis size starts at the \texttt{freebie} cap (or 40 for spectra) and is doubled, up to $n/2$ (or $n/4$ for spectra), until \texttt{mgcv}'s test of the basis dimension \citep{wood2017} no longer suggests that it is too small.  For count and binary data it uses the matching family, for survival a piecewise-exponential additive model \citep{bender2018}, for volatility a Gamma model with log link for the squared returns, and for spectra the Whittle likelihood (a Gamma model with shape 1).

Stan \citep{hoffman2014,carpenter2017}, through \texttt{brms} \citep{burkner2017}, fits a penalised cubic regression spline of fixed basis size (20, or 40 when $n \ge 1000$) but averages over the smoothing parameter, which helps to separate the effect of free knots from that of being fully Bayesian.  For volatility it models the scale of Gaussian or Student-$t$ returns.  For Gaussian data it serves only as a reference for sampling speed, and it is not fitted to spectra.  

For survival we also fit HARE \citep{kooperberg1995}, a maximum-likelihood method that fits linear splines to the log hazard, adds and deletes knots stepwise and chooses among the resulting models by BIC.  It gives a point estimate only.

For spectra the comparators are the Bernstein--Dirichlet process prior \citep{choudhuri2004} and the P-spline prior \citep{maturana2021} on autoregressive benchmarks (Section~\ref{sec:sim-glm}), and BayesLine \citep{littenberg2015}, the spline-plus-Lorentzian model used for LIGO data (Section~\ref{sec:gw}).

\subsubsection{Metrics} 

For every method (except HARE) the point estimate is the posterior mean and the pointwise credible bands are equal-tailed intervals from the posterior draws.  For \texttt{mgcv} the draws are from the approximate posterior $\text{N}(\hat\beta, V_\beta)$ \citep{wood2017}, whose mean is the REML fit.  HARE gives only its maximum-likelihood fit, so it has no band.  

Let $f$ be the true curve on the scale of the linear predictor, except for binary data, where it is the probability, and volatility, where it is the log variance of the returns, $\hat f$ the point estimate, and $[L, U]$ a band, all evaluated at a set of evaluation points $x_j$.  For Gaussian, count, binary, and volatility data these are the $n$ design points $x_1, \dots, x_n$ (for volatility, the times of the returns).  For survival, the log hazard is evaluated at 200 equally spaced times from 0.02 to the 95th percentile of the observed times (the fits themselves use the 100 intervals of Section~\ref{sec:augment}).  For spectra, the frequencies of the fitted periodogram ordinates, excluding 0 and the Nyquist frequency (for detector noise, those between 20 and 1000\,Hz).

For each dataset we compute:
\begin{itemize}
\item the root mean squared error (RMSE), $\bigl\{\tfrac{1}{J}\textstyle\sum_{j=1}^{J} (\hat f(x_j) - f(x_j))^2\bigr\}^{1/2}$;
\item the pointwise coverage of the level-$(1-\alpha)$ band, $\tfrac{1}{J}\textstyle\sum_{j=1}^{J} \mathbb{I}\{L(x_j) \le f(x_j) \le U(x_j)\}$.  We report $1 - \alpha = 0.95$ throughout, and $0.50$, $0.68$, $0.80$, $0.90$ and $0.99$ as well for Gaussian data;
\item the mean width of the 95\% band, $\tfrac{1}{J}\textstyle\sum_{j} \{U(x_j) - L(x_j)\}$;
\item the mean interval score of the 95\% band \citep{gneiting2007}, which rewards narrow bands but penalises bands that do not contain the true curve.  At each point the score is the width of the band, plus, if the true value lies outside the band, $2/\alpha$ (40 for a 95\% band) times its distance from the nearer end of the band: $(U - L) + \tfrac{2}{\alpha}(L - f)\mathbb{I}\{f < L\} + \tfrac{2}{\alpha}(f - U)\mathbb{I}\{f > U\}$, with $\alpha = 0.05$.  A narrow band that excludes the truth therefore scores worse than a slightly wider one that contains it.  Lower is better;
\item whether the simultaneous (or uniform) 95\% band contains the whole curve.  The band is $\hat f(x) \pm M \operatorname{sd}(x)$, where $\operatorname{sd}(x)$ is the posterior standard deviation of the curve at $x$ and $M$ is the 0.95 quantile, over the posterior draws $f^{(t)}$, of the largest standardised deviation $\max_j |f^{(t)}(x_j) - \hat f(x_j)|/\operatorname{sd}(x_j)$ \citep{ruppert2003, crainiceanu2007}, so that 95\% of the draws lie entirely inside the band.  The simultaneous coverage is the share of datasets in which the band contains the true curve at every evaluation point.
\end{itemize}

Pointwise coverage can be close to nominal even when the band excludes the true curve wherever it has its features, whereas simultaneous coverage measures whether the band can be trusted everywhere at once.  The target for both coverages is 0.95.  Lower coverage means the band is too narrow or misplaced and higher coverage means it is wider than needed.

Results are means over datasets, whose Monte Carlo standard error is the standard deviation over datasets divided by the square root of their number.  With 100 datasets it is about 0.005--0.015 for a pointwise coverage and, for a simultaneous coverage, $(0.95 \times 0.05/100)^{1/2} \approx 0.022$ near 0.95 and at most 0.05.

\subsection{Correctness checks}\label{sec:sim-sbc}

Simulation-based calibration (SBC) \citep{cook2006,talts2018} checks that a sampler targets the posterior it is meant to.  Each simulation draws the parameters from the prior, simulates data from them and fits the model.  If the sampler is correct, the rank of each true value among the posterior draws is uniformly distributed over simulations.  A sampler whose draws are too narrow, shifted, or stuck produces non-uniform ranks.  We test two configurations, with 500 simulations each and $n = 200$ equally spaced design points on $[0, 1]$.

\begin{itemize}
\item \textbf{G1} is the Gaussian sampler with its default moves, natural cubic splines, slice updates of the knots and of $u$, and single-knot births and deaths.  The default prior $\mathrm{IG}(10^{-3}, 10^{-3})$ on the variance (Section~\ref{sec:model}) is too diffuse to simulate from, so we use $\mathrm{IG}(2, 2)$, and the number of B-splines is capped at 12, so that $\kappa \le 8$.
\item \textbf{G2} is a linear spline with known variance $\sigma^2 = 1$ and $\kappa \le 28$, updated by the same moves plus the block moves of Section~\ref{sec:block} (with probability 0.3, as for volatility).  This is the sampler used for spectra and volatility, without the normal mixture.
\end{itemize}

The other parameters are drawn from the priors of Section~\ref{sec:model}: $\kappa$ uniform on $\{1, \dots, \kappa_{\max}\}$, the knots uniform, $u \sim \mathrm{Beta}(1, 1/2)$ ($a = 3$), and $\beta$ from the $g$-prior.  The intercept has a flat prior and cannot be drawn, so we test quantities that do not depend on it, i.e., the centred curve at $x = \{0.1, 0.3, 0.5, 0.7, 0.9\}$, together with $\kappa$, $u$ and, in G1, $\sigma^2$.  

Each fit runs 24{,}000 iterations, discards the first 4{,}000 and keeps every 200th draw, so each rank lies between 0 and 100.  Ties in discrete-valued $\kappa$ are broken at random.  Thinning matters because autocorrelated draws make ranks non-uniform even for a correct sampler \citep{talts2018}.  The median effective sample size (ESS) of $\kappa$ among the 100 kept draws is 95 in G1 and 52 in G2.  Despite this, G2's ranks are uniform.

\begin{table*}[t]
\centering
\footnotesize
\caption{Simulation-based calibration, 500 simulations per configuration.  $\chi^2_9$ and KS:  $p$-values of the $\chi^2$ test on ten bins and of the Kolmogorov--Smirnov test for uniformity of the normalised ranks $q$ (rank divided by 100); $q < 0.05$ and $q > 0.95$:  the shares of $q$ in each tail (each nominally 0.05); central 90\%:  the share of true values inside the central 90\% interval (nominal 0.90).  $f(x)$ is the centred curve.}
\label{tab:sbc}

\begin{tabular}{lrrrrr}
\toprule
 & $\chi^2_9$ & KS & $q<0.05$ & $q>0.95$ & central 90\%
\\ \midrule
G1 $f(0.10)$ & 0.341 & 0.613 & 0.058 & 0.058 & 0.884 \\
G1 $f(0.30)$ & 0.437 & 0.044 & 0.066 & 0.046 & 0.888 \\
G1 $f(0.50)$ & 0.538 & 0.698 & 0.066 & 0.042 & 0.892 \\
G1 $f(0.70)$ & 0.760 & 0.323 & 0.048 & 0.058 & 0.894 \\
G1 $f(0.90)$ & 0.298 & 0.937 & 0.034 & 0.062 & 0.904 \\
G1 $\kappa$ & 0.650 & 0.486 & 0.062 & 0.050 & 0.888 \\
G1 $u$ & 0.903 & 0.720 & 0.044 & 0.048 & 0.908 \\
G1 $\sigma^2$ & 0.831 & 0.861 & 0.058 & 0.044 & 0.898 \\
G2 $f(0.10)$ & 0.174 & 0.085 & 0.050 & 0.042 & 0.908 \\
G2 $f(0.30)$ & 0.448 & 0.728 & 0.046 & 0.038 & 0.916 \\
G2 $f(0.50)$ & 0.604 & 0.600 & 0.038 & 0.056 & 0.906 \\
G2 $f(0.70)$ & 0.554 & 0.592 & 0.040 & 0.054 & 0.906 \\
G2 $f(0.90)$ & 0.985 & 0.792 & 0.048 & 0.048 & 0.904 \\
G2 $\kappa$ & 0.338 & 0.901 & 0.044 & 0.044 & 0.912 \\
G2 $u$ & 0.855 & 0.697 & 0.034 & 0.044 & 0.922 \\
\bottomrule
\end{tabular}

\end{table*}

\begin{figure}[ht]
\centering
\includegraphics[width=\columnwidth]{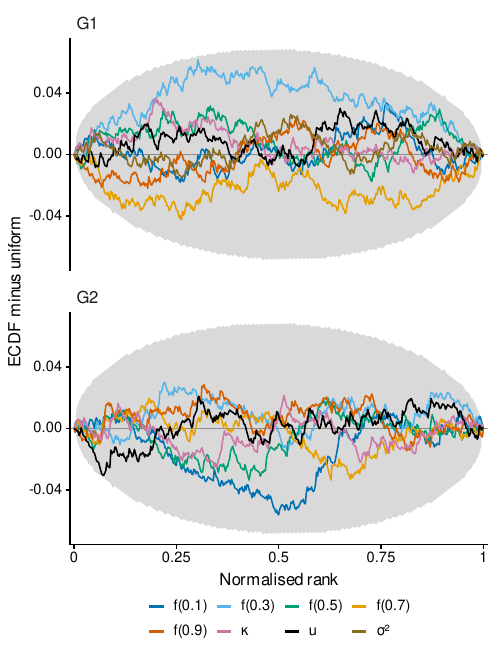}
\caption{Simulation-based calibration, 500 simulations per configuration.  Empirical CDF of the normalised ranks minus the uniform CDF, one line per quantity.  The grey band is the 95\% simultaneous band for a single curve \citep{sailynoja2022}, built from the binomial distribution of the ECDF and so narrowest near 0 and 1.  Under uniformity about one curve in 20 leaves it.}
\label{fig:sbc}
\end{figure}

Table~\ref{tab:sbc} and Figure~\ref{fig:sbc} show no departure from uniformity.  Of the 30 tests (a $\chi^2$ test on ten bins and a Kolmogorov--Smirnov test for each of the 15 quantities, 8 in G1 and 7 in G2, each using the ranks from all 500 simulations), one has $p < 0.05$, i.e., the Kolmogorov--Smirnov test for $f(0.3)$ in G1 ($p = 0.044$).  Chance alone would give about 1.5 such tests, and the smallest $\chi^2$ $p$-value is 0.17.  The share of true values below the 5\% posterior quantile lies between 0.034 and 0.066, and the share above the 95\% quantile between 0.038 and 0.062 (each nominally 0.05, Monte Carlo standard error 0.010).  The share inside the central 90\% interval lies between 0.884 and 0.922 (standard error 0.013).  So there is no evidence that either sampler, including the births, deaths, and block moves whose proposals depend on the residuals, targets anything other than the stated posterior.

SBC covers the samplers for Gaussian data and, through G2, the sampler used for spectra and volatility without its noise mixture.  The augmentation steps are checked separately.  P{\'o}lya--Gamma augmentation, used for binary and negative binomial data, is exact.   The normal mixtures for log-noise are checked by importance reweighting to the exact likelihood, and the dependence of the $g$-prior on the latent weights by reweighting to a $g$-prior with fixed weights (Section~\ref{sec:gprior} and Appendix~\ref{app:is}).  The auxiliary mixtures for Poisson counts and survival are checked against an exact sampler (Appendix~\ref{app:aux}).  We did not run SBC for the augmented samplers as a whole.

\subsection{Gaussian regression}\label{sec:sim-gauss}

\begin{figure}[!t]
\centering
\includegraphics[width=\columnwidth]{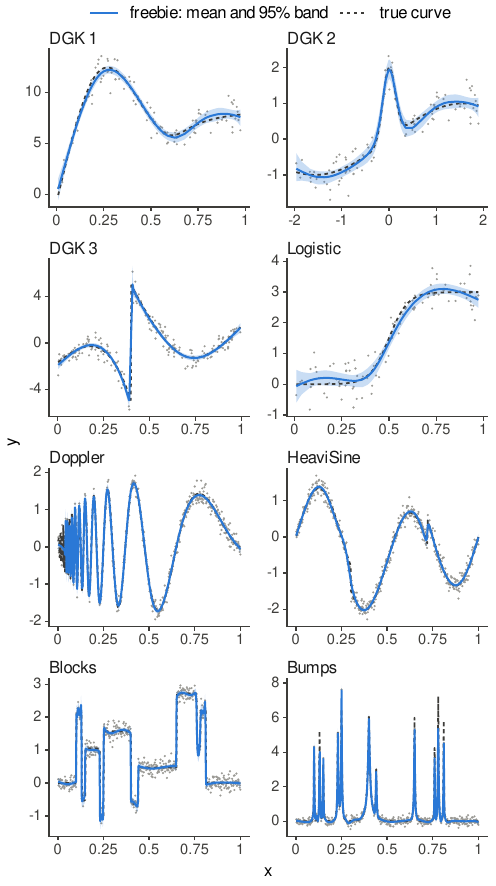}
\caption{One of the 100 datasets for each Gaussian test function (grey points), with the true curve (dashed) and the \texttt{freebie} fit under the default settings: posterior mean (solid) and pointwise 95\% band (shaded).}
\label{fig:gauss}
\end{figure}

We use eight test functions, with 100 datasets each.  Four have one scale of variation, or one sharp feature on a smooth background: the three examples of \citet{dimatteo2001} (DGK 1--3; $n = 101$, $101$, and $201$, noise standard deviation $0.9$, $0.3$, and $0.55$), and a steep logistic curve $3/\{1 + e^{-20(x - 0.5)}\}$ ($n = 100$, standard deviation $0.4$), with design points drawn uniformly.  The other four are the functions of \citet{donoho1994}; Doppler, HeaviSine, Blocks, and Bumps, scaled to unit standard deviation on $[0, 1]$ and observed at $n = 512$ equally spaced points with noise standard deviation $1/7$.  These mix scales and contain jumps (HeaviSine, Blocks) and spikes (Bumps), which a cubic spline can only approximate.  One realisation from each of these test functions (as well as the \texttt{freebie} fits; posterior means and 95\% credible bands) can be seen in Figure~\ref{fig:gauss}.

The \texttt{freebie} cap of $\min(100, \lfloor n/4 \rfloor)$ B-splines (Section~\ref{sec:sim-protocol}) gives $\kappa_{\max} = \min(100, \lfloor n/4 \rfloor) - 4$ knots. BARS has a uniform prior on 1 to $\min(\kappa_{\max}, 80)$ knots, 80 being the limit in its code, and \texttt{gambms} allows at most $\kappa_{\max}$ knots. All three samplers discard 2{,}000 iterations as burn-in and keep 8{,}000 draws (\texttt{gambms} makes 20 knot moves per kept draw), and the \texttt{mgcv} bands come from 8{,}000 draws from $\mathrm{N}(\hat\beta, V_\beta)$.

No fit failed. The \texttt{freebie} and \texttt{gambms} chains never reached their caps, and BARS reached its cap only on Bumps, in 27 of 100 datasets and 0.3\% of draws overall. At $n = 512$ the \texttt{mgcv} check rejected the starting basis of 100 in at least 99 of 100 datasets for Doppler, Blocks and Bumps, and the basis ended at $\lfloor n/2 \rfloor$ in 99 of 100 datasets with the adaptive basis on Bumps and in at most 17 for any other function and basis.

\subsubsection{Accuracy}

\begin{table*}[t]
\centering
\footnotesize
\setlength{\tabcolsep}{3pt}
\caption{Gaussian benchmark, accuracy.  RMSE of the posterior mean (REML fit for GAM) and interval score of the 95\% band, averaged over 100 datasets per function.  Bold is best at the printed precision.}
\label{tab:gauss-acc}

\begin{tabular}{l*{5}{r}*{5}{r}}
\toprule
 & \multicolumn{5}{c}{RMSE} & \multicolumn{5}{c}{95\% interval score} \\
\cmidrule(lr){2-6}\cmidrule(lr){7-11}
 & \texttt{freebie} & BARS & \texttt{gambms} & GAM (cr) & GAM (ad) & \texttt{freebie} & BARS & \texttt{gambms} & GAM (cr) & GAM (ad) \\
\midrule
DGK 1 & \textbf{0.249} & \textbf{0.249} & 0.267 & 0.264 & 0.263 & \textbf{1.20} & 1.22 & 1.26 & 1.25 & 1.26 \\
DGK 2 & 0.096 & 0.097 & 0.093 & 0.132 & \textbf{0.090} & 0.45 & 0.45 & 0.44 & 0.71 & \textbf{0.43} \\
DGK 3 & \textbf{0.120} & 0.121 & 0.300 & 0.477 & 0.407 & \textbf{0.54} & 0.55 & 1.54 & 3.15 & 2.39 \\
Logistic & 0.113 & 0.111 & 0.115 & 0.105 & \textbf{0.099} & 0.55 & 0.54 & 0.58 & 0.51 & \textbf{0.47} \\
Doppler & \textbf{0.064} & 0.072 & 0.145 & 0.139 & 0.107 & \textbf{0.29} & 0.35 & 1.25 & 1.08 & 0.64 \\
HeaviSine & \textbf{0.039} & \textbf{0.039} & 0.059 & 0.059 & 0.059 & \textbf{0.17} & 0.18 & 0.40 & 0.43 & 0.43 \\
Blocks & \textbf{0.058} & 0.086 & 0.227 & 0.190 & 0.198 & \textbf{0.23} & 0.36 & 2.13 & 1.61 & 1.73 \\
Bumps & \textbf{0.066} & 0.102 & 0.486 & 0.354 & 0.337 & \textbf{0.27} & 0.40 & 4.30 & 2.69 & 2.54 \\
\bottomrule
\end{tabular}

\end{table*}

On the first four functions all methods are within about 10\% of one another in RMSE (Table~\ref{tab:gauss-acc}), with three exceptions: GAM (cr) has 38\% more error than the \texttt{freebie} fit on DGK 2; the adaptive GAM is best on Logistic (12\% less error); and on DGK 3, whose jump at $x \approx 0.4$ a single smoothing parameter cannot follow, both GAMs and \texttt{gambms} have 2.5--4 times the error of the \texttt{freebie} fit and BARS.  

On the four functions of \citet{donoho1994} the \texttt{freebie} fit has the lowest RMSE throughout, tied with BARS on HeaviSine, and its advantage grows with the amount of local structure.  BARS has 1.14, 1.48 and 1.53 times its error on Doppler, Blocks, and Bumps respectively, and \texttt{gambms} and both GAMs 1.5--7.3 times.  \texttt{gambms} settles on about two-thirds as many knots as the \texttt{freebie} fit on these functions (20 against 32 on Doppler, and 41 against 66 on Bumps).  The interval score ranks the methods in the same way.  The \texttt{freebie} fit has the lowest score on six of the eight functions, the exceptions being DGK 2 and Logistic, where the adaptive GAM is lowest.

\subsubsection{Calibration}

\begin{table*}[!t]
\centering
\footnotesize
\setlength{\tabcolsep}{3pt}
\caption{Gaussian benchmark, calibration.  Average pointwise coverage of the 95\% band, and simultaneous coverage (share of datasets in which the simultaneous 95\% band contains the whole curve).  100 datasets per function, so the Monte Carlo standard error of a simultaneous coverage near 0.95 is about 0.02.  Bold is closest to 0.95.}\label{tab:gauss-cal}

\begin{tabular}{l*{5}{r}*{5}{r}}
\toprule
 & \multicolumn{5}{c}{pointwise} & \multicolumn{5}{c}{simultaneous} \\
\cmidrule(lr){2-6}\cmidrule(lr){7-11}
 & \texttt{freebie} & BARS & \texttt{gambms} & GAM (cr) & GAM (ad) & \texttt{freebie} & BARS & \texttt{gambms} & GAM (cr) & GAM (ad) \\
\midrule
DGK 1 & \textbf{0.951} & 0.943 & 0.939 & 0.969 & 0.941 & 0.92 & 0.92 & 0.86 & \textbf{0.97} & \textbf{0.93} \\
DGK 2 & 0.955 & 0.943 & 0.964 & 0.926 & \textbf{0.949} & 0.98 & 0.99 & 0.98 & 0.56 & \textbf{0.93} \\
DGK 3 & \textbf{0.952} & 0.943 & 0.922 & 0.957 & \textbf{0.948} & 0.98 & \textbf{0.97} & 0.12 & 0.00 & 0.04 \\
Logistic & 0.932 & 0.931 & 0.926 & 0.952 & \textbf{0.949} & 0.96 & \textbf{0.95} & 0.93 & 0.96 & 0.96 \\
Doppler & \textbf{0.952} & 0.929 & 0.889 & 0.923 & 0.946 & \textbf{0.05} & 0.03 & 0.00 & 0.00 & 0.00 \\
HeaviSine & 0.927 & \textbf{0.930} & 0.828 & 0.924 & 0.923 & \textbf{0.35} & 0.24 & 0.00 & 0.00 & 0.00 \\
Blocks & 0.961 & \textbf{0.956} & 0.848 & 0.914 & 0.901 & \textbf{0.69} & 0.20 & 0.00 & 0.00 & 0.00 \\
Bumps & \textbf{0.958} & 0.967 & 0.845 & 0.915 & 0.912 & \textbf{0.97} & 0.90 & 0.00 & 0.00 & 0.00 \\
\bottomrule
\end{tabular}

\end{table*}

\begin{figure}[!t]
\centering
\includegraphics[width=\columnwidth]{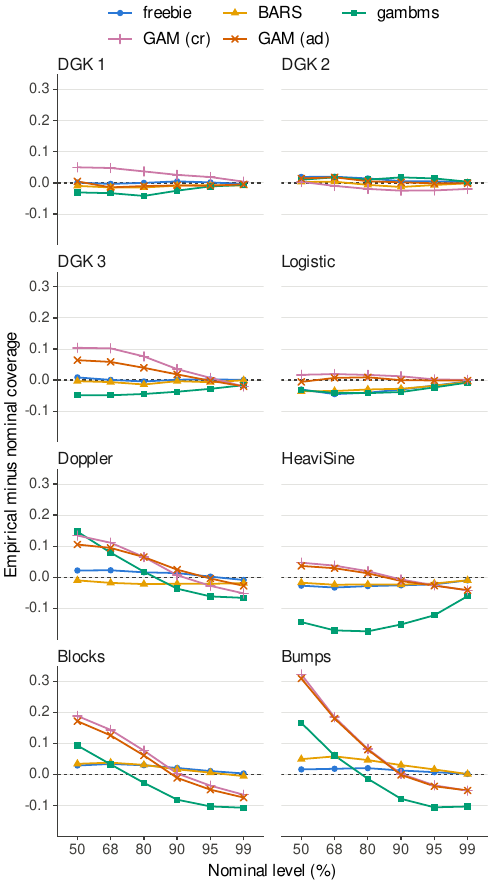}
\caption{Average empirical pointwise coverage minus nominal coverage, at nominal levels 0.50, 0.68, 0.80, 0.90, 0.95 and 0.99.  100 datasets per function.}\label{fig:levels}
\end{figure}

The average pointwise coverage of the \texttt{freebie} 95\% bands is between 0.927 (HeaviSine) and 0.961 (Blocks) (Table~\ref{tab:gauss-cal}), and at every level from 50\% to 99\% it is within 0.05 of nominal on every function (Figure~\ref{fig:levels}).  BARS is within 0.06 everywhere.  The GAMs over-cover on DGK 3 at low levels, by up to 0.10. On Doppler, Blocks, and Bumps the GAMs and \texttt{gambms} cover too much at low levels (by up to 0.32 at 50\%) and too little at high levels (by up to 0.11 at 95\% and 99\%).  Their bands are too wide where the function is smooth and too narrow at its features.  \texttt{gambms} under-covers HeaviSine at every level, by 0.06--0.17. 

\begin{figure}[!t]
\centering\includegraphics[width=\columnwidth]{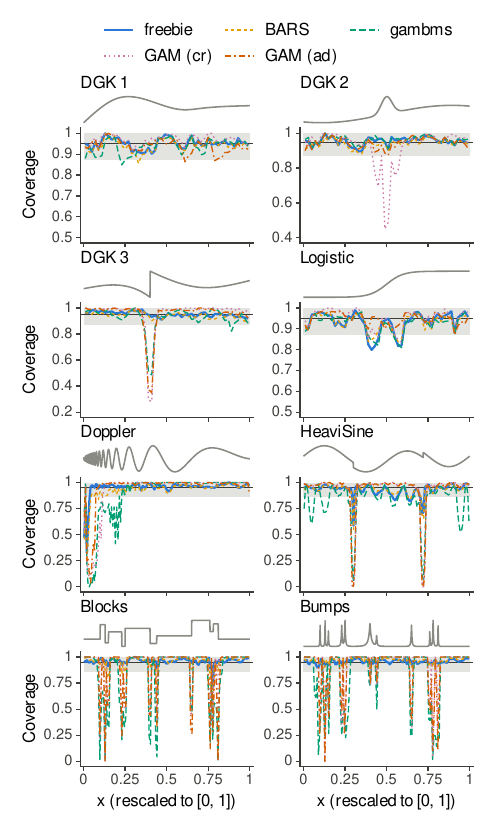}
\caption{Coverage of the pointwise 95\% bands along $x$, binned, over 100 datasets per function.  The true function is above each panel.  Grey: Monte Carlo range of a method with coverage 0.95 everywhere, simultaneous over the bins.}\label{fig:cover-x}
\end{figure}

Figure~\ref{fig:cover-x} shows where along $x$ coverage is lost.  Coverage is computed in 50 bins of $x$ (128 for the four functions with $n = 512$).  The grey region, from exact binomial quantiles with a Bonferroni correction over the bins (0.87--1 and 0.86--1), contains the whole curve of a calibrated method with probability at least 0.95, so bins below it are real losses of coverage.  

For the \texttt{freebie} fit, the losses are where no cubic spline fitted to these data can follow the truth.  These are at the two jumps of HeaviSine, where its coverage falls to 0.58 and about 0.7, and at the left end of Doppler, where one period of the oscillation spans only two or three design points.  There every method loses coverage, and as a result no method has simultaneous coverage above 0.05 on Doppler or 0.35 on HeaviSine.  On Blocks and Bumps the free-knot bands contain the whole curve in 69\% and 97\% of datasets, against 20\% and 90\% for BARS and none for the other three methods.  On Logistic every method under-covers slightly at the two bends of the curve, the \texttt{freebie} fit and BARS more than the GAMs (pointwise coverage 0.932 against 0.95).  

\subsubsection{Sample size and noise} 

\begin{figure}[tp]
\centering
\includegraphics[width=\columnwidth]{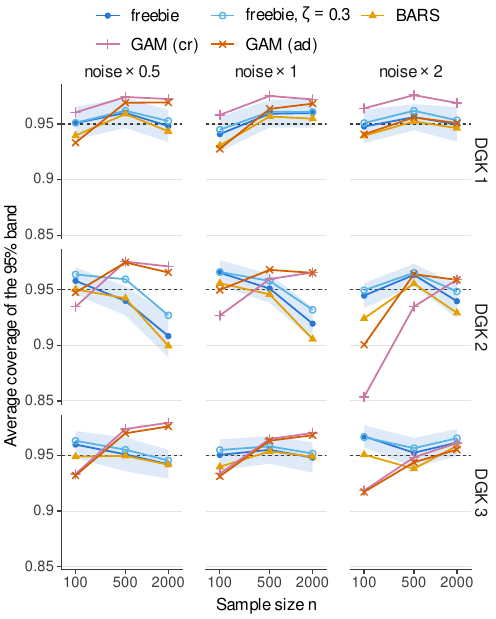}
\caption{DGK grid.  Average pointwise coverage of the 95\% band against sample size, by function (rows) and noise level (columns).  100 datasets per setting.  The shaded band is $\pm 2$ Monte Carlo standard errors for \texttt{freebie}.}\label{fig:dgkgrid}
\end{figure}

For DGK 1--3 we also vary the sample size, $n \in \{100, 500, 2000\}$, and multiply the noise standard deviation by 0.5, 1 or 2, with the same size limits and chain lengths (Table~\ref{tab:dgkgrid}, Figure~\ref{fig:dgkgrid}).  Again no fit failed.  The \texttt{freebie} chains reached $\kappa_{\max}$ in at most 0.1\% of draws on average over the datasets of a setting, and in at most 8\% of the draws of any one chain (both in DGK 3, $n = 100$, noise $\times\,2$, where $\kappa_{\max} = 21$; 0.9\% and 21\% with $\zeta = 0.3$).  BARS never reached its limit.  This grid also includes the \texttt{freebie} fit with the spectral penalty, $\zeta = 0.3$ with the floor \eqref{eq:floor}.  We do not run \texttt{gambms} on the grid because of its run time (on the test functions it took 2--7 minutes per fit with $n \le 512$, against at most 25 seconds for \texttt{freebie}, and the grid has 2{,}700 datasets, a third of them with $n = 2000$).  

On DGK 1 \texttt{freebie} and BARS are equally accurate, and their advantage over the adaptive GAM grows with $n$, from up to 14\% less error at $n = 100$ to 18--33\% less at $n = 2000$.  On DGK 2 \texttt{freebie}, BARS and the adaptive GAM are within 12\% of one another in every setting.  On DGK 3 the adaptive GAM has about 2 to 9 times the error of the \texttt{freebie} fit.  The \texttt{freebie} fit and BARS are equally accurate at $n = 100$, but at $n = 2000$ BARS has 1.4--1.6 times the error of the \texttt{freebie} fit and its simultaneous coverage falls to 0.53--0.85, against 0.98--0.99.  The adaptive GAM's pointwise coverage is close to nominal on DGK 3, but its simultaneous coverage is at most 0.06 in every setting, because its bands miss the curve at the jump.

The pointwise coverage of the \texttt{freebie} fit is between 0.94 and 0.97 in 25 of the 27 settings.  The exceptions are DGK 2 at $n = 2000$ with the two lower noise levels, 0.908 and 0.919 (BARS 0.899 and 0.906), and the coverage is lost where DGK 2 varies slowly rather than at its peak.  This is the mechanism of Section~\ref{sec:penalty}.  The posterior median of $g$ rises from about 500 at $n = 100$ to about 8{,}800 at $n = 2000$ (noise $\times\,0.5$), so the cost of a knot, $\tfrac12\log(1+g)$, rises from 3.1 to 4.5, and the gentle curvature no longer pays for its knots.  With $\zeta = 0.3$ the coverage rises to 0.927 and 0.932 (simultaneous 0.87 and 0.95, against 0.74 and 0.86), with 4\% and 2\% less error.  Across all 27 settings $\zeta = 0.3$ changes the RMSE by $-4\%$ to $+6\%$, widens the bands by 1--8\% (median 3\%), and never lowers the pointwise coverage by more than 0.001.  Because the penalty helps only where the cost of a knot is high and otherwise widens the bands, we keep $\zeta = 0$ for Gaussian data and use $\zeta = 0.3$ for spectra, where $g$ is about 1000 for Welch averages (Section~\ref{sec:gw-sim}).

\begin{table*}[t]
\centering
\footnotesize
\setlength{\tabcolsep}{2pt}
\caption{DGK functions across sample sizes and noise levels (noise standard deviation as a multiple of that in Table~\ref{tab:gauss-acc}).  100 datasets per setting.  RMSE of the posterior mean (REML fit for GAM), average pointwise coverage of 95\% bands, and simultaneous coverage (share of datasets in which the simultaneous 95\% band contains the whole curve).  \texttt{freebie} uses $\zeta = 0$.  The column $\zeta = 0.3$ is \texttt{freebie} with the spectral penalty.  GAM is the adaptive basis.  \texttt{gambms} is not run on the grid (see text).  Bold is best (RMSE) or closest to 0.95 (coverage).}
\label{tab:dgkgrid}

\begin{tabular}{lrr*{4}{r}*{4}{r}*{4}{r}}
\toprule
 & & & \multicolumn{4}{c}{RMSE} & \multicolumn{4}{c}{pointwise coverage} & \multicolumn{4}{c}{simultaneous coverage} \\
\cmidrule(lr){4-7}\cmidrule(lr){8-11}\cmidrule(lr){12-15}
 & $n$ & noise & \texttt{freebie} & $\zeta{=}0.3$ & BARS & GAM & \texttt{freebie} & $\zeta{=}0.3$ & BARS & GAM & \texttt{freebie} & $\zeta{=}0.3$ & BARS & GAM \\
\midrule
DGK 1 & 100 & 0.5 & \textbf{0.127} & 0.129 & 0.132 & 0.147 & \textbf{0.951} & \textbf{0.951} & 0.940 & 0.933 & 0.93 & \textbf{0.95} & 0.93 & 0.91 \\
DGK 1 & 100 & 1 & \textbf{0.257} & \textbf{0.257} & 0.258 & 0.273 & 0.941 & \textbf{0.945} & 0.931 & 0.928 & 0.94 & 0.96 & \textbf{0.95} & 0.89 \\
DGK 1 & 100 & 2 & 0.458 & 0.467 & \textbf{0.456} & 0.465 & 0.948 & \textbf{0.951} & 0.939 & 0.941 & \textbf{0.97} & 0.99 & 0.92 & 0.91 \\
DGK 1 & 500 & 0.5 & \textbf{0.053} & 0.054 & 0.054 & 0.072 & 0.960 & 0.962 & \textbf{0.959} & 0.969 & 0.98 & 0.99 & \textbf{0.97} & 1.00 \\
DGK 1 & 500 & 1 & \textbf{0.104} & 0.106 & 0.105 & 0.128 & 0.959 & 0.961 & \textbf{0.957} & 0.964 & \textbf{0.98} & 0.99 & \textbf{0.98} & \textbf{0.98} \\
DGK 1 & 500 & 2 & \textbf{0.220} & \textbf{0.220} & 0.221 & 0.240 & 0.956 & 0.962 & \textbf{0.952} & 0.956 & \textbf{0.96} & 0.97 & \textbf{0.96} & \textbf{0.96} \\
DGK 1 & 2000 & 0.5 & \textbf{0.028} & 0.029 & 0.029 & 0.042 & \textbf{0.948} & 0.953 & 0.943 & 0.969 & 0.98 & 0.98 & \textbf{0.94} & 0.98 \\
DGK 1 & 2000 & 1 & \textbf{0.054} & 0.055 & \textbf{0.054} & 0.075 & 0.960 & 0.961 & \textbf{0.955} & 0.968 & \textbf{0.95} & 0.97 & \textbf{0.95} & 0.99 \\
DGK 1 & 2000 & 2 & 0.112 & 0.113 & \textbf{0.111} & 0.136 & \textbf{0.950} & 0.953 & 0.946 & 0.951 & \textbf{0.97} & 0.99 & \textbf{0.97} & 1.00 \\
DGK 2 & 100 & 0.5 & \textbf{0.048} & 0.049 & 0.050 & 0.050 & 0.958 & 0.964 & \textbf{0.950} & 0.948 & 0.98 & 0.98 & \textbf{0.94} & 0.83 \\
DGK 2 & 100 & 1 & 0.094 & 0.096 & 0.095 & \textbf{0.089} & 0.965 & 0.966 & 0.956 & \textbf{0.950} & 0.98 & 0.98 & 0.98 & \textbf{0.93} \\
DGK 2 & 100 & 2 & 0.211 & 0.211 & 0.214 & \textbf{0.191} & 0.945 & \textbf{0.950} & 0.924 & 0.900 & \textbf{0.94} & 0.97 & 0.88 & 0.69 \\
DGK 2 & 500 & 0.5 & \textbf{0.024} & \textbf{0.024} & \textbf{0.024} & 0.026 & 0.940 & 0.959 & \textbf{0.942} & 0.975 & \textbf{0.96} & 0.98 & \textbf{0.94} & 0.99 \\
DGK 2 & 500 & 1 & \textbf{0.045} & \textbf{0.045} & \textbf{0.045} & 0.047 & \textbf{0.951} & 0.958 & 0.946 & 0.968 & \textbf{0.98} & 0.99 & \textbf{0.98} & 1.00 \\
DGK 2 & 500 & 2 & 0.086 & 0.088 & 0.085 & \textbf{0.084} & 0.963 & 0.965 & \textbf{0.955} & 0.964 & 0.98 & 1.00 & 0.98 & \textbf{0.96} \\
DGK 2 & 2000 & 0.5 & 0.015 & \textbf{0.014} & 0.015 & 0.015 & 0.908 & 0.927 & 0.899 & \textbf{0.966} & 0.74 & 0.87 & 0.66 & \textbf{1.00} \\
DGK 2 & 2000 & 1 & \textbf{0.026} & \textbf{0.026} & 0.027 & 0.027 & 0.919 & 0.932 & 0.906 & \textbf{0.965} & 0.86 & \textbf{0.95} & 0.73 & 0.99 \\
DGK 2 & 2000 & 2 & \textbf{0.047} & \textbf{0.047} & \textbf{0.047} & 0.049 & 0.940 & \textbf{0.948} & 0.929 & 0.959 & \textbf{0.96} & 0.98 & 0.89 & 0.97 \\
DGK 3 & 100 & 0.5 & \textbf{0.080} & 0.082 & 0.084 & 0.458 & 0.960 & 0.963 & \textbf{0.949} & 0.932 & 0.98 & 0.99 & \textbf{0.97} & 0.05 \\
DGK 3 & 100 & 1 & \textbf{0.170} & 0.176 & 0.173 & 0.568 & \textbf{0.951} & 0.955 & 0.940 & 0.931 & 0.98 & 0.98 & \textbf{0.97} & 0.06 \\
DGK 3 & 100 & 2 & 0.372 & 0.394 & \textbf{0.360} & 0.716 & 0.967 & 0.966 & \textbf{0.951} & 0.917 & 0.97 & 1.00 & \textbf{0.95} & 0.06 \\
DGK 3 & 500 & 0.5 & \textbf{0.036} & 0.037 & 0.039 & 0.235 & 0.951 & 0.955 & \textbf{0.950} & 0.970 & 1.00 & 1.00 & \textbf{0.97} & 0.00 \\
DGK 3 & 500 & 1 & \textbf{0.073} & 0.075 & 0.081 & 0.332 & 0.955 & 0.958 & \textbf{0.954} & 0.963 & 0.99 & 0.99 & \textbf{0.95} & 0.00 \\
DGK 3 & 500 & 2 & \textbf{0.161} & 0.166 & 0.171 & 0.432 & \textbf{0.952} & 0.957 & 0.938 & 0.944 & \textbf{0.96} & 0.99 & 0.79 & 0.00 \\
DGK 3 & 2000 & 0.5 & \textbf{0.018} & 0.019 & 0.028 & 0.155 & 0.942 & \textbf{0.946} & 0.942 & 0.976 & \textbf{0.99} & 1.00 & 0.85 & 0.00 \\
DGK 3 & 2000 & 1 & \textbf{0.037} & \textbf{0.037} & 0.053 & 0.221 & 0.948 & 0.952 & \textbf{0.949} & 0.968 & \textbf{0.99} & \textbf{0.99} & 0.77 & 0.00 \\
DGK 3 & 2000 & 2 & \textbf{0.077} & 0.079 & 0.110 & 0.329 & 0.962 & 0.965 & 0.959 & \textbf{0.955} & 0.98 & \textbf{0.97} & 0.53 & 0.00 \\
\bottomrule
\end{tabular}

\end{table*}

\subsubsection{Efficiency}

Accuracy and coverage do not show how much computing a method needs to reach them.  We measure efficiency as effective sample size per second for the fitted curve.  We compute bulk and tail effective sample sizes \citep{vehtari2021} of the fitted curve at 50 of the design points, evenly spaced in rank from the smallest $x$ to the largest, and divide them by the run time (including burn-in).  We report the median over the 50 points and the worst point, which is where a chain mixes most slowly.  Each MCMC method runs four chains one after another on one core, so that run time measures total computation.  In practice the chains can run in parallel.   

\texttt{freebie}, BARS, and \texttt{gambms} use the settings of the benchmark above, with 2{,}000 burn-in iterations, 8{,}000 kept draws per chain (for \texttt{gambms}, 20 knot moves per kept draw), and the same size limits.  Stan uses the no-U-turn sampler through \texttt{brms}, with a penalised cubic regression spline of dimension 30 and its default 1{,}000 warm-up iterations and 1{,}000 draws per chain, since its draws are close to independent.  Its compilation time, about 80 seconds, is excluded.  The data are DGK 1--3 at their sample sizes in Table~\ref{tab:gauss-acc} and at $n = 1000$, with ten datasets each, and five for \texttt{gambms} (Table~\ref{tab:eff}). 

\begin{table*}[t]
\centering
\footnotesize
\setlength{\tabcolsep}{1.5pt}
\caption{Sampling efficiency on Gaussian data.  Bulk effective sample size of the fitted curve per second of run time (median over 50 points, and worst point), and run time of four chains including burn-in (warm-up for Stan).  Medians over ten datasets (five for \texttt{gambms}).  \texttt{freebie}, BARS, and \texttt{gambms} use the settings of the benchmark (2{,}000 burn-in and 8{,}000 draws per chain).  Stan is fitted through \texttt{brms} with a penalised cubic regression spline and its default chain length, and its compilation time is excluded.  \texttt{freebie} has the largest effective sample size per second and the shortest run time in every setting, except at the worst point for DGK 2 with $n = 1000$, where Stan's is similar (84 against 81).}
\label{tab:eff}

\begin{tabular}{lr*{4}{r}*{4}{r}*{4}{r}*{4}{r}}
\toprule
 & & \multicolumn{4}{c}{ESS/s, median over the curve} & \multicolumn{4}{c}{ESS/s, worst point} & \multicolumn{4}{c}{seconds (four chains)} & \multicolumn{4}{c}{largest $\hat R$} \\
\cmidrule(lr){3-6}\cmidrule(lr){7-10}\cmidrule(lr){11-14}\cmidrule(lr){15-18}
 & $n$ & \texttt{freebie} & BARS & \texttt{gambms} & Stan & \texttt{freebie} & BARS & \texttt{gambms} & Stan & \texttt{freebie} & BARS & \texttt{gambms} & Stan & \texttt{freebie} & BARS & \texttt{gambms} & Stan \\
\midrule
DGK 1 & 101 & 8{,}106 & 113 & 19 & 827 & 4{,}177 & 32 & 4.5 & 636 & 1.2 & 8.0 & 375 & 5.6 & 1.001 & 1.014 & 1.003 & 1.003 \\
DGK 2 & 101 & 5{,}570 & 98 & 38 & 1{,}068 & 1{,}581 & 25 & 13 & 388 & 1.8 & 8.2 & 374 & 5.0 & 1.002 & 1.021 & 1.001 & 1.003 \\
DGK 3 & 201 & 4{,}191 & 80 & 19 & 710 & 718 & 3.1 & 0.1 & 200 & 3.6 & 17 & 429 & 7.8 & 1.001 & 1.065 & 1.085 & 1.004 \\
DGK 1 & 1000 & 692 & 9.7 & 20 & 76 & 201 & 1.8 & 5.1 & 54 & 13 & 90 & 619 & 73 & 1.001 & 1.018 & 1.001 & 1.003 \\
DGK 2 & 1000 & 454 & 3.1 & 16 & 144 & 81 & 0.3 & 0.9 & 84 & 20 & 103 & 682 & 39 & 1.002 & 1.110 & 1.009 & 1.003 \\
DGK 3 & 1000 & 933 & 17 & 5.9 & 138 & 368 & 2.0 & 0.0 & 85 & 18 & 92 & 1{,}073 & 40 & 1.001 & 1.015 & 1.511 & 1.003 \\
\bottomrule
\end{tabular}

\end{table*}

The median effective sample size per second of \texttt{freebie} is 3--10 times that of Stan, 52--150 times that of BARS, and 28--420 times that of \texttt{gambms}.  At the worst point it is 3.6--6.6 times that of Stan, except for DGK 2 at $n = 1000$, where the two are similar.  It is 63--270 times that of BARS and at least 39 times that of \texttt{gambms}.  Four \texttt{freebie} chains (not in parallel) take 1--20 seconds, against 5--73 seconds for Stan, 8--103 seconds for BARS and 6--18 minutes for \texttt{gambms}.  

The largest $\hat R$ over the 50 points \citep{vehtari2021} is at most 1.002 for \texttt{freebie} and 1.004 for Stan, but 1.014--1.11 for BARS and up to 1.51 for \texttt{gambms} (DGK 3, $n = 1000$).  Even with 8{,}000 draws per chain, their chains have not converged everywhere.  The advantage of \texttt{freebie} comes from sampling only the knots and $u$, with $\beta$ and $\sigma^2$ integrated out (Section~\ref{sec:model}), and from updating each knot by slice sampling within its exact support (Section~\ref{sec:slice}).  Stan fits a model with a fixed basis, so the comparison with Stan is one of speed at reaching each model's own posterior, not of the same posterior.

\subsection{Non-Gaussian likelihoods}\label{sec:sim-glm}

\begin{figure*}[t]
\centering
\includegraphics[width=\textwidth]{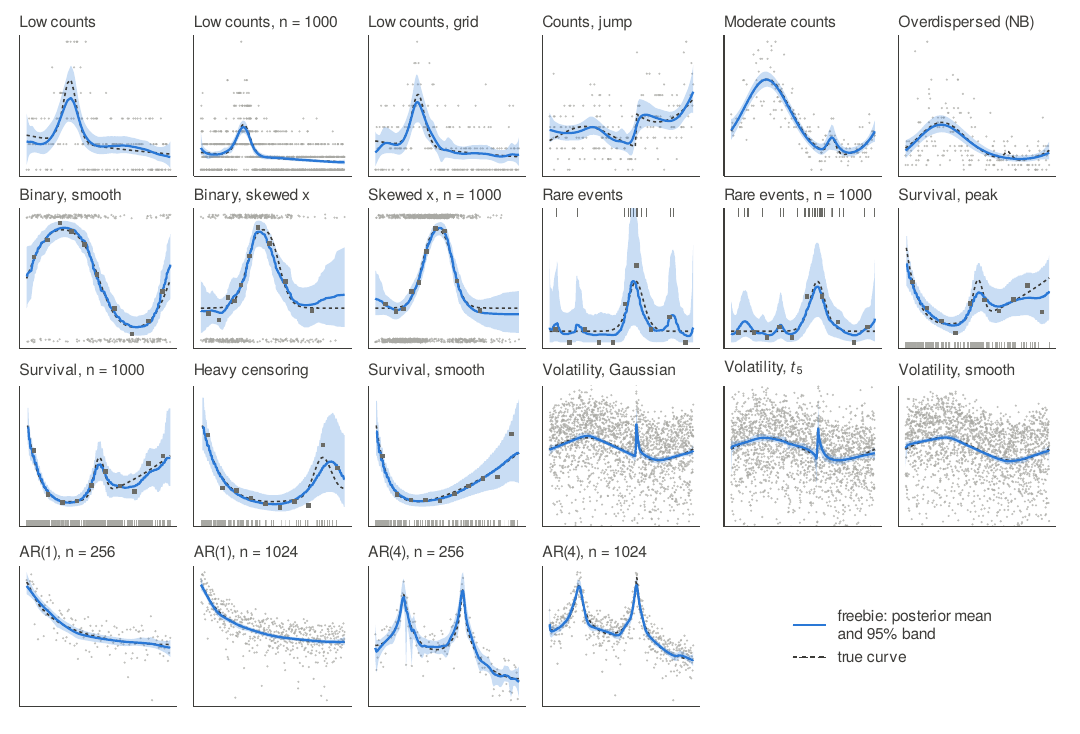}
\caption{One of the 100 datasets for each of the 22 non-Gaussian settings, with the \texttt{freebie} fits.  Posterior mean (solid) and pointwise 95\% band, with the true curve dashed.  Points are the data (counts, returns, log periodogram), squares are binned proportions (binary data) or events per unit of exposure (survival), rugs mark rare events (top) and event times (bottom).  Each panel has its own scale.}\label{fig:ng-all}
\end{figure*}

\begin{table*}[t]
\centering
\footnotesize\setlength{\tabcolsep}{3pt}
\caption{Settings of the non-Gaussian study, 100 datasets each.  $f$ is the log mean (counts), the log-odds (binary), the log hazard (survival), the log variance of the returns (volatility), or the log spectral density of an AR process with unit innovation variance (spectra).}
\label{tab:ng-settings}
\begin{tabular}{lllp{4.4cm}}
\toprule
Setting & $n$ & Truth $f$ & Notes \\
\midrule
Low counts & 200, 1000 & $0.3 + 1.2\,e^{-\{(x-0.3)/0.08\}^2} - 0.8x$ & Poisson; mean counts 0.6--3.5 \\
Low counts, grid & 200 & as above & $x_i = (i-1)/(n-1)$, so that BARS can be fitted \\
Jump & 200 & $1 + 0.4\sin(2\pi x) + 0.9\,\mathbb{I}\{x \ge 0.6\}$ & Poisson; the mean rises abruptly 2.5-fold \\
Moderate counts & 200 & $2.3 + 0.8\sin(2\pi x) + 0.6\,e^{-\{(x-0.7)/0.04\}^2}$ & Poisson; a narrow bump on a smooth trend \\
Overdispersed & 200 & $1.5 + 0.8\sin(2\pi x) + 0.6\,e^{-\{(x-0.7)/0.04\}^2}$ & negative binomial, size 2 \\
Binary, smooth & 300 & $2\sin(2\pi x)$ & \\
Binary, skewed design & 400, 1000 & $-1 + 3\,e^{-\{(x-0.35)/0.1\}^2}$ & $x \sim \mathrm{Beta}(2,5)$, so the data are sparse for large $x$ \\
Binary, rare events & 400, 1000 & $-3.8 + 1.8\,e^{-\{(x-0.6)/0.1\}^2}$ & event probability 2\% rising to 12\%; about 14 and 35 events \\
Survival, peak & 400, 1000 & $\log\{1.2\,e^{-4t} + 0.15 + 0.08t^2 + 0.5\,e^{-\{(t-1.5)/0.15\}^2}\}$ & censoring uniform on $(0,4)$; about 58\% of times are events \\
Survival, heavy censoring & 400 & as above & censoring uniform on $(0,2)$; about 37\% events, follow-up ending soon after the peak \\
Survival, smooth & 400 & the same hazard without the peak & censoring uniform on $(0,4)$ \\
Volatility, burst & 2000 & $-9 + 0.8\sin(2\pi x) + 1.8\,e^{-(x-0.6)/0.03}\,\mathbb{I}\{x \ge 0.6\}$ & Gaussian or $t_5$ returns: a sudden rise that decays \\
Volatility, smooth & 2000 & $-9 + 0.8\sin(2\pi x)$ & Gaussian returns, with the same noise as the Gaussian burst setting \\
Spectrum, AR(1) & 256, 1024 & AR(1), $\phi = 0.9$ & smooth, rising towards $\omega = 0$ \\
Spectrum, AR(4) & 256, 1024 & AR(4), $\phi = (0.9, -0.9, 0.9, -0.9)$ & two sharp peaks; the spectrum spans almost four orders of magnitude \\
\bottomrule
\end{tabular}
\end{table*}

\begin{table*}[t]
\centering
\footnotesize
\setlength{\tabcolsep}{3pt}
\caption{Non-Gaussian study.  \texttt{freebie} against the other method with the lowest interval score in each setting, 100 datasets per setting.  RMSE of the posterior mean, average pointwise coverage of the 95\% band, interval score of that band, and simultaneous coverage (share of datasets in which the simultaneous 95\% band contains the whole curve). \texttt{freebie} is the Poisson fit for counts, the negative binomial fit for overdispersed counts, and the leave-one-out choice between Gaussian and $t_5$ returns for volatility. Every method is in Tables~\ref{tab:ng-counts}--\ref{tab:ng-spec}.}
\label{tab:ng-summary}
\begin{tabular}{lrrrrlrrrr}
\toprule
 & \multicolumn{4}{c}{\texttt{freebie}} & \multicolumn{5}{c}{Best other method (lowest interval score)} \\
\cmidrule(lr){2-5}\cmidrule(lr){6-10}
Setting & RMSE & Cov. & Int.\ score & Simult. & Method & RMSE & Cov. & Int.\ score & Simult. \\
\midrule
\multicolumn{10}{l}{\emph{Counts}} \\
\quad Low counts & 0.216 & 0.957 & 1.059 & 0.99 & GAM (ad) & 0.181 & 0.917 & 0.853 & 0.81 \\
\quad Low counts, $n = 1000$ & 0.094 & 0.947 & 0.454 & 0.99 & GAM (ad) & 0.082 & 0.941 & 0.401 & 0.92 \\
\quad Low counts, grid & 0.213 & 0.956 & 1.061 & 0.99 & GAM (ad) & 0.177 & 0.917 & 0.880 & 0.85 \\
\quad Jump & 0.140 & 0.910 & 0.801 & 0.56 & Stan & 0.145 & 0.864 & 1.018 & 0.00 \\
\quad Moderate counts & 0.098 & 0.883 & 0.567 & 0.52 & Stan & 0.092 & 0.908 & 0.497 & 0.41 \\
\quad Overdispersed & 0.180 & 0.915 & 0.893 & 0.87 & Stan (NB) & 0.173 & 0.926 & 0.829 & 0.89 \\
\multicolumn{10}{l}{\emph{Binary}} \\
\quad Smooth & 0.057 & 0.963 & 0.259 & 0.96 & \texttt{gambms} & 0.051 & 0.934 & 0.222 & 0.89 \\
\quad Skewed design & 0.060 & 0.937 & 0.297 & 0.86 & Stan & 0.059 & 0.952 & 0.282 & 0.89 \\
\quad Skewed design, $n = 1000$ & 0.038 & 0.953 & 0.179 & 0.95 & GAM (cr) & 0.039 & 0.959 & 0.177 & 0.97 \\
\quad Rare events & 0.023 & 0.949 & 0.116 & 0.92 & Stan & 0.022 & 0.931 & 0.103 & 0.92 \\
\quad Rare events, $n = 1000$ & 0.019 & 0.949 & 0.090 & 0.94 & Stan & 0.017 & 0.936 & 0.076 & 0.87 \\
\multicolumn{10}{l}{\emph{Survival}} \\
\quad Peak & 0.221 & 0.934 & 1.108 & 0.89 & Stan & 0.216 & 0.924 & 1.106 & 0.75 \\
\quad Peak, 1000 subjects & 0.164 & 0.931 & 0.798 & 0.88 & Stan & 0.160 & 0.915 & 0.829 & 0.66 \\
\quad Heavy censoring & 0.245 & 0.948 & 1.190 & 0.94 & GAM (cr) & 0.259 & 0.928 & 1.222 & 0.80 \\
\quad Smooth hazard & 0.164 & 0.959 & 0.804 & 0.99 & GAM (ad) & 0.140 & 0.943 & 0.678 & 0.96 \\
\multicolumn{10}{l}{\emph{Volatility}} \\
\quad Burst, Gaussian returns & 0.133 & 0.950 & 0.599 & 0.89 & GAM (ad) & 0.168 & 0.896 & 1.126 & 0.00 \\
\quad Burst, $t_5$ returns & 0.172 & 0.934 & 0.860 & 0.68 & Stan ($t$) & 0.199 & 0.896 & 1.305 & 0.00 \\
\quad Smooth, Gaussian returns & 0.089 & 0.951 & 0.425 & 1.00 & Stan (Gaussian) & 0.076 & 0.982 & 0.375 & 1.00 \\
\multicolumn{10}{l}{\emph{Spectra}} \\
\quad AR(1), $n = 256$ & 0.250 & 0.944 & 1.156 & 1.00 & GAM (cr) & 0.225 & 0.940 & 1.076 & 0.84 \\
\quad AR(1), $n = 1024$ & 0.122 & 0.951 & 0.590 & 0.99 & GAM (ad) & 0.106 & 0.943 & 0.495 & 0.91 \\
\quad AR(4), $n = 256$ & 0.528 & 0.862 & 3.379 & 0.94 & GAM (cr) & 0.542 & 0.820 & 3.820 & 0.10 \\
\quad AR(4), $n = 1024$ & 0.247 & 0.899 & 1.276 & 0.98 & GAM (cr) & 0.291 & 0.894 & 1.721 & 0.00 \\
\bottomrule
\end{tabular}

\end{table*}

We simulate 100 datasets in each of 22 settings (Table~\ref{tab:ng-settings}).  One realisation from each of these settings (as well as the \texttt{freebie} fits; posterior means and 95\% credible bands) can be seen in Figure~\ref{fig:ng-all}.  Each likelihood has a smooth truth, a truth with a local or abrupt feature, and a setting with less information or more data.  For counts and binary data $x$ is drawn uniformly on $[0,1]$ unless stated.  For survival data the evaluation points are 200 equally spaced times (Section~\ref{sec:sim-protocol}).  For volatility data $x_i = i/n$ is the time of the $i$th return.  For spectral data the evaluation points are the Fourier frequencies $\omega_j = 2\pi j/n$, $j = 1, \dots, n/2 - 1$.  

The counts with a jump are the abrupt change that free knots are designed for; every other count and binary truth is smooth.  The narrow bump in the moderate and overdispersed counts is a hard local feature, barely detectable under overdispersion.  The rare-event settings test the knot rule for binary data (Section~\ref{sec:augment}), which counts observations rather than events, so a segment can contain many observations and no event.  This is also where P{\'o}lya--Gamma samplers are known to mix slowly \citep{johndrow2019}.  

We do not consider short volatility series.  Each squared return carries so little information (its log has standard deviation about 2.2) that no method can resolve a short burst from a few hundred returns.

The spectra are the two autoregressive benchmarks that are standard for Bayesian spectral density estimation \citep{choudhuri2004,edwards2019,maturana2021}, i.e., an AR(1) process whose spectrum is smooth, and an AR(4) process whose spectrum has two sharp peaks and spans almost four orders of magnitude.  Every spectral method fits the Whittle likelihood to the raw periodogram $I_j = |\sum_t z_t e^{-\mathrm{i}\omega_j t}|^2/(2\pi n)$ of the mean-centred time series $z_1, \dots, z_n$.

\texttt{freebie} uses the defaults of Table~\ref{tab:defaults}, except for negative binomial counts where knots are kept at least 2.5\% of the range of $x$ apart.  Without it, 2 of 30 pilot fits diverged at a boundary where all counts were zero.  For counts \texttt{freebie} is fitted with both the Poisson and the negative binomial likelihoods in every setting.  For volatility it is fitted with Gaussian and with $t_5$ returns, and the fit with the larger approximate leave-one-out predictive density is kept \citep{vehtari2017}.  We report that choice as the \texttt{freebie} fit.  

The comparators are those of Section~\ref{sec:sim-protocol};  GAMs with cubic regression (cr) and adaptive (ad) bases, the same models fitted by Stan, and \texttt{gambms} for counts and binary data.  In addition, we consider HARE for survival (a point estimate only), and BARS for Poisson counts on the equally spaced design, the only one its code accepts \citep{wallstrom2008}.  For overdispersed counts the GAM and Stan comparators are also fitted with negative binomial likelihoods.  For spectra \texttt{freebie} uses $K = 1$, so its noise model is the normal mixture for $\log\mathrm{Exp}(1)$, and the comparators are the GAMs, fitted with the Whittle likelihood, the Bernstein polynomial prior with Dirichlet-process weights \citep{choudhuri2004}, as implemented in \texttt{beyondWhittle} \citep{beyondwhittle}, and the P-spline prior of \citet{maturana2021} (40 cubic B-splines, second-order difference penalty).  The last two are run at their package defaults for 16{,}000 iterations, of which 8{,}000 are burn-in.  Every Stan chain starts at zero (with Stan's default random initial values, one chain in a pilot stuck far from the data ($\hat{R}$ 2.6)).

A piecewise-exponential model is a Poisson model with an offset, so we also fit \texttt{gambms} to the survival data, with the log exposure of each interval as the offset.  This is not a use its authors tested.  They studied Gaussian, binary, and Poisson responses without offsets \citep{kang2023}, and neither their paper nor the package documentation mentions offsets or survival data.  \texttt{gambms} nevertheless reads an offset from the model formula and passes it to its fitting routines.  In the released version the offset is added to the linear predictor twice.  This is harmless in scenarios without an offset, as for the count and binary data here, but with the widely varying exposures of survival data it makes every added knot look worse, whatever the prior on $g$.  The released version accepted almost no interior knots (0.05--0.34 on average), so its log hazard was close to a straight line, with pointwise coverage 0.22--0.37 and interval score 8.5--10.7 (against about 1 for every other method).  Only an offset revealed the error (the offset enters the fit correctly the first time and is then added a second time), so the authors' own examples would not have met it.  We therefore also fit a copy of \texttt{gambms} in which that one line is corrected, so that the offset is added once, and changed nothing else.  Table~\ref{tab:ng-surv} gives both versions, and the comparisons below use the corrected one.  

With 400 subjects the corrected version ran on all 300 datasets and behaved as \texttt{gambms} does on sparse binary data.  It used half as many interior knots as \texttt{freebie} or fewer (1.4--3.3 on average, against 3.3--6.2), its error was within 10\% of that of \texttt{freebie}, and its bands were too narrow, with pointwise coverage 0.90--0.92 and simultaneous coverage 0.68--0.79, against 0.93--0.96 and 0.89--0.99 for \texttt{freebie}.  

With 1000 subjects it stopped with an error in 97 of 100 datasets (the released version in 6), so we do not report it for that setting.  For each proposed knot configuration \texttt{gambms} fits the Poisson model by iteratively reweighted least squares (R's \texttt{glm.fit}).  If that fit fails, the sampler stops the whole run instead of rejecting the proposal.  With 1000 subjects the data support more knots, the corrected version proposes more of them, and in almost every run one of these fits failed.  The three runs that finished never accepted an interior knot.  Rejecting such proposals would be a second change to its sampler, and the result would no longer be \texttt{gambms} with an evident error corrected.  The survival results for \texttt{gambms} should therefore be read as those of a method applied outside the setting it was designed and checked for.

Table~\ref{tab:ng-summary} compares \texttt{freebie} with the best other method in each setting, and Tables~\ref{tab:ng-counts}--\ref{tab:ng-spec} in Appendix~\ref{app:ng} give every method.

\subsubsection{Where free knots help}

The settings with an abrupt or local feature on a log scale are where \texttt{freebie} does best, and its advantage is mostly in the credible bands.  

For the counts with a jump its interval score is 0.80, against 1.02 for Stan and 1.36--1.38 for the GAMs, and its simultaneous band contains the whole curve in 56\% of datasets.  No GAM or Stan band does so in any dataset, and \texttt{gambms} in 28\%.  The penalised fits smooth the jump with a single smoothing parameter, so their bands are too narrow beside it.  

For volatility with a burst the \texttt{freebie} fit has 21\% less error than the adaptive GAM with Gaussian returns and 13\% less than Stan with $t$ returns when the returns are $t_5$, and about half and two-thirds of the interval score (0.60 against 1.13; 0.86 against 1.31).  Its simultaneous coverage is 0.89 with Gaussian returns and 0.68 with $t_5$ returns, against 0 for every comparator in both (a smooth fit cannot follow a rise that happens within a few returns).  The leave-one-out choice of $\nu$ picked the right model in 199 of the 200 burst datasets and in all 100 smooth ones.  This matters because the $t_5$ fit to Gaussian returns covers only 0.59 of the curve on the burst and 0.51 on the smooth truth, and the Gaussian fit to $t_5$ returns 0.84 (Table~\ref{tab:ng-vol}).

For survival with a peak, \texttt{freebie} and Stan are equally accurate (interval scores 1.11 and 1.11 with 400 subjects, 0.80 and 0.83 with 1000), but the \texttt{freebie} band contains the whole hazard in 89\% and 88\% of datasets, against 75\% and 66\% for Stan, 19--46\% for the GAMs and, with 400 subjects, 68\% for the corrected \texttt{gambms}.  With heavy censoring, where the peak lies near the end of follow-up, \texttt{freebie} has the lowest error and interval score.  

For the AR(4) spectrum, with its two sharp peaks, \texttt{freebie} has the lowest interval score at both lengths, 12\% below that of the best comparator with $n = 256$ (3.38 against 3.82) and 26\% below with $n = 1024$ (1.28 against 1.72), and its simultaneous band contains the whole spectrum in 94\% and 98\% of series, against at most 10\% for every comparator, whose bands are too narrow at the peaks.  With $n = 1024$ it also has 11--15\% less error than the P-spline prior and the GAMs.  With $n = 256$ there are too few frequencies to place knots precisely at the peaks, and its error is still the lowest but within 3\% of theirs, with bands a quarter to a third wider.  The Bernstein polynomial prior needs a polynomial of degree about 200 and 400 to follow the peaks and has 1.5--2 times the error of the other methods.

\subsubsection{Where data are sparse}

For rare events \texttt{freebie} and Stan are the only methods whose pointwise coverage is above 0.93.  With 400 observations (about 14 events) the \texttt{freebie} band covers 0.95 of the curve on average and the whole curve in 92\% of datasets, the same as Stan, against 0.86--0.87 and 68--71\% for the GAMs.  With 1000 observations Stan has a lower interval score (0.076 against 0.090) and \texttt{freebie} the wider band, with higher simultaneous coverage (0.94 against 0.87).  On the binary data with a skewed design \texttt{freebie}, Stan, and the cubic GAM are within 6\% of one another in interval score.   With 400 observations the \texttt{freebie} band has lower simultaneous coverage than those two (0.86, against 0.89 and 0.92).

\texttt{gambms} (which also samples free knots but approximates the marginal likelihood by Laplace's method) is the least accurate method on every sparse binary setting, with about twice the interval score of \texttt{freebie} for rare events (0.22 against 0.12, and 0.19 against 0.09 with $n = 1000$) and simultaneous coverage of 0.44--0.46.  For rare events it settles on about one knot or fewer (0.6 and 1.1 on average), against 8 and 11 for \texttt{freebie}.  This is the situation for which exact augmentation is intended.  When each observation carries little information, a Gaussian approximation to the likelihood of a knot configuration is at its poorest.  On the smooth binary truth, where \texttt{gambms} also uses fewer than one knot, it has the lowest interval score of any method (0.22, against 0.26 for \texttt{freebie}).

BARS, whose BIC approximation charges $\tfrac12\log n$ per coefficient whatever the signal (Section~\ref{sec:price}), uses about half as many knots as \texttt{freebie} on the low counts with an equally spaced design (3.7 against 7.7).  Its error is 5\% higher, its pointwise coverage 0.91 against 0.96, and its simultaneous coverage 0.84 against 0.99.

\subsubsection{Where the truth is smooth}

When the truth is smooth, a fixed basis with a single smoothing parameter usually does better, and \texttt{freebie} pays for its flexibility in a larger interval score (1.06 against 0.85 for low counts, 0.80 against 0.68 for the smooth hazard), though not in simultaneous coverage.

For the smooth hazard and the smooth volatility the best comparator has 15\% less error (adaptive GAM, 0.140 against 0.164; Stan, 0.076 against 0.089) and an interval score 11--16\% lower, with \texttt{freebie} coverage still at 0.95--0.96.  

On the low counts the adaptive GAM has 13--17\% less error than \texttt{freebie} at both sample sizes and on the equally spaced design.  There the \texttt{freebie} band is also wide; 0.92 against 0.63--0.81 on the log scale with $n = 200$, so that its pointwise coverage (0.96) and simultaneous coverage (0.99) exceed the nominal 0.95, and its interval score is 24\% above that of the adaptive GAM.  With few counts per observation the data say little about where knots should go, so the posterior spreads over many knot configurations (7.7 knots on average at $n = 200$, against 5.8 at $n = 1000$), and averaging over them widens the band (0.92, against 0.63 for the adaptive GAM).  At $n = 1000$ the band narrows to below that of Stan and the cubic GAM (0.38 against 0.42--0.43), with the same coverage.  

For the moderate counts every method under-covers the narrow bump (pointwise coverage 0.78--0.91), Stan having the lowest interval score and \texttt{freebie} the highest simultaneous coverage (0.52 against 0.17--0.41).

On the smooth AR(1) spectrum \texttt{freebie} has 15--16\% more error than the adaptive GAM and 5--11\% more than the cubic GAM, with conservative bands (simultaneous coverage 0.99--1.00, against 0.82--0.92 for the GAMs).  The P-spline prior, at its package defaults, has more than twice the error of the other methods there, and its simultaneous band contains the spectrum in only 7--22\% of series.

\subsubsection{Likelihood variants}

Fitting the negative binomial likelihood to Poisson counts costs little in interval score.  In the five Poisson settings it is within 6\% of that of the Poisson fit, and slightly lower on the low counts.  It costs more in simultaneous coverage where the truth has a feature, which the extra dispersion can partly absorb as noise (0.27 against 0.56 on the jump, and 0.44 against 0.52 on the moderate counts).

On the overdispersed counts every Poisson fit fails as expected (pointwise coverage 0.66--0.72), while the negative binomial fits of \texttt{freebie} and Stan are close (interval scores 0.89 and 0.83, simultaneous coverage 0.87 and 0.89).  

With the Anscombe transformation $2\sqrt{y + 3/8}$ \citep{anscombe1948} and a Gaussian likelihood in place of the Poisson likelihood, \texttt{freebie} does as well on the moderate counts (pointwise coverage 0.88), but not on the low counts, where coverage falls from 0.76 at $n = 200$ to 0.38 at $n = 1000$.  The transformation is biased when counts are small, and more data only narrow the band around the wrong curve.

The probit fit without the knot rule (Table~\ref{tab:ng-binary}) is close to the logistic \texttt{freebie} fit in interval score except for rare events at $n = 1000$ (0.11 against 0.09).  On rare events it uses far fewer knots (2.1 and 2.3 on average, against 7.9 and 11.3), and its bands cover less (pointwise 0.90 and 0.85 against 0.95, simultaneously 0.81 and 0.66 against 0.92 and 0.94).  Its link also differs from that of the truth, so this is not a clean test of the rule alone.

\subsubsection{Failures and computation}

No \texttt{freebie}, GAM, Stan, BARS, HARE, P-spline, or Bernstein polynomial fit failed.  

On survival data with 1000 subjects \texttt{gambms} stopped with an error in 6 of 100 datasets, and its corrected version in 97 (see the paragraph on \texttt{gambms} above).  It ran on every other dataset.  

Despite starting at zero, 8 of the 2{,}700 Stan fits had a largest $\hat R$ above 1.05 (4 for rare events, 2 for heavy censoring, 1 each for the jump and the overdispersed counts).  They are included in the means.  

The \texttt{freebie} cap on the number of B-splines (Table~\ref{tab:defaults}) was reached in at most 0.7\% of draws in every setting except survival with a peak (8.7\%), heavy censoring (6.1\%), rare events (3.7\%), and the smooth hazard (2.5\%), and in 55\% and 2.2\% of draws by the mis-specified fits (Poisson to overdispersed counts, Gaussian to $t_5$ returns).  Raising the survival cap to 30 B-splines removed this but increased the RMSE in all four survival settings, by 0.002--0.009 (paired standard errors 0.001--0.004), and the interval score by 0.005--0.09.  The cap trims knots that the events cannot support.  For binary data the cap follows from the knot rule, which allows at most $n/n_0$ segments.

A \texttt{freebie} fit takes 4--25 seconds for Poisson counts, binary, and survival data, and 36--41 seconds for volatility (both fits and the choice between them).  The negative binomial fit is slower, 12--75 seconds at $n = 200$ and about 4 minutes at $n = 1000$, because a P{\'o}lya--Gamma draw costs time in proportion to $y_i + r$ (Section~\ref{sec:latent}).  Stan takes 6--90 seconds (4--5 minutes for volatility), GAMs under 25 seconds (1--2.5 minutes for the adaptive GAM on volatility), BARS about 1 second, HARE under 0.1 seconds, and \texttt{gambms} 3--20 minutes.

\subsubsection{Summary}

Across the 22 settings the pattern of the Gaussian benchmark repeats.  Where the truth changes abruptly or has a local feature on the scale of the linear predictor (a jump in a Poisson rate, a peak in a hazard, a burst of volatility, sharp peaks in a spectrum), \texttt{freebie} has the lowest or equal-lowest interval score, and its simultaneous bands contain the whole curve far more often than any penalised fit with one smoothing parameter (for example 68--89\% against none for the volatility burst, and 94--98\% against at most 10\% for the AR(4) spectrum).  Where the truth is smooth a penalised spline does better, by about 15\% in error.  Over all settings \texttt{freebie} and Stan have the best average rank by interval score (2.2 and 2.1), and \texttt{freebie} the best by the distance of its simultaneous coverage from 0.95 (1.7, against 2.1 for Stan and 3.2--3.5 for the GAMs).

The \texttt{freebie} bands are well calibrated.  Pointwise coverage is between 0.93 and 0.96 in 17 of the 22 settings.  In the other five it is 0.86--0.92.  In three of them no other method covers more, and in the other two Stan covers slightly more (0.91 against 0.88 for the moderate counts, 0.93 against 0.92 for the overdispersed counts).

The comparison with \texttt{gambms}, which samples free knots but approximates the marginal likelihood of each configuration by Laplace's method, is the closest test of the augmentation.  It matches \texttt{freebie} on smooth binary data but collapses to about one knot on rare events, with about twice the interval score and simultaneous coverage below 0.5.  BARS, with the BIC approximation, likewise settles on half as many knots for Poisson counts and under-covers.  Both are consistent with Section~\ref{sec:price}.   An approximation whose error is large compared with the information in each observation pushes the posterior towards too few knots, and exact augmentation removes that source of error.

\section{Gravitational-wave detector noise}\label{sec:gw}

We now return to the motivating application of PSD estimation in gravitational-wave astronomy.  Two settings matter in practice.  Off-source, the PSD is estimated from a long stretch of data near an event, usually as a Welch average of periodograms of short segments \citep{welch1967}.  On-source, it is estimated from the few seconds that contain the signal, a single periodogram, which is the setting of BayesLine \citep{littenberg2015,chatziioannou2019}.  We first state the likelihood for both (Section~\ref{sec:welch}), then test the free-knot spline on simulated noise with a known PSD, as both a Welch average and against BayesLine on single segments (Section~\ref{sec:gw-sim}), and finally apply it to real LIGO data from the O4a run (Section~\ref{sec:gw-real}).  All fits use the defaults of Table~\ref{tab:defaults} for spectra, except where stated, including the knot penalty $\zeta = 0.3$ with its floor.

\subsection{Likelihood for periodograms and Welch averages}\label{sec:welch}

Let $z_1, \dots, z_T$ be a segment of $T$ samples of a stationary time series sampled at rate $f_s$, with one-sided PSD $S$, and let $w_1, \dots, w_T$ be a taper (window).  The periodogram at frequency $\nu$ (in Hz) is
\[
I(\nu) = \frac{2\,\big|\sum_{t=1}^{T} w_t z_t e^{-2\pi \mathrm{i} \nu t / f_s}\big|^2}{f_s \sum_t w_t^2}, \quad 0 < \nu < f_s/2,
\]
the tapered, one-sided analogue of $I_j$ in Section~\ref{sec:sim-glm}.  If the series is Gaussian, then at Fourier frequencies away from $0$ and $f_s/2$,
\[
I(\nu) = \tilde S(\nu)\, E, \quad E \sim \mathrm{Exp}(1),
\]
to a very close approximation, where $\tilde S$ is $S$ convolved with the squared spectral response of the taper \citep{percival1993}.  It is $\tilde S$, not $S$, that the data identify.  That is, a segment of $T/f_s$ seconds cannot resolve $S$ more finely than $f_s/T$.  We therefore estimate $f = \log \tilde S$, and score every method against $\tilde S$.

Detector noise is usually estimated from a Welch average, i.e., the mean $\bar I$ of the periodograms of $K$ segments.  If the segments are independent,
\[
\bar I(\nu) = \tilde S(\nu)\, G, \qquad G \sim \mathrm{Gamma}(K, K),
\]
with shape and rate $K$, so that $G$ has mean 1 and variance $1/K$.  $K = 1$ is the single periodogram.  On the log scale this is $\log \bar I = f + \log G$, a regression with known non-Gaussian noise, which the normal mixtures of Section~\ref{sec:augment} make conditionally Gaussian.  

We use the Hann taper and keep every second Fourier frequency, which reduces the correlation between neighbouring ordinates from $4/9$ to $1/36$, so that they can be treated as independent, as in the Whittle likelihood.  The segments must not overlap since the 50\% overlap usual in Welch's method \citep{welch1967} would make them dependent.

These can be checked by simulation.  For 300 records from the simulator of Section~\ref{sec:gw-sim}, whose PSD is known, we divided single 4\,s periodograms, and averages of 16 of them, by $\tilde S$, at frequencies more than 3\,Hz from every line.  The first ratio follows $\mathrm{Exp}(1)$ and the second $\mathrm{Gamma}(16, 16)$ (Kolmogorov--Smirnov distances 0.0020 and 0.0026, $p = 0.66$ and $0.36$).  The normal mixtures are within 0.0012 of the exact distributions of $\log G$, and reweighting each fit to the exact likelihood checks what remains (Appendix~\ref{app:is}).  

Two assumptions can fail in detector data.  The first is that the segments are independent.  This holds for broadband noise, whose correlation time is far shorter than a segment, but not at spectral lines.  A detector line is much narrower than the resolution $f_s/T$, so it is close to a sinusoid whose random amplitude persists from one segment to the next, and averaging hardly reduces its variance.  In our simulator the 16-segment average behaves like 1.1 independent segments within 0.25\,Hz of a detector line, against 16.0 elsewhere.  The $\mathrm{Gamma}(K, K)$ likelihood therefore overstates the precision of the data at lines.  We keep it nonetheless, because allowing for this would need the lines to be known in advance; Section~\ref{sec:gw-sim} measures what it costs in coverage at the lines.  The second assumption is that the noise is Gaussian, which glitches, short bursts of non-Gaussian noise, violate.  The O4a data of Section~\ref{sec:gw-real} contain none.

\subsection{Simulated detector noise}\label{sec:gw-sim}

We simulate noise whose PSD is known and modelled on LIGO Livingston data from the first part of the fourth observing run (O4a).  We use three contiguous 64\,s stretches of strain from the Gravitational Wave Open Science Center \citep{gwosc}, starting at GPS time 1378864021.  The broadband part is given by, 
\begin{multline}
S_0(\nu) = A\{(\nu/132)^{-1.37} + (\nu/41.4)^{-6.80} \\
+ 1 + (\nu/768)^{2.42}\}
\end{multline}
with $A = 1.00\times10^{-47}$\,strain$^2$\,Hz$^{-1}$ (one-sided).  This form, which gives a gentle low-frequency slope, a steep wall below about 40\,Hz, a floor, and a rise at high frequencies, is fitted by least squares to the logarithm of the Welch average of all 48 four-second segments on 20--1000\,Hz, with the lines masked.  It follows the data to within 0.068 decades (root mean square), against 0.063 expected from the averaging noise alone.  

\begin{figure}[t]
\centering
\includegraphics[width=\columnwidth]{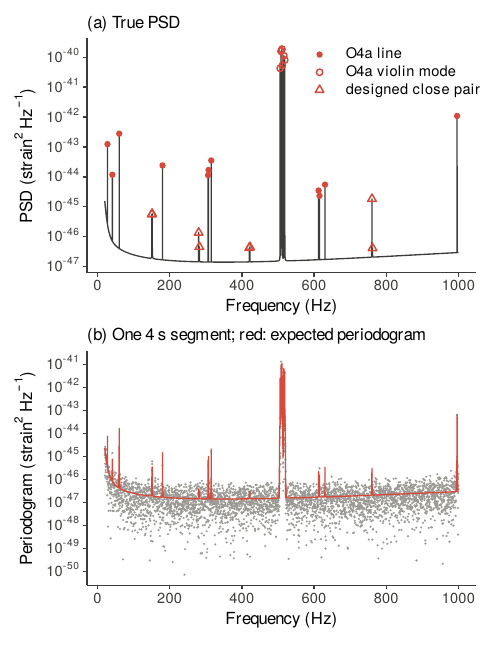}
\caption{Simulated detector noise, as one-sided PSDs at the level of the O4a data.  (a) The true PSD: the broadband part fitted to LIGO Livingston O4a data, the 18 lines found in those data (seven of them violin modes) and four designed close pairs.  (b) The periodogram of one 4\,s segment (grey), Tukey-windowed as in the comparison with BayesLine, and its expected value $\tilde S$ (red), against which all fits are scored.}
\label{fig:sim-psd}
\end{figure}

We add 26 lines to it.  Eighteen are the lines found in the O4a data, among them the 60\,Hz mains line and seven violin modes of the mirror suspensions at 506--519\,Hz, each with the power measured in the data.  As in real detectors, these lines are far narrower than the frequency resolution of a segment (effectively sinusoids, with all their power in one frequency cell of the simulation).  The other eight form four designed close pairs, 1, 1.5 and 2\,Hz apart, one with very unequal heights, with Lorentzian half-widths of 0.02 and 0.1\,Hz, to test whether neighbouring lines are resolved.  Each series is 64\,s long at 2048\,Hz, generated in the frequency domain with independent complex Gaussian coefficients, so that it is stationary and Gaussian with exactly this PSD, and we analyse 20--1000\,Hz, below the Nyquist frequency of 1024\,Hz.  Below 20\,Hz (which is not analysed) the same form is extended to 1\,Hz.  Leakage from these frequencies into the analysed band is included in the expected periodograms $\tilde S$, computed exactly as the convolution of the PSD with the spectral response of each taper, against which all fits are scored (Figure~\ref{fig:sim-psd}).

We score the posterior median of $\log_{10}\tilde S$ by its RMSE over all frequencies, over frequencies more than 1.5\,Hz from a line (the broadband part), and within 1.5\,Hz of a line (the lines part).  We score the pointwise credible bands by their coverage of $\log_{10}\tilde S$ in the same two regions.  

We measure the height of a line as its peak above the local floor (the largest value of $\log_{10}$ PSD within 0.75\,Hz of the line, minus the median of $\log_{10}$ PSD 3--6\,Hz away).  We score only lines at least 0.1 decades high in $\tilde S$, and count one as detected if its height in the fitted PSD is at least 0.1 decades and at least half its true height.  Away from the lines, a spurious bump (or dip) is a run of frequencies over which the fit is more than 0.15 decades above (or below) $\tilde S$.

\subsubsection{Welch averages}  

We first fit the spline as it would be used on real data (Section~\ref{sec:gw-real}); to a Welch average of each of 100 simulated 64\,s records, keeping every second Fourier frequency on 20--1000\,Hz.  We try two ways of cutting the record, sixteen Hann-windowed 4\,s segments ($K = 16$, 1960 ordinates at 0.5\,Hz) and four 16\,s segments ($K = 4$, 7840 ordinates at 0.125\,Hz), which trade precision for resolution.  Each is scored against its own $\tilde S$.  BayesLine models a single segment and cannot be given a Welch average.  Fixed-knot P-spline priors with the same likelihood exist \citep{aimen2025}, but we do not compare with them here, so Table~\ref{tab:gw-welch} reports the free-knot spline alone.

Away from the lines both are accurate and calibrated.  The error of the posterior median is 0.016 decades for $K = 16$ and 0.018 for $K = 4$, and the 95\% and 50\% bands cover $\tilde S$ at 0.96 and 0.53 of these frequencies for both.  At the lines the finer grid matters.  With $K = 16$ the error within 1.5\,Hz of a line is 0.27 decades and the 95\% band covers only 0.73 of these frequencies.  With $K = 4$ the error is 0.20, lower in every one of the 100 records, and the coverage 0.87.  

Coverage at lines falls short for two reasons: the grid is too coarse for peaks this narrow, and a line is the same sinusoid in every segment, so averaging segments makes the data there far less precise than the Gamma$(K, K)$ likelihood assumes (Section~\ref{sec:welch}).  Using fewer, longer segments eases both, which is why $K = 4$ covers 0.87 of the line frequencies against 0.73 for $K = 16$.

The finer grid of $K = 4$ has a cost.  Averaging four periodograms instead of sixteen leaves the data noisier (the raw average has error 0.234 decades, against 0.127), so the broadband band is 20\% wider, and the fit takes about 30 minutes instead of two.  Both settings detect about three quarters of the lines.  No chain approached the cap of 250 B-splines (the largest basis in any draw was 96 for $K = 16$ and 143 for $K = 4$), and reweighting to the exact likelihood left 94\% and more than 99\% of the draws effective and changed the coverage by at most 0.002.

\begin{table}[t]
\centering
\caption{Simulated O4a-like noise, 100 records of 64\,s.  \texttt{freebie} is fitted with the defaults to the Welch average of sixteen 4\,s segments ($K = 16$, 0.5\,Hz) or four 16\,s segments ($K = 4$, 0.125\,Hz), Hann-windowed.  Means over records.  Error is the RMSE of $\log_{10}$(posterior median / $\tilde S$), in decades, against the $\tilde S$ of each segment length.  Broadband means more than 1.5\,Hz from a line and lines means within 1.5\,Hz.  The raw Welch average has error 0.127 ($K = 16$) and 0.234 ($K = 4$) over all frequencies.}
\label{tab:gw-welch}
\begin{tabular}{lrr}
\toprule
 & $K = 16$ & $K = 4$ \\
\midrule
Error, all frequencies & 0.071 & 0.053 \\
Error, broadband & 0.016 & 0.018 \\
Error, lines & 0.270 & 0.199 \\
95\% coverage, broadband & 0.965 & 0.964 \\
50\% coverage, broadband & 0.529 & 0.529 \\
95\% coverage, lines & 0.733 & 0.872 \\
50\% coverage, lines & 0.350 & 0.431 \\
Width of the 95\% band, broadband & 0.063 & 0.076 \\
Lines detected & 0.742 & 0.730 \\
B-splines, mean & 68.0 & 91.6 \\
Posterior median of $g$ & 1237 & 689 \\
Effective draws after reweighting & 0.938 & 0.999 \\
Seconds per fit & 124 & 1711 \\
\bottomrule
\end{tabular}
\end{table}

For $K = 16$ we also fitted 50 of the records with $\zeta = 0$.  The penalty raised the broadband coverage of the 95\% and 50\% bands from 0.94 and 0.47 to 0.96 and 0.51, and the 95\% coverage at the lines from 0.71 to 0.74.  It added about ten B-splines and widened the broadband band by about a fifth (0.063 against 0.052 decades), while the broadband error rose by 0.001 decades.

\subsubsection{Comparison with BayesLine} 

\begin{table*}[t]
\centering
\footnotesize
\caption{Simulated O4a-like noise, the first 4\,s of 50 records.  \texttt{freebie} ($K = 1$, defaults) and BayesLine ($10^6$ iterations) on the same data, each with two chain seeds.  Means over segments.  Coverage is the share of frequencies at which the band contains $\tilde S$, the expected Tukey-windowed periodogram.  Error is the RMSE of $\log_{10}$(posterior median$/\tilde S$), in decades.  Broadband: more than 1.5\,Hz from a line.  Lines: within 1.5\,Hz.  Low-frequency wall: broadband frequencies below 40\,Hz.  Whitening: Kolmogorov--Smirnov distance from $\mathrm{Exp}(1)$ of the held-out periodograms divided by the fitted PSD (0.0036 for $\tilde S$).}
\label{tab:gw-bl}
\begin{tabular}{lrrrr}
\toprule
 & \multicolumn{2}{c}{\texttt{freebie}} & \multicolumn{2}{c}{BayesLine} \\
\cmidrule(lr){2-3}\cmidrule(lr){4-5}
 & seed 1 & seed 2 & seed 1 & seed 2 \\
\midrule
90\% coverage, broadband        & 0.902 & 0.916 & 0.864 & 0.861 \\
50\% coverage, broadband        & 0.514 & 0.523 & 0.458 & 0.453 \\
90\% coverage, lines            & 0.658 & 0.658 & 0.581 & 0.574 \\
50\% coverage, lines            & 0.314 & 0.317 & 0.272 & 0.273 \\
Width of the 90\% band, broadband & 0.180 & 0.181 & 0.081 & 0.081 \\
Seconds per segment             & 218 & 189 & 3804 & 3692 \\
Error, all frequencies          & 0.149 & 0.141 & 0.114 & 0.115 \\
Error, broadband                & 0.069 & 0.065 & 0.050 & 0.050 \\
Error, lines                    & 0.514 & 0.486 & 0.398 & 0.400 \\
Error, low-frequency wall       & 0.160 & 0.136 & 0.129 & 0.117 \\
Lines detected                  & 0.552 & 0.548 & 0.601 & 0.602 \\
Bumps / dips per segment        & 6.7 / 8.9 & 6.7 / 8.7 & 4.4 / 4.6 & 4.3 / 4.9 \\
Whitening, broadband            & 0.0096 & 0.0082 & 0.0081 & 0.0079 \\
\bottomrule
\end{tabular}
\end{table*}

BayesLine \citep{littenberg2015}, part of BayesWave \citep{cornish2015,cornish2021}, models the broadband part of the PSD with a cubic spline through a variable number of control points, whose frequencies and values are sampled by reversible jump, and each line with its own Lorentzian, whose number, frequency, amplitude and width are also sampled by reversible jump.  It models the Fourier coefficients of a single segment, not an average of periodograms, so the comparison is on one segment (the first 4\,s of each of the first 50 of the 100 records above, for which the spline uses $K = 1$).  We used 50 records, since BayesLine takes about an hour to run on 4\,s segments.  

We ran BayesWave 1.1.3 in its noise-only mode for $10^6$ iterations, with the data scaled to O4a strain, and fitted the spline with the defaults to BayesWave's own Tukey-windowed Fourier coefficients (0.25\,Hz, 20--1000\,Hz), so that both methods see identical data.  BayesWave reports 50\% and 90\% bands, so we compare those.  Each segment was fitted twice by each method, with different random seeds, to measure how far a method's answer depends on its seed rather than the data.  

Each record has 15 further 4\,s segments that neither method saw. As a check that does not need the true PSD, we divide their periodograms by each fitted PSD.  If the fit is right, the ratios are $\mathrm{Exp}(1)$.

Table~\ref{tab:gw-bl} gives the results.  In this comparison the \texttt{freebie} bands are the better calibrated.  Its 90\% and 50\% bands contain the true PSD at 90--92\% and 51--52\% of the broadband frequencies, close to their nominal levels, whereas BayesLine's contain it at only 86\% and 45--46\%.  BayesLine's bands are about half as wide as those of \texttt{freebie}, too narrow for the errors they have to cover.  Since signal inference needs the uncertainty in the PSD as well as its value, bands of the right width matter as much as accuracy.  At the lines both methods fall short, \texttt{freebie} less so (66\% against 58\% for the 90\% bands).  

\texttt{freebie} is also 17--20 times faster, at 3--4 minutes per segment against 62--63.  Iteration counts are not comparable between the two samplers, since a within-model sweep of \texttt{freebie} moves every knot with the coefficients integrated out, whereas an iteration of BayesWave is a single proposal.  What matters is the time to a converged answer, and \texttt{freebie}'s chains, though shorter, agree more closely across seeds (a median difference of 0.018 decades, against 0.033 for BayesLine) and are unchanged when run three times as long.

BayesLine, with an explicit model for each line and a smooth spline for the broadband, is the more accurate method.  Its error is 0.050 decades in the broadband and 0.40 at the lines, against 0.065--0.069 and 0.49--0.51 for \texttt{freebie}.  The difference is small next to what both achieve, since both remove about three quarters to four fifths of the error of the raw periodogram (0.56 decades), and at the low-frequency wall they are close (0.12--0.13 against 0.14--0.16).  BayesLine finds slightly more lines (60\% against 55\%), and \texttt{freebie}, fitted to a single noisy periodogram, leaves a few more small bumps and dips in the broadband (about 7 and 9 per segment, against 4 and 5).  

On the held-out data both methods whiten well.  The ratios are close to $\mathrm{Exp}(1)$ for both (distance in the broadband 0.0082--0.0096 for \texttt{freebie} and 0.0079--0.0081 for BayesLine, against 0.0036 for the true PSD).  

With no model of lines and no tuning, \texttt{freebie} thus gives calibrated bands at a twentieth of the cost of a model built for detector noise, with errors about 20--30\% higher.

\subsection{LIGO Livingston O4a data}\label{sec:gw-real}

We analyse 64\,s of LIGO Livingston O4a strain data at 4096\,Hz \citep{gwosc}, GPS 1378864085--1378864149, and hold out the 64\,s on either side of it to test the fit.  The simulator of Section~\ref{sec:gw-sim} was built from these 192\,s.  The analysed stretch was chosen at random from data passing the category 1 and 2 data-quality flags, away from hardware injections and catalogued events.  We analyse 20--1600\,Hz.  Whitened over this band, all 192\,s look Gaussian (excess kurtosis 0.005). 

We fit two Welch averages of the 64\,s.  One of sixteen Hann-windowed 4\,s segments ($K = 16$; 3160 ordinates at 0.5\,Hz), and one of four 16\,s segments ($K = 4$; 12{,}640 ordinates at 1/8\,Hz), which resolves the lines four times more finely at the cost of a noisier average.  

The $K = 16$ fit uses 139 B-splines on average and takes 2.5 minutes.  The $K = 4$ fit, for which we raise the cap from 250 to 500 and double the chain length, uses 232 and takes 27 minutes.

\begin{figure}[t]
\centering
\includegraphics[width=\columnwidth]{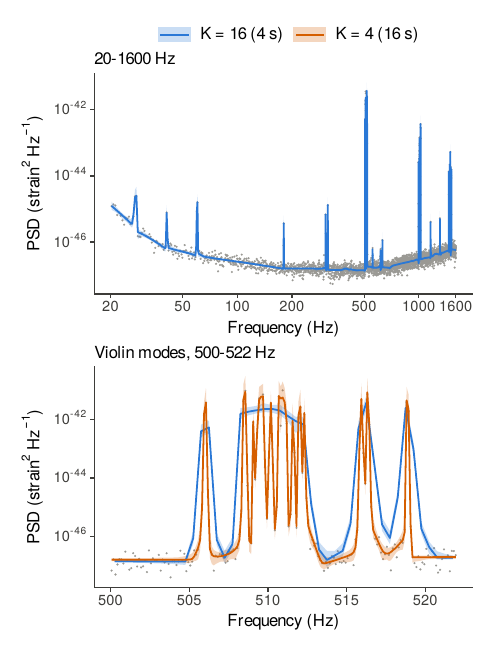}
\caption{LIGO Livingston O4a data, GPS 1378864085--1378864149, one-sided PSD: posterior median and 95\% band of the fit to the Welch average of sixteen Hann-windowed 4\,s segments ($K = 16$, 0.5\,Hz) and of four 16\,s segments ($K = 4$, 1/8\,Hz), with the Welch average (grey).  Top: the $K = 16$ fit, 20--1600\,Hz.  Bottom: the violin modes, 500--522\,Hz, where the $K = 4$ fit separates modes that the $K = 16$ fit merges; grey, the $K = 4$ average.}
\label{fig:o4}
\end{figure}

Figure~\ref{fig:o4} shows both fits.  The finer grid separates what the $K = 16$ fit merges.   In the cluster of violin modes at 508--512\,Hz the $K = 4$ fit shows separate peaks where the $K = 16$ fit has a single plateau, and between the modes near 516 and 519\,Hz it falls nearly to the noise floor.  Fits to the two held-out stretches look the same.

\begin{figure}[t]
\centering
\includegraphics[width=\columnwidth]{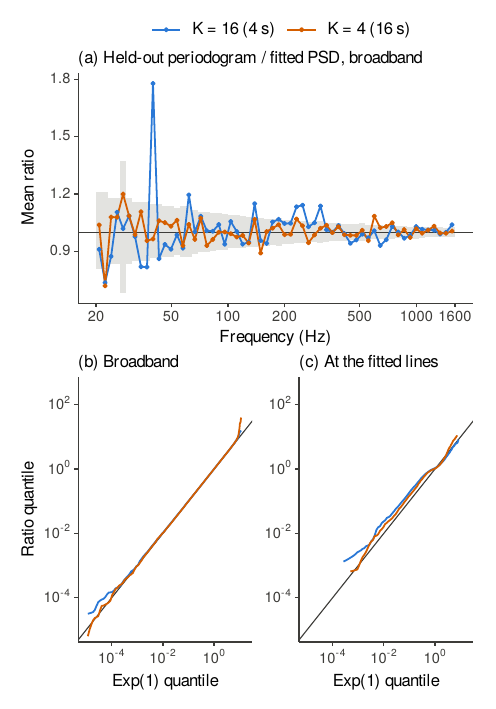}
\caption{Held-out whitening test on the O4a data.  The fits to the analysed stretch divide the periodograms of the 64\,s on either side, which they have not seen.  Thirty-two 4\,s periodograms for $K = 16$, and eight 16\,s periodograms for $K = 4$.  (a) Mean ratio away from the fitted lines in 60 bins of equal width in log frequency.  Grey, the central 95\% range of the mean of as many independent $\mathrm{Exp}(1)$ variables.  (b) Quantiles of the ratios away from the lines, and (c) at the fitted lines, against those of $\mathrm{Exp}(1)$.  On the diagonal the fit is exact.}
\label{fig:whiten-o4}
\end{figure}

To test the fits we divide the periodograms of the held-out stretches, on the same frequencies and with the same taper, by the fitted PSD and compare the ratios with $\mathrm{Exp}(1)$ (Figure~\ref{fig:whiten-o4}).  Away from the fitted lines, the largest difference between the distribution function of the ratios and that of $\mathrm{Exp}(1)$ is 0.0027--0.0034 for $K = 16$ and 0.0028--0.0057 for $K = 4$, and the mean ratio is 1.006--1.008 and 0.999--1.015.  For $K = 16$, 0.08--0.13\% of the ratios lie beyond each of the 0.1\% and 99.9\% points of $\mathrm{Exp}(1)$, against 0.1\%.  The fit thus whitens the held-out noise to within sampling error, except near 41\,Hz (Figure~\ref{fig:whiten-o4}(a)).  The line there is not stationary.  It stands 2.7 times above the local noise level in the analysed stretch but 3.4 and 12.5 times in the held-out ones, too weak in the analysed stretch for the $K = 16$ fit to treat it as a line.  The $K = 4$ fit, with its finer grid, does fit it.  

At the fitted lines the ratios depart from $\mathrm{Exp}(1)$ (distance 0.15--0.18 for $K = 16$, 0.14 for $K = 4$), as expected even for a perfect fit, because lines are coherent and can change from one stretch to the next (Section~\ref{sec:welch}).  Reweighting to the exact likelihood leaves 92\% of the draws effective for $K = 16$ and 99.9\% for $K = 4$, and moves the posterior median by at most 0.005 and 0.002 decades, against a typical posterior standard deviation of 0.015 and 0.020.

A single periodogram of the first 16\,s ($K = 1$, the same 1/8\,Hz grid) resolves the lines as finely, but its fit has narrow dips below the broadband level, where two or three neighbouring ordinates happen to be very small, as single $\mathrm{Exp}(1)$ variables often are, and it whitens the held-out data less well (distance 0.0032--0.0073, mean ratio 1.019--1.037), because 16\,s of data fix the level less precisely than 64\,s.  A single periodogram of the whole 64\,s (50{,}560 ordinates at 1/32\,Hz) was beyond the sampler in the time we allowed.  After 60{,}000 sweeps (6.4 hours) the mean number of B-splines was still rising, from 349 in the first fifth of the kept draws to 376 in the last.

\section{Other real-data examples}\label{sec:real}

\begin{figure}[!ht]
\centering
\includegraphics[width=\columnwidth]{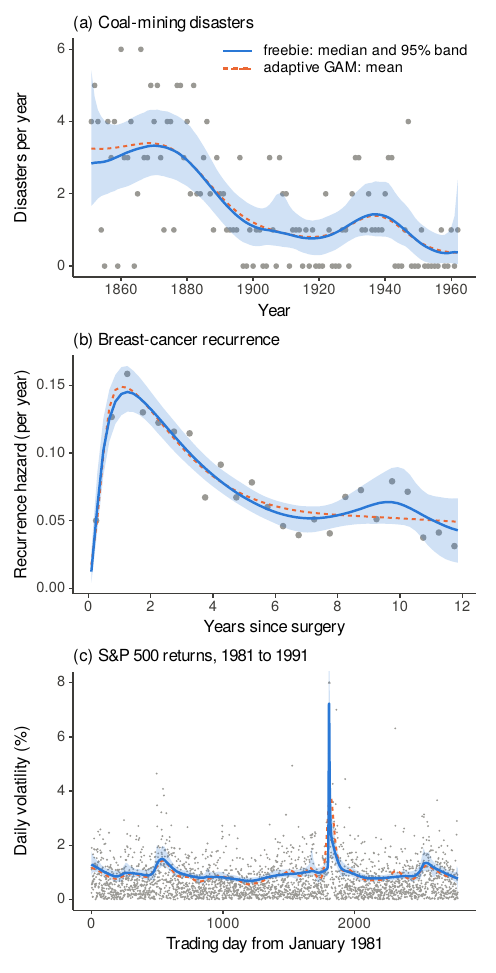}
\caption{Real-data examples.  Posterior median and pointwise 95\% band of \texttt{freebie} (blue) and the posterior mean of the adaptive GAM (orange, dashed). (a) Coal-mining disasters per year. (b) Hazard of breast-cancer recurrence, first 12 years; grey points are events divided by time at risk in half-year bins. (c) Daily volatility of S\&P 500 returns, with absolute returns in grey, clipped at 8\%; the \texttt{freebie} fit assumes $t_5$ returns, chosen by leave-one-out cross-validation.}
\label{fig:apps}
\end{figure}

We fit three classic data sets, one for each kind of feature that motivates free knots: a change in the rate of events (coal-mining disasters), a peak in a hazard (breast cancer recurrence), and a burst of volatility (S\&P 500).  Each is fitted with the defaults of Table~\ref{tab:defaults} and compared with the penalised fits of Section~\ref{sec:sim-glm} by ten-fold cross-validated log predictive density (higher is better, and standard errors of differences from the ten folds).  Figure~\ref{fig:apps} shows the fits.

\subsection{Coal-mining disasters}  

The numbers of British coal-mining disasters with ten or more deaths in each year from 1851 to 1962 \citep{jarrett1979}, 191 in all, are the classic example for change-point models and were used by \citet{green1995} to introduce reversible jump.  

The \texttt{freebie} Poisson fit uses 5.5 interior knots on average.  Its rate falls from a peak of about 3.3 disasters a year around 1870, most steeply in the 1880s, to about 0.8 a year around 1920.  It then rises to about 1.4 in the late 1930s (posterior probability 0.93 that the rate in 1937 exceeds that in 1920) before falling to about 0.4 by 1960 (Figure~\ref{fig:apps}a).  The posterior does not favour a single abrupt drop.  The data are too few to distinguish a step from a decline over two or three decades, and the cross-validated scores of \texttt{freebie} and the GAMs are indistinguishable ($-171.3$ against $-170.1$ and $-170.5$; differences $-1.3$ and $-0.8$, standard errors 1.3 and 0.9).

\subsection{Breast-cancer recurrence}  

The Rotterdam tumour bank \citep{royston2013} records the time to recurrence after surgery for 2{,}982 women with primary breast cancer, with 1{,}518 recurrences and follow-up of up to 19 years.  The hazard of recurrence is known to rise in the first year or two and then fall.  

The \texttt{freebie} piecewise-exponential fit (7.6 interior knots on average) places the peak at 1.25 years (95\% interval 0.87--1.64), with a hazard of 0.147 per year (0.132--0.166), against 0.012 per year just after surgery.  By six years the hazard has fallen to about 0.055 (Figure~\ref{fig:apps}b).  The adaptive piecewise-exponential GAM agrees up to about eight years.  After a minimum near seven years, \texttt{freebie} shows a second, smaller rise to about 0.064 per year near ten years.  The crude rates show it too (0.068 per year between 8.5 and 10.5 years, against 0.044 between 6 and 8), as does the cubic GAM, while the adaptive GAM smooths it away.  Fewer patients remain at risk by then (801 at 8.5 years), so the band is wide, and the posterior probability that the hazard rises between these two periods is 0.88.  The rise is suggested rather than established.  The cross-validated score of \texttt{freebie} is the highest ($-5061.9$), ahead of the adaptive and cubic GAMs by 1.1 and 5.8 (standard errors 2.5 and 4.5) and of a Weibull model by 129 (standard error 12).

\subsection{Volatility of the S\&P 500}  

The daily returns of the S\&P 500 index from January 1981 to April 1991 \citep{verbeek2004}, 2{,}783 trading days, include the crash of 19 October 1987, when the index fell by about 20\%.  

The leave-one-out criterion prefers $t_5$ to Gaussian returns (expected log predictive density $-3659.9$ against $-3696.0$), and the $t_5$ fit uses 21.5 interior knots on average, against 46.9 for the Gaussian fit, which spends knots on single large returns.  The volatility (standard deviation of the daily return) of the $t_5$ fit is about 1.1\% a month before the crash, begins to rise in the week before it, as the market fell, and reaches 7.2\% on the day itself (95\% interval 3.2--21.4\%).  It stays above 2\% for about six weeks and falls below 1.2\% about four months after the crash (Figure~\ref{fig:apps}c).  

The adaptive GAM for the squared returns smooths the burst over several weeks.  Its volatility on the day of the crash is 3.6\% (2.7--4.6\%), and its peak, 3.8\%, comes ten trading days later.   The cross-validated score of \texttt{freebie} is higher than that of the GAM by 81 (standard error 35), and higher than that of the Gaussian \texttt{freebie} fit by 36 (standard error 18).  Reweighting the $t_5$ fit to the exact likelihood (Section~\ref{sec:augment}) leaves an effective sample fraction of 0.996, so the normal mixture for $\log F(1, 5)$ noise is adequate here.

\section{Discussion}\label{sec:discussion}

Integrating out the coefficients reduces free-knot regression to sampling the knots and the single parameter $g$, and data augmentation keeps this reduction for every likelihood we consider.  Given the latent variables, each update is a Gaussian regression with known weights, so one sampler serves Gaussian, count, binary, survival, volatility, and spectral data.  Each knot is slice sampled on the interval between its neighbours, the exact support of its full conditional, so there is no step size to tune, and the residual-weighted births and block moves propose new knots where the current fit is poor.  On Gaussian data this gave the largest effective sample size per second of the methods we compared, at a cost of seconds per fit (Section~\ref{sec:sim-gauss}).

The simulations show where free knots are worth having.  When the curve has a jump, a narrow peak, or a burst on the scale of the linear predictor, the \texttt{freebie} bands contain the whole curve far more often than those of penalised splines with one smoothing parameter, whose bands are too narrow at the feature and too wide elsewhere.  When the curve is smooth, a penalised spline is somewhat more accurate, with narrower bands, so free knots complement such smoothers rather than replace them.  The comparison with BARS and \texttt{gambms} is the closest test of the marginal likelihood, although the methods also differ in their priors on $g$ and their proposals.  Both sample free knots but approximate the marginal likelihood of each knot configuration for non-Gaussian data, by BIC and by Laplace's method, and both settled on too few knots and under-covered where each observation carries little information (BARS on low counts, \texttt{gambms} on rare binary events).  Exact augmentation removes this source of error.  The approximations that remain (the normal mixtures for log-scale noise, the Whittle likelihood, and the piecewise-constant hazard) concern a known one-dimensional density or the data model itself, and the first can be checked by importance reweighting (Appendix~\ref{app:is}).

The bands are close to nominal in most settings, and where they are not, the cause is the cost of a knot.  Under a single $g$ the Occam cost $\tfrac12\log(1+g)$ per coefficient rises with the signal, so strong large-scale structure makes small features expensive (Section~\ref{sec:penalty}), as for DGK~2 at the largest sample size (Section~\ref{sec:sim-gauss}).  The fractional penalty lowers this cost and improves coverage where $g$ is large, but $\zeta = 0.3$ was chosen by simulation, and the logarithmic cost cannot be removed altogether, because it also offsets what a knot gains by choosing its own position.  Separate values of $g$ for groups of coefficients, or a cost that depends on where a knot is placed, might deal with the conditional Lindley paradox more directly.  How to do so and keep the marginal likelihood in closed form is open.  More generally, there is no theory of the frequentist coverage of free-knot credible bands to compare with that for spline priors with a fixed basis \citep{yoo2016,rousseau2020}, and our evidence for it is empirical.

For gravitational-wave detector noise, one free-knot spline on the log PSD represents both the broadband noise and the narrow lines, with no separate model for each line.  Its bands cover the broadband noise, it whitens held-out LIGO data to within sampling error away from the fitted lines, and on single segments its bands are better calibrated than those of BayesLine at a fraction of the run time, although BayesLine, which models each line explicitly, is more accurate.  The lines remain the hardest part.  A line is coherent across segments, so a Welch average is far more precise there than the Gamma$(K, K)$ likelihood assumes, and a line narrower than one frequency cell can only be followed by a few closely spaced knots.  A Lorentzian or sinusoidal component for the strongest lines alongside the spline, or a likelihood that treats coherent lines separately, could address both.  Computation is the other limit.  Births and deaths rebuild the banded design in full, so the cost per sweep grows with both the number of ordinates and the number of knots, and a single periodogram of 64\,s, with tens of thousands of ordinates and hundreds of knots, was beyond the sampler in the time we allowed (Section~\ref{sec:gw-real}).  Updating only the columns that a birth or death changes, as is already done for the move of a single knot, would reduce this cost.

We have considered a single covariate.  For several covariates the natural extension is an additive model with a free-knot spline in each, as in \texttt{gambms} \citep{kang2023} and other knot-selection methods for additive models \citep{jeong2022}.  Under a $g$-prior on the joint design the coefficients still integrate out in closed form, so the target is again a distribution over the knots of every component and $g$, and each knot can be slice sampled between its neighbours as here.  The augmentations act on the likelihood, not on the form of the linear predictor, so they carry over unchanged.  Two things do change however.  Columns for different covariates overlap in every observation, so $X^\top X$ is no longer banded and the local updates of Section~\ref{sec:banded} would give way to low-rank updates of a dense Cholesky factor.  A single $g$ shared by all components would also extend the conditional Lindley paradox across them, so that a strong effect of one covariate raises the cost of knots in every other.  A separate $g$ for each component keeps the marginal likelihood in closed form, although no longer as a function of a single ESS.  Interactions need knots in more than one dimension, for example through tensor products of free-knot bases, which is a larger step.  The same construction gives a free-knot baseline hazard with proportional covariate effects, since a piecewise-exponential model with covariates is still a Poisson model with an offset, the covariates entering the design as linear terms, and time-varying effects could be modelled by free-knot splines in time multiplied by a covariate.  Other likelihoods with a P\'{o}lya--Gamma representation, such as multinomial responses \citep{polson2013}, could be added in the same way.

\section*{Declarations}

\bmhead{Funding} Marsden Fund grant MFP-UOA2523, administered by the Royal Society Te Ap\={a}rangi.
\bmhead{Competing interests} The author has no competing interests to declare.
\bmhead{Data availability} LIGO Livingston O4a strain data are available from GWOSC \citep{gwosc} (GPS 1378864021--1378864213).  The coal-mining, Rotterdam, and S\&P~500 data are publicly available \citep{jarrett1979,royston2013,verbeek2004}. 
\bmhead{Code availability} The R package \texttt{freebie} is available at \url{https://github.com/mcthedwards/freebie}.
\bmhead{Use of generative AI}
The methods and ideas are the author's own.  Claude (Anthropic) was used to help write and
optimise code, run analyses, draft and edit parts of the text, and check references.  The
author reviewed all output and takes full responsibility for the content.

\begin{appendices}

\section{The fractional penalty as a fractional Bayes factor}\label{app:fbf}

Consider the known-variance model \eqref{eq:mlknown}.  Raising the likelihood to a power $\phi$ turns the error variance into $1/\phi$, so relative to it the $g$-prior has scale $g\phi$.  The fractional Bayes factor \citep{ohagan1995} of a model with $p$ coefficients against the null model is then
\begin{align*}
\log B_\phi = -\tfrac p2\big\{\log(1+g) - \log(1+g\phi)\big\} \\+ \tfrac12\Big(u - \frac{\phi^2 g}{1+g\phi}\Big)\ESS .
\end{align*}

With $\phi = \{(1+g)^{\zeta} - 1\}/g$, so that $1 + g\phi = (1+g)^{\zeta}$, the first term equals $-\tfrac12(1-\zeta)\,p\log(1+g)$ exactly, the cost of the fractional penalty of Section~\ref{sec:penalty}.  The fit term differs from that of the fractional penalty, $\tfrac u2\ESS$, by $\tfrac12\phi\,\{g\phi/(1+g\phi)\}\ESS \le \tfrac12\phi\,\ESS$, which is small when $\phi$ is.  For large $g$, $\phi \approx (1+g)^{-(1-\zeta)}$.

\section{Importance reweighting}\label{app:is}

For the normal-mixture likelihoods the sampler targets the posterior under the mixture density $q$ of the noise, $q(\varepsilon) = \sum_c \pi_c \mathrm{N}(\varepsilon; m_c, v_c)$, in place of its exact density $p$ (the density of $\log G$ with $G \sim \mathrm{Gamma}(K, K)$ for spectra, of $\log F(1, \nu)$ or $\log\chi^2_1$ for volatility).  With the labels summed out, a draw $d$ with curve $f_d$ receives the weight
\begin{equation}\label{eq:isw}
\log w_d = \sum_{i=1}^n \bigl\{\log p\bigl(\tilde y_i - f_d(x_i)\bigr) - \log q\bigl(\tilde y_i - f_d(x_i)\bigr)\bigr\},
\end{equation}
and posterior means and quantiles are replaced by their $w$-weighted versions.  The weights change the likelihood only.  The dependence of the prior on the labels is treated at the end of this appendix.  We report the effective sample fraction $(\sum_d w_d)^2/(D\sum_d w_d^2)$ of the $D$ draws.

Table~\ref{tab:is} summarises the reweighting in each study.  For spectra, where the noise model is correct by construction, at least 92\% of the draws remain effective and no summary moves by more than its Monte Carlo error.  In the 400 AR spectra of Section~\ref{sec:sim-glm}, coverages change by at most 0.001 and RMSE, band width, and interval score by at most 0.005, and in the simulated detector noise of Section~\ref{sec:gw-sim} the mean coverage of the 50\% and 95\% bands changes by at most 0.002.  The same holds for volatility when the fitted noise model matches the returns.  Over three settings with 100 series each, the median effective fraction is 0.989--0.999 and no summary changes by more than 0.002.  A Gaussian fit to $t_5$ returns is the exception.  Its median effective fraction is 0.025, and reweighting moves the simultaneous coverage from 0.90 to 0.54 and the 95\% coverage from 0.84 to 0.69.  The S\&P 500 returns of Section~\ref{sec:real} behave in the same way.  The Gaussian fit has an effective fraction of 0.256, and five days with large returns in calm periods account for 99\% of the variance of the log weights, one of them (a fall of 4.8\%) for two-thirds.  Leaving that day out of the weights raises the fraction to 0.703.  The $t_5$ fit, which leave-one-out cross-validation prefers (Section~\ref{sec:real}), has 0.996.  A low fraction thus signals a wrong noise model rather than an inadequate mixture.  The converse, however, does not hold.  A $t_5$ model fitted to Gaussian returns keeps a median fraction of 0.999, yet its 95\% coverage is 0.51--0.59 before and after reweighting.  Reweighting checks the mixture against the exact density of the assumed noise, not the assumed noise against the data.  For that, a comparison such as leave-one-out cross-validation is needed.

\begin{table*}[ht]\centering\footnotesize\setlength{\tabcolsep}{3pt}
\caption{Importance reweighting to the exact likelihood.  Effective sample fraction (means over datasets for the AR spectra and detector noise, medians for volatility) and the largest change in a reported summary.}\label{tab:is}
\begin{tabular}{llll}
\toprule
Study & Noise & Effective fraction & Largest change \\
\midrule
AR spectra, $K = 1$ (4 settings, 400 series) & $\log\mathrm{Exp}(1)$ & 0.995--0.999 & 0.001 (coverage), 0.005 (width) \\
Detector noise, $K = 16$ (100 records) & $\log\mathrm{Gamma}(16, 16)$ & 0.938 & 0.002 (coverage) \\
Detector noise, $K = 4$ (100 records) & $\log\mathrm{Gamma}(4, 4)$ & 0.9995 & 0.001 (coverage) \\
O4a data, $K = 16$ & $\log\mathrm{Gamma}(16, 16)$ & 0.92 & 0.005 decades (median) \\
O4a data, $K = 4$ & $\log\mathrm{Gamma}(4, 4)$ & 0.999 & 0.002 decades (median) \\
Volatility, matching noise model (3 settings, 300 series) & $\log\chi^2_1$, $\log F(1, 5)$ & 0.989--0.999 & 0.002 (interval score) \\
Volatility, Gaussian fit to $t_5$ returns (100 series) & $\log\chi^2_1$ & 0.025 & 0.36 (simultaneous coverage) \\
Volatility, $t_5$ fit to Gaussian returns (200 series) & $\log F(1, 5)$ & 0.999 & 0.018 (interval score) \\
S\&P 500, $t_5$ fit & $\log F(1, 5)$ & 0.996 & 0.009 log sd (median) \\
S\&P 500, Gaussian fit & $\log\chi^2_1$ & 0.256 & 0.45 log sd (median) \\
\bottomrule
\end{tabular}
\end{table*}

Table~\ref{tab:mixtails} compares each mixture with the exact log density of its noise.  The mixture for $\log\mathrm{Exp}(1)$ is within 0.02 of the exact log density between tail probabilities $10^{-6}$ and $1 - 10^{-6}$.  The mixtures for $\log\chi^2_1$ and $\log F(1, 5)$ are within 0.03 between $10^{-3}$ and $1 - 10^{-3}$ and depart from it further out.  The right tail explains the volatility results.  There the exact $\log\chi^2_1$ density falls like $\exp(-e^{\varepsilon}/2)$, faster than any normal component, so the mixture is far heavier (by 58 nats at $\varepsilon = 5$, where the exact upper tail probability is $4 \times 10^{-34}$).  Under the mixture, a Gaussian fit is therefore much less sensitive to a single large return than the exact Gaussian model, and the weights expose the difference.

\begin{table}[ht]\centering\footnotesize\setlength{\tabcolsep}{5pt}
\caption{Exact minus mixture log density of the log noise, at points with exact lower or upper tail probability $P$.  Columns: spectra with $K = 1$, Gaussian returns, $t_5$ returns.}\label{tab:mixtails}
\begin{tabular}{llrrr}
\toprule
Tail & $P$ & $\log\mathrm{Exp}(1)$ & $\log\chi^2_1$ & $\log F(1, 5)$ \\
\midrule
Lower & $10^{-9}$ & $+6.24$ & $+20.87$ & $+16.96$ \\
      & $10^{-6}$ & $+0.01$ & $+3.78$  & $+3.02$ \\
      & $10^{-3}$ & $+0.01$ & $+0.03$  & $+0.02$ \\[2pt]
Upper & $10^{-3}$ & $+0.01$ & $+0.03$  & $-0.01$ \\
      & $10^{-6}$ & $+0.02$ & $-1.29$  & $-0.85$ \\
      & $10^{-9}$ & $-0.02$ & $-5.89$  & $-4.08$ \\
\bottomrule
\end{tabular}
\end{table}

The prior $\beta \sim \mathrm{N}\{0, g(X^\top W_s X)^{-1}\}$ of Section~\ref{sec:gprior} depends on the labels through the latent weights.  The weight $1/v_s$ of an observation is the information about $f(x_i)$ that the observation would carry if its label were known as well, the complete-data information, and so on average it exceeds the Fisher information of the observation alone by a factor $\varrho \geq 1$ (Table~\ref{tab:info}).  For the normal mixtures $\varrho$ lies between 2.0 and 4.9 and is the same for every observation, so that $X^\top W_s X \approx \varrho\,X^\top W_F X$, with $W_F$ the Fisher information, and the prior is close to a $g$-prior with Fisher-information weights and scale $g/\varrho$ in place of $g$.  For P\'olya--Gamma variables $\varrho$ depends on the log-odds, rising from 1 at even odds to 5.9 at $-3.8$, so the latent weights also give relatively more weight to observations with fitted probabilities near 0 or 1.

\begin{table}[ht]\centering\footnotesize\setlength{\tabcolsep}{3pt}
\caption{Average latent weight $\mathrm{E}(1/v_s)$, Fisher information (FI) of the location of the noise, and their ratio $\varrho$.  For P\'olya--Gamma variables, $\mathrm{E}(\omega \mid \psi) = \tanh(\psi/2)/(2\psi)$ and the Fisher information is $p(1-p)$ with $p = \mathrm{logit}^{-1}(\psi)$.}\label{tab:info}
\begin{tabular}{lrrr}
\toprule
Latent variable & $\mathrm{E}(1/v_s)$ & FI & $\varrho$ \\
\midrule
$\log\mathrm{Exp}(1)$ ($K = 1$) & 4.85 & 1 & 4.85 \\
$\log\mathrm{Gamma}(16, 16)$ ($K = 16$) & 31.4 & 16 & 1.96 \\
$\log\chi^2_1$ (Gaussian returns) & 1.94 & 0.5 & 3.87 \\
$\log F(1, 5)$ ($t_5$ returns) & 0.789 & 0.3125 & 2.52 \\
P\'olya--Gamma, $\psi = 0$ & 0.250 & 0.250 & 1.00 \\
P\'olya--Gamma, $\psi = -2$ & 0.190 & 0.105 & 1.81 \\
P\'olya--Gamma, $\psi = -3.8$ & 0.126 & 0.021 & 5.88 \\
\bottomrule
\end{tabular}
\end{table}

To check how much this dependence matters, we reweighted the draws to the posterior under a $g$-prior with fixed weights, which does not depend on the labels.  Each draw is weighted by the fixed-weight prior density of $\beta$ divided by the latent-weight prior density that the sampler used.  We did this in six cases, 20 datasets each: binary data with a smooth truth and with rare events ($n = 1000$), Poisson counts with a jump, volatility with Gaussian and $t_5$ returns, and the AR(4) spectrum with $n = 1024$.  We tried three choices of fixed weights.  The figures below are medians over datasets.
\begin{enumerate}
\item \emph{The latent weights averaged over the second half of the burn-in.}  The effective sample fraction is 0.73--0.99 and the Pareto $\hat k$ of the weights \citep{vehtari2024} is 0.19--0.33.  The mean number of B-splines changes by at most 0.5, the RMSE by at most 0.001, and the 95\% coverage by at most 0.002, and the simultaneous coverage does not change.
\item \emph{The Fisher information of the null model, a constant curve.}  Let $\bar\varrho$ be the average latent weight divided by this information.  In five of the six cases $\bar\varrho$ is 2.5--4.9, so the fixed-weight prior is about $\bar\varrho$ times wider than the latent-weight one, and the normalising constants of the two differ by about $\bar\varrho^{p/2}$.  The log weights then depend on the number of coefficients $p$, which explains up to 37\% of their variance, and the effective fraction is 0.003--0.036, with $\hat k$ 0.78--1.11, so the reweighted estimates are not reliable.  For the smooth binary truth, whose fitted probabilities vary widely, the latent weights fall below the information $\bar p(1-\bar p)$ at the pooled proportion, $\bar\varrho = 0.86$, and the fraction is 0.87.
\item \emph{The same Fisher-information prior, with the difference in scale allowed for.}  Since the fixed-weight prior with scale $g$ is close to the latent-weight prior with scale $\bar\varrho g$, the draws of $g$ alone are reweighted, by $\pi(g/\bar\varrho)/\{\bar\varrho\,\pi(g)\}$ under the hyper-$g$ prior $\pi$.  The fraction is 0.88--1.00, the RMSE does not change, and the 95\% coverage changes by at most 0.009.  (This was not done for the spectrum, whose penalty floor makes the prior on $g$ depend on the number of knots.)
\end{enumerate}
The dependence of the prior on the labels thus amounts to a change in the scale of $g$, which the hyper-$g$ prior absorbs.

\section{Accuracy of the auxiliary mixtures for counts}\label{app:aux}
For a count $y$ the sampler needs a normal mixture for the density of $-\log\mathrm{Gamma}(a,1)$ with $a = 1$ (waiting times) and $a = y$. Our first mixtures were fitted by EM to simulated draws, with 8, 5, or 3 components, and a single normal for $a > 200$. They were accurate in bulk (total variation distance about 0.002) but wrong by factors of up to 140 beyond the $10^{-4}$ quantile, the failure described by \citet{gardini2026}. In a test at fixed knots with exposure offsets, this narrowed posterior bands by up to 11\% at some points and moved an interval limit by 0.44 posterior standard deviations relative to an exact sampler.

The mixtures now used minimise the squared error in log density on a grid between the $10^{-9}$ and $1 - 10^{-9}$ quantiles, weighted by $1 + 50\,p(\varepsilon)/\max p$, starting from the EM fit with three extra components in the heavy tail and one in the light tail (12, 9, or 7 components for $a \le 10$, $a \le 200$ and $a > 200$). The waiting-time mixture ($a = 1$) is the 13-component mixture used for spectra with $K = 1$, with its means negated.  It is accurate to the $10^{-6}$ quantile of its heavy tail but not to the $10^{-9}$ quantile (Table~\ref{tab:mixtails}).  Table~\ref{tab:aux} gives the accuracy of the others and the comparison with an exact sampler: an independence Metropolis sampler for the same Poisson posterior, with a multivariate-$t$ proposal at the mode, at fixed knots and $g = 100$, with 36{,}000 draws each.

\begin{table*}[ht]\centering\footnotesize\setlength{\tabcolsep}{4pt}
\caption{Top: worst absolute error in log density of the refitted mixtures (earlier mixtures in parentheses), in the central $1 - 2\times10^{-4}$ mass and in the tails between the $10^{-4}$ and $10^{-6}$ quantiles.  Bottom: auxiliary-mixture sampler against an exact sampler.  Differences are in units of the exact posterior standard deviation and are at the level of Monte Carlo error.}\label{tab:aux}
\begin{tabular}{lrrrr}\toprule
$a$ & Components & Total variation & Error, centre & Error, tails\\\midrule
2 & 12 (8) & 0.0007 (0.0021) & 0.011 (0.45) & 0.016 (4.95)\\
5 & 12 (8) & 0.0001 (0.0023) & 0.002 (0.25) & 0.003 (2.79)\\
20 & 9 (5) & 0.0008 (0.0016) & 0.015 (0.12) & 0.020 (1.03)\\
100 & 9 (5) & 0.0001 (0.0016) & 0.004 (0.07) & 0.006 (0.72)\\
201 & 7 (1) & 0.0007 (0.0089) & 0.014 (0.50) & 0.012 (1.19)\\
2000 & 7 (1) & 0.0002 (0.0028) & 0.004 (0.15) & 0.009 (0.36)\\\midrule
Case (mean count) & & Max.\ shift in mean & Ratio of sd (range) & Max.\ shift in 95\% limits\\\midrule
Low (0.8; 46\% zeros) & & 0.03 & 0.998 (0.97--1.02) & 0.09\\
Moderate (7.7) & & 0.04 & 0.999 (0.98--1.02) & 0.08\\
High (78) & & 0.03 & 1.003 (0.99--1.01) & 0.07\\
Very high (609) & & 0.03 & 1.003 (0.99--1.02) & 0.06\\
Hazard-like, with offsets (3.9) & & 0.03 & 0.999 (0.99--1.01) & 0.06\\\bottomrule
\end{tabular}
\end{table*}

With the refitted mixtures the log-density error at the latent values visited by the sampler never exceeded 0.022 in any case, so the Metropolis correction of \citet{gardini2026} was not needed. Fitting a mixture takes 4--100 seconds for each distinct count value and is cached.

\section{Non-Gaussian study: all methods}\label{app:ng}

Tables~\ref{tab:ng-counts}--\ref{tab:ng-spec} give the full results of the non-Gaussian study of Section~\ref{sec:sim-glm}, for every method and setting.  Table~\ref{tab:ng-summary} shows only \texttt{freebie} and the best of the other methods.  The settings are those of Table~\ref{tab:ng-settings}, and the methods and measures are those of Section~\ref{sec:sim-protocol} (the RMSE of the posterior mean (the REML fit for GAM), the average pointwise coverage and the mean width of the 95\% band, its mean interval score, and the simultaneous coverage, the share of datasets in which the simultaneous 95\% band contains the whole curve).  All are on the scale of $f$ given in each caption and are means over the 100 datasets of each setting, so that the Monte Carlo standard error is about 0.005--0.015 for a pointwise coverage and up to 0.05 for a simultaneous one.  Time is the mean run time of one fit in seconds, on one core.  GAM is \texttt{mgcv} with REML, and cr and ad are its cubic regression and adaptive bases.

Rows in italics are variants of \texttt{freebie}, discussed at the end of Section~\ref{sec:sim-glm}, which include a Gaussian fit to the Anscombe-transformed counts $2\sqrt{y + 3/8}$, a probit fit to binary data without the knot rule, and, for volatility, the fits with Gaussian and with $t_5$ returns between which \texttt{freebie} chooses by leave-one-out cross-validation.  In bold are the lowest RMSE and interval score and the pointwise and simultaneous coverage closest to 0.95, among the methods other than these variants.

\begin{table*}[ht]\centering\footnotesize\setlength{\tabcolsep}{3pt}
\caption{Counts. \texttt{freebie} is the Poisson fit and \texttt{freebie} (NB) the negative binomial fit.  For the overdispersed counts the GAM and Stan comparators are shown with both likelihoods. BARS runs only on the equally spaced design.}
\label{tab:ng-counts}
\begin{tabular}{llrrrrrr}
\toprule
Setting & Method & RMSE & Coverage & Width & Interval score & Simultaneous & Time (s) \\
\midrule
Low counts & \texttt{freebie} & 0.216 & \textbf{0.957} & 0.922 & 1.059 & \textbf{0.99} & 6.2 \\
 & \texttt{freebie} (NB) & 0.211 & 0.963 & 0.922 & 1.039 & \textbf{0.99} & 36 \\
 & GAM (cr) & 0.202 & 0.907 & 0.734 & 1.074 & 0.65 & 0.3 \\
 & GAM (ad) & \textbf{0.181} & 0.917 & 0.629 & \textbf{0.853} & 0.81 & 0.4 \\
 & Stan & 0.205 & 0.940 & 0.803 & 0.987 & \textbf{0.91} & 6.4 \\
 & \texttt{gambms} & 0.218 & 0.922 & 0.808 & 1.100 & 0.89 & 319 \\
 & \emph{\texttt{freebie}, $2\sqrt{y + 3/8}$} & 0.267 & 0.758 & 0.697 & 1.630 & 0.94 & 1.3 \\
\addlinespace
Low counts, $n = 1000$ & \texttt{freebie} & 0.094 & \textbf{0.947} & 0.382 & 0.454 & 0.99 & 25 \\
 & \texttt{freebie} (NB) & 0.094 & 0.955 & 0.391 & 0.450 & 0.97 & 244 \\
 & GAM (cr) & 0.103 & 0.946 & 0.415 & 0.502 & 0.92 & 1.5 \\
 & GAM (ad) & \textbf{0.082} & 0.941 & 0.316 & \textbf{0.401} & 0.92 & 5.7 \\
 & Stan & 0.105 & 0.954 & 0.434 & 0.503 & \textbf{0.95} & 47 \\
 & \texttt{gambms} & 0.101 & 0.926 & 0.377 & 0.503 & 0.92 & 879 \\
 & \emph{\texttt{freebie}, $2\sqrt{y + 3/8}$} & 0.219 & 0.375 & 0.294 & 3.225 & 0.03 & 7.0 \\
\addlinespace
Low counts, grid & \texttt{freebie} & 0.213 & \textbf{0.956} & 0.924 & 1.061 & 0.99 & 6.1 \\
 & \texttt{freebie} (NB) & 0.207 & 0.962 & 0.918 & 1.044 & \textbf{0.97} & 36 \\
 & GAM (cr) & 0.200 & 0.904 & 0.739 & 1.073 & 0.68 & 0.3 \\
 & GAM (ad) & \textbf{0.177} & 0.917 & 0.631 & \textbf{0.880} & 0.85 & 0.5 \\
 & Stan & 0.203 & 0.941 & 0.807 & 0.981 & 0.90 & 6.1 \\
 & \texttt{gambms} & 0.231 & 0.930 & 0.814 & 1.149 & 0.90 & 296 \\
 & BARS & 0.223 & 0.910 & 0.762 & 1.086 & 0.84 & 1.2 \\
 & \emph{\texttt{freebie}, $2\sqrt{y + 3/8}$} & 0.272 & 0.760 & 0.699 & 1.614 & 0.93 & 1.3 \\
\addlinespace
Jump & \texttt{freebie} & \textbf{0.140} & \textbf{0.910} & 0.461 & \textbf{0.801} & \textbf{0.56} & 6.1 \\
 & \texttt{freebie} (NB) & 0.143 & 0.907 & 0.463 & 0.849 & 0.27 & 53 \\
 & GAM (cr) & 0.153 & 0.784 & 0.331 & 1.377 & 0.00 & 0.3 \\
 & GAM (ad) & 0.150 & 0.775 & 0.319 & 1.361 & 0.00 & 0.5 \\
 & Stan & 0.145 & 0.864 & 0.385 & 1.018 & 0.00 & 8.0 \\
 & \texttt{gambms} & 0.151 & 0.848 & 0.409 & 1.071 & 0.28 & 271 \\
 & \emph{\texttt{freebie}, $2\sqrt{y + 3/8}$} & 0.144 & 0.903 & 0.453 & 0.826 & 0.49 & 1.6 \\
\addlinespace
Moderate counts & \texttt{freebie} & 0.098 & 0.883 & 0.261 & 0.567 & \textbf{0.52} & 5.9 \\
 & \texttt{freebie} (NB) & 0.100 & 0.894 & 0.277 & 0.590 & 0.44 & 75 \\
 & GAM (cr) & 0.094 & 0.882 & 0.260 & 0.563 & 0.17 & 0.2 \\
 & GAM (ad) & 0.093 & 0.884 & 0.260 & 0.554 & 0.31 & 0.3 \\
 & Stan & \textbf{0.092} & \textbf{0.908} & 0.275 & \textbf{0.497} & 0.41 & 9.9 \\
 & \texttt{gambms} & 0.103 & 0.779 & 0.216 & 0.821 & 0.32 & 232 \\
 & \emph{\texttt{freebie}, $2\sqrt{y + 3/8}$} & 0.100 & 0.880 & 0.268 & 0.557 & 0.54 & 1.5 \\
\addlinespace
Overdispersed & \texttt{freebie} & 0.432 & 0.723 & 0.849 & 2.870 & 0.42 & 12 \\
 & \texttt{freebie} (NB) & 0.180 & 0.915 & 0.642 & 0.893 & 0.87 & 12 \\
 & GAM (ad) & 0.228 & 0.663 & 0.433 & 2.076 & 0.05 & 0.3 \\
 & GAM (ad, NB) & 0.186 & 0.844 & 0.544 & 1.101 & 0.44 & 0.5 \\
 & Stan & 0.212 & 0.724 & 0.470 & 1.693 & 0.18 & 9.5 \\
 & Stan (NB) & \textbf{0.173} & \textbf{0.926} & 0.626 & \textbf{0.829} & \textbf{0.89} & 9.8 \\
 & \emph{\texttt{freebie}, $2\sqrt{y + 3/8}$} & 0.207 & 0.841 & 0.678 & 1.191 & 0.97 & 1.5 \\
\bottomrule
\end{tabular}

\end{table*}

\begin{table*}[ht]\centering\footnotesize\setlength{\tabcolsep}{3pt}
\caption{Binary data, on the probability scale.}
\label{tab:ng-binary}
\begin{tabular}{llrrrrrr}
\toprule
Setting & Method & RMSE & Coverage & Width & Interval score & Simultaneous & Time (s) \\
\midrule
Smooth & \texttt{freebie} & 0.057 & \textbf{0.963} & 0.226 & 0.259 & \textbf{0.96} & 4.9 \\
 & GAM (cr) & 0.055 & 0.966 & 0.222 & 0.249 & \textbf{0.96} & 0.5 \\
 & GAM (ad) & 0.060 & 0.936 & 0.213 & 0.286 & 0.85 & 0.8 \\
 & Stan & 0.058 & 0.968 & 0.236 & 0.269 & \textbf{0.96} & 7.1 \\
 & \texttt{gambms} & \textbf{0.051} & 0.934 & 0.181 & \textbf{0.222} & 0.89 & 207 \\
 & \emph{\texttt{freebie}, probit, no rule} & 0.056 & 0.968 & 0.228 & 0.255 & 0.99 & 2.0 \\
\addlinespace
Skewed design & \texttt{freebie} & 0.060 & 0.937 & 0.236 & 0.297 & 0.86 & 6.8 \\
 & GAM (cr) & \textbf{0.058} & 0.928 & 0.219 & 0.284 & \textbf{0.92} & 0.7 \\
 & GAM (ad) & 0.060 & 0.891 & 0.203 & 0.333 & 0.70 & 2.1 \\
 & Stan & 0.059 & \textbf{0.952} & 0.233 & \textbf{0.282} & 0.89 & 11 \\
 & \texttt{gambms} & 0.080 & 0.904 & 0.346 & 0.447 & 0.78 & 962 \\
 & \emph{\texttt{freebie}, probit, no rule} & 0.065 & 0.942 & 0.250 & 0.298 & 0.95 & 3.5 \\
\addlinespace
Skewed design, $n = 1000$ & \texttt{freebie} & \textbf{0.038} & \textbf{0.953} & 0.152 & 0.179 & \textbf{0.95} & 17 \\
 & GAM (cr) & 0.039 & 0.959 & 0.156 & \textbf{0.177} & 0.97 & 5.4 \\
 & GAM (ad) & 0.039 & 0.945 & 0.147 & 0.184 & 0.89 & 21 \\
 & Stan & 0.040 & 0.970 & 0.164 & 0.183 & 0.96 & 50 \\
 & \texttt{gambms} & 0.049 & 0.925 & 0.210 & 0.262 & 0.91 & 1224 \\
 & \emph{\texttt{freebie}, probit, no rule} & 0.042 & 0.953 & 0.157 & 0.186 & 0.97 & 9.7 \\
\addlinespace
Rare events & \texttt{freebie} & 0.023 & \textbf{0.949} & 0.078 & 0.116 & \textbf{0.92} & 7.3 \\
 & GAM (cr) & 0.025 & 0.867 & 0.086 & 0.165 & 0.68 & 0.6 \\
 & GAM (ad) & 0.028 & 0.862 & 0.099 & 0.177 & 0.71 & 1.6 \\
 & Stan & \textbf{0.022} & 0.931 & 0.077 & \textbf{0.103} & \textbf{0.92} & 11 \\
 & \texttt{gambms} & 0.036 & 0.843 & 0.103 & 0.222 & 0.46 & 253 \\
 & \emph{\texttt{freebie}, probit, no rule} & 0.024 & 0.896 & 0.077 & 0.115 & 0.81 & 2.6 \\
\addlinespace
Rare events, $n = 1000$ & \texttt{freebie} & 0.019 & \textbf{0.949} & 0.064 & 0.090 & \textbf{0.94} & 19 \\
 & GAM (cr) & 0.019 & 0.865 & 0.053 & 0.109 & 0.72 & 5.9 \\
 & GAM (ad) & 0.019 & 0.847 & 0.051 & 0.104 & 0.72 & 17 \\
 & Stan & \textbf{0.017} & 0.936 & 0.055 & \textbf{0.076} & 0.87 & 37 \\
 & \texttt{gambms} & 0.026 & 0.772 & 0.053 & 0.189 & 0.44 & 592 \\
 & \emph{\texttt{freebie}, probit, no rule} & 0.020 & 0.854 & 0.053 & 0.111 & 0.66 & 7.8 \\
\bottomrule
\end{tabular}

\end{table*}

\begin{table*}[ht]\centering\footnotesize\setlength{\tabcolsep}{3pt}
\caption{Survival, on the log-hazard scale.  HARE gives no band.  The released \texttt{gambms} counts the offset twice and accepts almost no interior knots, and ``offset corrected'' is the same code with that line corrected (see text).  Its authors did not design or test \texttt{gambms} for survival data or offsets. With 1000 subjects the released version's means are over the 94 datasets in which it ran, and the corrected version is not reported because it stopped in 97 of 100.}
\label{tab:ng-surv}
\begin{tabular}{llrrrrrr}
\toprule
Setting & Method & RMSE & Coverage & Width & Interval score & Simultaneous & Time (s) \\
\midrule
Peak & \texttt{freebie} & 0.221 & \textbf{0.934} & 0.860 & 1.108 & \textbf{0.89} & 4.3 \\
 & GAM (cr) & 0.218 & 0.876 & 0.711 & 1.253 & 0.42 & 0.3 \\
 & GAM (ad) & 0.230 & 0.803 & 0.601 & 1.615 & 0.19 & 0.4 \\
 & Stan & \textbf{0.216} & 0.924 & 0.806 & \textbf{1.106} & 0.75 & 7.5 \\
 & \texttt{gambms} & 0.445 & 0.369 & 0.439 & 8.480 & 0.00 & 173 \\
 & \texttt{gambms}, offset corrected & 0.242 & 0.896 & 0.829 & 1.357 & 0.68 & 348 \\
 & HARE & 0.286 & -- & -- & -- & -- & 0.0 \\
\addlinespace
Peak, 1000 subjects & \texttt{freebie} & 0.164 & \textbf{0.931} & 0.626 & \textbf{0.798} & \textbf{0.88} & 4.5 \\
 & GAM (cr) & 0.162 & 0.884 & 0.522 & 0.941 & 0.39 & 0.3 \\
 & GAM (ad) & \textbf{0.159} & 0.858 & 0.454 & 0.992 & 0.46 & 0.4 \\
 & Stan & 0.160 & 0.915 & 0.565 & 0.829 & 0.66 & 8.7 \\
 & \texttt{gambms} & 0.450 & 0.221 & 0.267 & 10.749 & 0.00 & 169 \\
 & \texttt{gambms}, offset corrected & -- & -- & -- & -- & -- & -- \\
 & HARE & 0.223 & -- & -- & -- & -- & 0.1 \\
\addlinespace
Heavy censoring & \texttt{freebie} & \textbf{0.245} & \textbf{0.948} & 0.969 & \textbf{1.190} & \textbf{0.94} & 3.5 \\
 & GAM (cr) & 0.259 & 0.928 & 0.842 & 1.222 & 0.80 & 0.3 \\
 & GAM (ad) & 0.283 & 0.870 & 0.800 & 1.491 & 0.57 & 0.4 \\
 & Stan & 0.263 & 0.953 & 0.996 & 1.273 & \textbf{0.94} & 8.1 \\
 & \texttt{gambms} & 0.629 & 0.274 & 0.612 & 10.437 & 0.02 & 172 \\
 & \texttt{gambms}, offset corrected & 0.264 & 0.915 & 0.867 & 1.266 & 0.77 & 371 \\
 & HARE & 0.363 & -- & -- & -- & -- & 0.0 \\
\addlinespace
Smooth hazard & \texttt{freebie} & 0.164 & 0.959 & 0.735 & 0.804 & 0.99 & 3.8 \\
 & GAM (cr) & 0.155 & \textbf{0.953} & 0.667 & 0.754 & \textbf{0.96} & 0.3 \\
 & GAM (ad) & \textbf{0.140} & 0.943 & 0.568 & \textbf{0.678} & \textbf{0.96} & 0.4 \\
 & Stan & 0.164 & 0.973 & 0.743 & 0.797 & 0.99 & 7.6 \\
 & \texttt{gambms} & 0.472 & 0.275 & 0.429 & 9.555 & 0.04 & 170 \\
 & \texttt{gambms}, offset corrected & 0.162 & 0.896 & 0.579 & 0.851 & 0.79 & 315 \\
 & HARE & 0.205 & -- & -- & -- & -- & 0.0 \\
\bottomrule
\end{tabular}

\end{table*}

\begin{table*}[ht]\centering\footnotesize\setlength{\tabcolsep}{3pt}
\caption{Volatility, on the scale of the log variance of the returns. \texttt{freebie} is the leave-one-out choice between Gaussian and $t_5$ returns.  Its time includes both fits.}
\label{tab:ng-vol}
\begin{tabular}{llrrrrrr}
\toprule
Setting & Method & RMSE & Coverage & Width & Interval score & Simultaneous & Time (s) \\
\midrule
Burst, Gaussian returns & \texttt{freebie} & \textbf{0.133} & \textbf{0.950} & 0.464 & \textbf{0.599} & \textbf{0.89} & 37 \\
 & GAM (ad) & 0.168 & 0.896 & 0.400 & 1.126 & 0.00 & 149 \\
 & Stan (Gaussian) & 0.177 & 0.904 & 0.432 & 1.226 & 0.00 & 254 \\
 & Stan ($t$) & 0.179 & 0.902 & 0.432 & 1.239 & 0.00 & 270 \\
 & \emph{\texttt{freebie}, Gaussian} & 0.132 & 0.954 & 0.464 & 0.583 & 0.89 & 17 \\
 & \emph{\texttt{freebie}, $t_5$} & 0.255 & 0.586 & 0.518 & 1.887 & 0.74 & 15 \\
\addlinespace
Burst, $t_5$ returns & \texttt{freebie} & \textbf{0.172} & \textbf{0.934} & 0.563 & \textbf{0.860} & \textbf{0.68} & 36 \\
 & GAM (ad) & 0.233 & 0.903 & 0.674 & 1.330 & 0.00 & 67 \\
 & Stan (Gaussian) & 0.238 & 0.795 & 0.529 & 1.764 & 0.00 & 259 \\
 & Stan ($t$) & 0.199 & 0.896 & 0.507 & 1.305 & 0.00 & 252 \\
 & \emph{\texttt{freebie}, Gaussian} & 0.269 & 0.842 & 0.809 & 1.427 & 0.90 & 19 \\
 & \emph{\texttt{freebie}, $t_5$} & 0.172 & 0.934 & 0.563 & 0.860 & 0.68 & 13 \\
\addlinespace
Smooth, Gaussian returns & \texttt{freebie} & 0.089 & \textbf{0.951} & 0.367 & 0.425 & 1.00 & 40 \\
 & GAM (ad) & 0.078 & 0.966 & 0.331 & \textbf{0.375} & \textbf{0.97} & 148 \\
 & Stan (Gaussian) & \textbf{0.076} & 0.982 & 0.355 & \textbf{0.375} & 1.00 & 302 \\
 & Stan ($t$) & \textbf{0.076} & 0.984 & 0.366 & 0.384 & 1.00 & 305 \\
 & \emph{\texttt{freebie}, Gaussian} & 0.089 & 0.951 & 0.367 & 0.425 & 1.00 & 19 \\
 & \emph{\texttt{freebie}, $t_5$} & 0.222 & 0.513 & 0.430 & 1.826 & 0.83 & 17 \\
\bottomrule
\end{tabular}

\end{table*}

\begin{table*}[ht]\centering\footnotesize\setlength{\tabcolsep}{3pt}
\caption{Spectra, on the log scale.  Time is for one fit on one core.}
\label{tab:ng-spec}
\begin{tabular}{llrrrrrr}
\toprule
Setting & Method & RMSE & Coverage & Width & Interval score & Simultaneous & Time (s) \\
\midrule
AR(1), $n = 256$ & \texttt{freebie} & 0.250 & \textbf{0.944} & 0.977 & 1.156 & \textbf{1.00} & 7.2 \\
 & P-spline prior & 0.555 & 0.920 & 1.548 & 3.325 & 0.22 & 106 \\
 & Bernstein--DP prior & 0.277 & 0.914 & 0.931 & 1.384 & 0.66 & 257 \\
 & GAM (cr) & 0.225 & 0.940 & 0.806 & \textbf{1.076} & 0.84 & 0.3 \\
 & GAM (ad) & \textbf{0.216} & 0.899 & 0.721 & 1.119 & 0.82 & 0.9 \\
\addlinespace
AR(1), $n = 1024$ & \texttt{freebie} & 0.122 & \textbf{0.951} & 0.490 & 0.590 & 0.99 & 20 \\
 & P-spline prior & 0.282 & 0.931 & 0.740 & 1.744 & 0.07 & 154 \\
 & Bernstein--DP prior & 0.140 & 0.935 & 0.509 & 0.712 & 0.70 & 331 \\
 & GAM (cr) & 0.116 & 0.958 & 0.474 & 0.575 & \textbf{0.92} & 0.6 \\
 & GAM (ad) & \textbf{0.106} & 0.943 & 0.405 & \textbf{0.495} & 0.91 & 1.5 \\
\addlinespace
AR(4), $n = 256$ & \texttt{freebie} & \textbf{0.528} & \textbf{0.862} & 1.760 & \textbf{3.379} & \textbf{0.94} & 8.9 \\
 & P-spline prior & 0.540 & 0.787 & 1.322 & 4.397 & 0.04 & 104 \\
 & Bernstein--DP prior & 0.808 & 0.633 & 1.424 & 9.491 & 0.00 & 471 \\
 & GAM (cr) & 0.542 & 0.820 & 1.416 & 3.820 & 0.10 & 0.3 \\
 & GAM (ad) & 0.536 & 0.795 & 1.319 & 4.052 & 0.08 & 0.6 \\
\addlinespace
AR(4), $n = 1024$ & \texttt{freebie} & \textbf{0.247} & \textbf{0.899} & 0.860 & \textbf{1.276} & \textbf{0.98} & 19 \\
 & P-spline prior & 0.278 & 0.868 & 0.774 & 1.756 & 0.04 & 126 \\
 & Bernstein--DP prior & 0.499 & 0.725 & 0.886 & 5.512 & 0.00 & 1740 \\
 & GAM (cr) & 0.291 & 0.894 & 0.878 & 1.721 & 0.00 & 0.5 \\
 & GAM (ad) & 0.292 & 0.864 & 0.799 & 1.837 & 0.00 & 0.7 \\
\bottomrule
\end{tabular}

\end{table*}

\clearpage
\end{appendices}

\bibliography{sn-bibliography}

\end{document}